\documentclass[11pt]{article}

\usepackage{amsmath}
\usepackage[normalem]{ulem}
\usepackage{amssymb}
\usepackage{amsfonts}
\usepackage{amsthm}
\usepackage{dsfont}
\usepackage{xcolor}
\usepackage{graphicx}
\usepackage{tikz}
\usepackage{enumitem}
\usepackage[margin=1in]{geometry}
\usepackage{booktabs}
\usepackage{colortbl}
\usepackage{multirow}
\usepackage{hhline}

\definecolor{tractable}{HTML}{E7EFF9}
\definecolor{intractable}{HTML}{F9E7E7}
\definecolor{tablehead}{HTML}{DCDCDC}
\definecolor{extends}{HTML}{F2F2F2}
\definecolor{headgray}{HTML}{C0C0C0}
\definecolor{mainresult}{HTML}{FFFFCC}
\definecolor{closure}{HTML}{EFEFEF}
\definecolor{lightblue}{HTML}{5DA5DA}
\usepackage{url}
\usepackage[numbers]{natbib}
\usepackage{hyperref}
\usepackage{cleveref}
\usepackage{float}
\usepackage[ruled,linesnumbered]{algorithm2e}
\SetKwInput{KwParam}{Parameter}

\newtheorem{theorem}{Theorem}
\newtheorem{lemma}{Lemma}
\newtheorem{proposition}{Proposition}
\newtheorem{definition}{Definition}
\newtheorem{claim}{Claim}
\newtheorem{corollary}{Corollary}
\newtheorem{remark}{Remark}
\newtheorem{example}{Example}
\newtheorem{observation}{Observation}
\newtheorem{question}{Question}
\newtheorem*{theorem*}{Theorem}
\newtheorem*{maintheorem}{Theorem}

\newcommand{\hd}[1]{\cellcolor{headgray}\textbf{#1}}
\newcommand{\entry}[2]{#1 (#2)}

\hypersetup{
    colorlinks=true,
    linkcolor=blue,
    citecolor=blue,
    urlcolor=blue,
    linktoc=page,
}

\newcommand{\Reals}{\mathbb{R}}

\newcommand{\Ex}[3][\perf]{\mathbb{E}_{#1 \sim P_{#2}}\bigl[#3\bigr]}
\newcommand{\Varx}[3][\perf]{\mathrm{Var}_{#1 \sim P_{#2}}\bigl(#3\bigr)}
\newcommand{\Exc}[2]{\mathbb{E}_{\mathcal{C}_{\fulleffort, #1}}\bigl[#2\bigr]}
\newcommand{\Pc}[2]{P_{\mathcal{C}_{\fulleffort, #1}}\bigl(#2\bigr)}
\newcommand{\ind}{\mathds{1}}

\newcommand{\PoSep}{\mathrm{PoSep}}
          
\newcommand{\OPT}{\mathrm{OPT}}
\newcommand{\Bun}{\mathrm{Bun}}
\newcommand{\Sep}{\mathrm{Sep}}
\newcommand{\OPTbun}[1]{\OPT^{\Bun}_{#1}}
\newcommand{\OPTsep}[1]{\OPT^{\Sep}_{#1}}
\newcommand{\MinPay}{\mathrm{MinPay}}
\newcommand{\MinBudget}{\mathrm{MinBudget}}
\newcommand{\BudgetedMinPay}{\mathrm{FixedBudget}}
\newcommand{\MaxUtil}{\mathrm{MaxUtil}}
\newcommand{\obj}{\mathcal{X}}
\newcommand{\Strats}{\mathcal{S}}
\newcommand{\Perfs}{\mathcal{Y}}
\newcommand{\strat}{S}
\newcommand{\perf}{Y}
\newcommand{\cost}[1]{c(#1)}
\newcommand{\pmid}[2]{P_{#2} (#1)}
\newcommand{\Pind}[2]{P_{\mathrm{ind}}(#1 \mid #2)}
\newcommand{\find}{f_{\mathrm{ind}}}

\newcommand{\pk}[1]{p_{#1}}
\newcommand{\qk}[1]{q_{#1}}
\newcommand{\ck}[1]{c_{#1}}
\newcommand{\rew}[1]{r_{#1}}
\newcommand{\tk}[1]{t_{#1}}

\newcommand{\pid}{p}
\newcommand{\qid}{q}
\newcommand{\vqtime}{\mathrm{EO}} %

\newcommand{\Tasks}{K}
\newcommand{\nTasks}{|\Tasks|}

\newcommand{\task}{k}

\newcommand{\fulleffort}{\Tasks}
\newcommand{\fullsuccess}{\Tasks}

\newcommand{\fullshirk}{\emptyset}
\newcommand{\fullfailure}{\emptyset}

\newcommand{\Inst}{\mathcal{I}}

\makeatletter
\renewcommand\paragraph{\@startsection{paragraph}{4}{\z@}{\medskipamount}{-1em}{\normalfont\normalsize\bfseries}}
\makeatother

\title{Multitask Contracts: \\Realizing the Value of Bundling}  

\author{%
  Eden Saig\thanks{California Institute of Technology. Email: \texttt{edens@caltech.edu}.} \and
  Inbal Talgam-Cohen\thanks{Tel Aviv University. Email: \texttt{inbaltalgam@gmail.com}.} \and
  Yael Tolkowsky\thanks{Tel Aviv University. Email: \texttt{tolkowsky1@mail.tau.ac.il}.}%
}
 
\date{}

\begin{document}
 
\maketitle

\begin{abstract}
The multitask principal-agent problem, in which a principal delegates multiple tasks to a single agent, is well-studied in the economics literature. Prior work shows that bundling all tasks into a single contract can benefit the principal, but designing such a contract is substantially more challenging than designing separate contracts per task. To unleash the value of bundling, we initiate the algorithmic study of the multitask problem in a classic setting with binary effort and outcome per task. The design goal is to incentivize effort on all tasks while maximizing economic efficiency. Despite the binary structure, the problem is exponential in two dimensions --- the joint effort and outcome spaces. An additional challenge arises from interdependencies between tasks, due to statistically dependent outcomes or to a joint principal budget. 

We address two questions: First, how much can the principal gain from bundling? To quantify the gain we introduce the \emph{price of separation} and show it can be substantial: linear in the number of tasks for independent outcomes, and unbounded when outcomes are interdependent or when the principal is budgeted. Second, when can an optimal bundle contract be computed efficiently? We differentiate between a principal seeking to minimize expected payment and a principal minimizing the worst-case payment. For the expected payment objective, we investigate the tractability frontier under outcome interdependencies. We identify structural conditions that enable efficient computation or tight approximation guarantees, and establish hardness of approximation in the general case. For the worst-case payment objective, we show the design problem is hard even for independent outcomes, and establish constant-approximation guarantees. Our results leverage novel characterizations of the functional form of optimal multitask contracts, and a new analysis of Min-Variance contracts, which may be of independent interest.

\end{abstract}

\thispagestyle{empty}

\newpage
\tableofcontents
\thispagestyle{empty}

\newpage
\setcounter{page}{1}

\section{Introduction}

Contract design is one of the pillars of economic theory, as recognized by the 2016 Nobel Prize in economics awarded to Hart and Holmstr\"om.
A core challenge it poses is how to incentivize agents to exert costly effort, when effort cannot be directly observed and when agents have limited liability (and so can only be compensated, not punished).
The basic model involves a principal delegating a single task to an agent. The stochastic outcome of the task indicates whether the agent has exerted effort on the task. Stochasticity creates an information gap that harms the principal: to incentivize effort, the principal must pay the agent an extra \emph{information rent} on top of the cost of exerting effort, and a central design objective is to minimize this rent. 

\medskip\noindent{\bf Classical multitask contracts.}
Since his formalization in~\cite{holmstrom1979moral}, Holmstr\"om extended the basic contract model in a series of celebrated works. In their seminal joint 1991 paper, Holmstr\"om and Milgrom addressed the key issue of delegating more than one task to the agent~\cite{holmstrom1991multitask}. Their work initiated a literature in economics on \emph{multitask contract design} --- 
``a model where actions and outcomes are multi-dimensional''~\cite{NobelEcon2016ScientificBackground}.

The multitask literature has strong real-world motivation, since in practice it is common for an agent to be delegated multiple tasks, each of which produces an observable outcome. Consider for example a teacher (agent), entrusted with imparting knowledge across a range of subjects. Each subject requires a separate effort from the teacher, and the success of teaching is determined based on student grades and evaluations. 
Another example is a hospital (principal), sending multiple medical scans to a provider (agent) for interpretation. Each scan requires careful scrutiny (effort) from the provider, and the success of its interpretation can be determined by the treating physician. %

\medskip\noindent{\bf Bundle contracts.}
When delegating multiple tasks, the principal can contract on each task separately with the agent, but is this the best possibility? 
The crux of the multitask economics literature is to study when multiple tasks should be jointly delegated to an agent using output-based payments (a contract), and when alternative compensation schemes should be preferred. 
A key finding is that there can be value to bundling tasks together in the same contract --- we refer to this as a \emph{bundle contract}. Formally, a bundle contract is a mapping from the outcomes of all tasks to the agent's payment. For example, such a contract can pay the agent a bonus for full success, i.e., if all tasks are completed successfully. 

\cite{laux2001limited,zhao2008all} introduce a variant of the model of \cite{holmstrom1991multitask} that distills this finding. In their model, the agent decides whether or not to exert effort on each task, and costs are additive.%
\footnote{Additive costs are natural in many settings; e.g., in the hospital example, as increasingly-capable AI systems carry out more of the analyses, providers can handle multiple tasks at a fixed marginal cost per task.} The principal wishes to incentivize full effort on all tasks (in our examples, no subject/medical scan can be neglected by the teacher/provider).
These works show that contracting on all tasks together, rather than on each one separately, can lower the principal's expected payment while still incentivizing effort on all tasks (see also~\cite{chen2012all,bond2009multitask}). %
The intuitive reason is that if an agent engages in multiple tasks, then punishments for failed tasks are possible without violating limited liability, by subtracting from the agent's excess compensation for successful tasks. Combining tasks therefore reduces the agent's information rent from each task, benefiting the principal. 

\medskip\noindent{\bf What's missing: The algorithmic lens.}
Given the ubiquity of delegation settings with multiple tasks, the value of bundling is viewed as a compelling explanation for the very use of output-based incentive contracts~\cite{zhao2008all}. %
However, the economic analysis overlooks computational considerations, without which this justification rests on shaky ground.

First, without quantifying the benefit of bundling, its significance %
remains unknown. 
Moreover, multitask settings involve both combinatorial actions (effort/no effort on every task), and combinatorial outcomes (success/failure on every task), and the number of possible combinations %
grows exponentially with the number of tasks. An optimal bundle contract in such a setting is potentially complex --- both to compute, and in form (in full generality, it must specify a payment for every one of the exponentially-many outcome combinations). 
This complexity could undermine the practicality of bundling, even if its value is substantial in theory. 

The doubly-combinatorial nature of multitask contract settings poses an interesting computational challenge. For comparison, a previous computational study of multi-outcome contract design in a different model (non-multitask and without combinatorial actions) showed that the principal's design problem is NP-hard to approximate within any constant~\cite{dutting2021complexity}. To our knowledge, there are no known positive results for contract design with combinatorial outcomes beyond constant-many actions, even without the complication of combinatorial actions.

\medskip\noindent{\bf Beyond identical and independent tasks.}
Another gap in previous work on the multitask model in economics is its focus on identical and independent tasks. 
With identical tasks, the agent's effort (or lack thereof) must lead to the same success probability across tasks, and incur the same cost. 
In practice, tasks often differ from one another; e.g., in the hospital example, an X-ray scan may be easier to interpret than an MRI. %
Similarly, with independent tasks, the tasks succeed or fail independently of one another.
In practice, there may be synergies and/or interferences; for example, a teacher who is successful in teaching one subject may be more likely to succeed in another (reflecting skill or student trust), or less likely to do so (reflecting time constraints or fatigue). %

Statistical dependence is known to complicate incentive design in other domains~\cite[e.g.,][]{PapadimitriouPierrakos2011}, and remains largely unexplored in multitask contract design.
Intuitively, the agent's efforts can have little effect on the marginal success probabilities in each task, but a significant global effect on the joint distribution of task outcomes. A bundle contract can detect this global effect and use it to lower the information rent, but this complicates the design, posing new challenges.

\subsection{Our Contributions}
\label{sec:results}

In this paper, we initiate the algorithmic study of multitask contracts. We adopt the classic economic model of~\cite{laux2001limited,zhao2008all}, and our results extend beyond it to heterogeneous and dependent tasks.
We focus on two questions.

\begin{question}\label{Q1}
    How much can the principal gain from using a bundle contract for all tasks? In other words, what does the principal stand to lose by contracting for each task separately?
\end{question}

To answer \Cref{Q1}, we introduce the \emph{price of separation} measure ($\PoSep$; see Definition~\ref{def:posep}): the worst-case ratio between the optimal \emph{separable} contract, which pays for each task individually, and the optimal bundle contract, where payments may depend on the joint performance across all tasks. If the price of separation is high (as we indeed show), bundle contracts can be strongly preferable. 
However, given that multitask settings are combinatorial in two dimensions, a bundle contract can be a complex object. This raises our next question:

\begin{question}\label{Q2}
    When does the optimal bundle contract have a simple functional form, and when can it be computed efficiently?
\end{question}

Quantifying the gains from bundling and studying the simplicity and computational tractability of bundle contracts call for an algorithmic approach, and have not been previously addressed by the economics literature.%
\footnote{In some of the simpler settings, structural economic insights can be leveraged to algorithms --- see below.}
Furthermore, they require the extension of some of the standard contract design machinery to the multitask setting. In particular, we introduce \emph{MMLRP (multivariate monotone likelihood ratio property)}, an extension of the standard \emph{MLRP} assumption (by which better outcomes indicate higher effort) to partially-ordered action and outcome spaces. To our knowledge, a multivariate extension of MLRP for contract design was not previously known, %
and may be of independent interest.

\medskip\noindent{\bf Design objectives.}
The principal's goal is to design an optimal contract for incentivizing the agent to exert effort on all tasks in a set~$\Tasks$. 
The answers to the questions above depend on what is considered optimal. 
We consider three alternative objectives. First, we target \emph{Min-Pay} contracts, where the principal's objective is to minimize the total expected payment to the agent. A Min-Pay contract, however, may require unrealistically-high payments. We therefore consider two additional objectives that control the \emph{per-outcome budget} (or simply \emph{budget}), i.e., the largest payment for any outcome in the contract. In \emph{Min-Budget} contracts, the principal wishes to minimize the budget, and in \emph{Budgeted Min-Pay} contracts, the goal is to minimize the total expected payment subject to a given cap on the budget. Note that in our model, outcomes do not carry monetary rewards for the principal, and so we do not study the objective of maximizing the principal's expected utility; in fact, in \Cref{sec:target-selection} we show the two models are incomparable. 

\medskip\noindent{\bf Our results for Question~\ref{Q1}.}
Table~\ref{tab:contrib-posep} summarizes our price of separation ($\PoSep$) results for all three objectives, answering Question~\ref{Q1}. 
We show that the $\PoSep$ is tightly $\nTasks$ for independent tasks under Min-Pay and Min-Budget, but that for Budgeted Min-Pay or with dependence it can be infinitely large. %
We interpret these results as follows: 

Say a principal delegates several independent tasks, all of which must receive effort, and wishes to minimize the expected payment (Min-Pay) or maximum payment (Min-Budget). Delegating these tasks to the same agent and bundling the contractual payments is beneficial compared to the benchmark of separate per-task contracts, and this benefit can grow linearly in the number of tasks even when tasks are identical. 
As a corollary, bundling can enable a budgeted principal to incentivize full effort --- even when this is infeasible via separable contracts. 
When the success probabilities of different tasks are dependent, the benefit of bundling is even more pronounced --- it can achieve an infinite improvement compared to separate contracts, even for two identical tasks.
Along the way, we show that the MMLRP assumption can make a qualitative difference in the power of bundling (reducing PoSep from $\infty$ to $\nTasks$ in one of the settings). %

Given the value of bundling, we now turn to the question of computing simple and (near-)optimal bundle contracts.

\begin{table}[t]
\centering
\footnotesize
\renewcommand{\arraystretch}{1.2}
\setlength{\tabcolsep}{4pt}
\begin{tabular}{|>{\centering\arraybackslash}m{0.22\textwidth}|>{\centering\arraybackslash}m{0.2\textwidth}|>{\centering\arraybackslash}m{0.46\textwidth}|}
\hline
\hd{\emph{Price of Separation}} & \hd{Independent Tasks} & \hd{Dependent Tasks} \\
\hline
\hd{Min-Pay}
  & \entry{$\nTasks$}{Theorem~\ref{thm:min-pay-posep}}
  & \entry{$\infty$}{\footnotesize Theorem~\ref{thm:correlated-posep-unbounded}} \\
\hline
\hd{Min-Budget}
  & \entry{$\nTasks$}{Theorem~\ref{thm:min-budget-posep}}
  & \entry{$\nTasks$ for identical MMLRP tasks (Proposition~\ref{thm:min-budget-posep-dependent})\newline $\infty$ without MMLRP}{Proposition~\ref{prop:min-budget-posep-no-mmlrp}} \\
\hline
\hd{\shortstack{Budgeted Min-Pay}}
  & \multicolumn{2}{c|}{\entry{$\infty$}{Corollary~\ref{cor:budgeted-posep}}} \\
\hline
\end{tabular}
\caption{\small {\bf Price of separation %
by objective and dependence.} All entries are tight, and all lower bounds hold for identical tasks. All lower bounds of $\infty$ hold already for two identical tasks --- for Min-Pay even under MMLRP. } 
\label{tab:contrib-posep}
\end{table}

\medskip\noindent{\bf Our results for Question~\ref{Q2}.}
We show that optimal contracts take simple forms in many cases, depending on the principal's objective and the nature of the tasks (identical or not, independent or not). Arguably the simplest form is an \emph{all-or-nothing} contract, which pays
only when all tasks succeed, and holds for Min-Pay under mild conditions (see Lemma~\ref{lem:aon-optimality}). A more general simple form is a \emph{threshold} contract, which pays the budget when the number of successful tasks exceeds a cutoff, and zero when it falls short. %
For identical tasks satisfying MMLRP, this form is optimal for Min-Budget and, whenever feasible, for Budgeted Min-Pay
(see \Cref{prop:count-threshold,prop:count-threshold-dependent}).
Finally, when tasks are heterogeneous --- so that success on different tasks is not valued equally --- we generalize from threshold contracts to \emph{multivariate threshold} contracts, which define a cutoff not by a single threshold, but by an antichain of borderline performances that together form the cutoff.
We show that optimal contracts of this form are widely guaranteed to exist under the MMLRP assumption (see \Cref{prop:mmlrp-antichain}).

Turning to computational tractability, we provide a comprehensive analysis of the feasibility of computing a (near-)optimal contract. In broad strokes, we show that for \emph{identical independent} tasks, the problem is tractable for all objectives we consider, and this extends to \emph{identical dependent} tasks for the Min-Pay objective subject to MMLRP. %
For \emph{heterogeneous independent} tasks, positive guarantees still hold, both for the Min-Pay objective (exact computation), as well as the Min-Budget one (constant approximation). %
This extends even to \emph{heterogeneous dependent} tasks for Min-Pay, where we are able to pinpoint the frontier of approximability: for dependent tasks that are either substitutes or complements, %
an approximation can be achieved under mild assumptions, whereas when tasks are mixed substitutes and complements, no constant-factor approximation is possible. 
The latter impossibility is information-theoretic. A detailed discussion of these results and the techniques enabling them appears in \Cref{sec:overview}.

\medskip\noindent{\bf Discussion and future directions.} 
If the number of tasks $\nTasks$ is constant, the benefits of bundling can be fully realized by simple contracts without worrying about computation. 
For general $\nTasks$, positive algorithmic results are possible even for combinatorial actions and outcomes.
In many settings --- including dependent or heterogeneous tasks --- the value of bundling can be realized fully or approximately via simple contracts in polynomial time.

The multitask model opens many new research directions for algorithmic contract design. 
Natural extensions include: \emph{sequential delegation} of multiple tasks with adaptivity on the principal side, or \emph{sequential execution} with adaptivity on the agent side; \emph{robustness} to uncertainty about distributions and dependence structures; %
and tasks with costs that are \emph{beyond additive}, which introduce an additional layer of substitutability and complementarity beyond statistical dependence.

\medskip\noindent{\bf Organization.}
We discuss related work in Section~\ref{sec:related-work}. In Section~\ref{sec:model}, we formally define our multitask model.
In Section~\ref{sec:overview}, we give a detailed overview of our results and techniques. In Section~\ref{sec:minpay}, we present our results for Min-Pay, and in Section~\ref{sec:min-budget}, our results for Min-Budget and Budgeted Min-Pay.
In Section~\ref{app:structural}, we study MMLRP, the structure of optimal contracts it implies, and its relation to existing stochastic orders.
In the appendices, we compare our model to a reward-based model (Appendix~\ref{sec:target-selection}), present examples of dependence structures (Appendix~\ref{app:dependence-examples}), and analyze basic properties of separable contracts (Appendix~\ref{app:separable}). Deferred proofs appear in Appendix~\ref{app:deferred}.

\subsection{Related Work}
\label{sec:related-work}

\medskip\noindent{\bf Multitask in the economics literature.} 
Holmstr{\"o}m and Milgrom~\cite{holmstrom1991multitask} consider tasks that are substitutes for the agent in terms of their cost: effort on one task raises the marginal cost of effort on the other tasks. When task outcomes differ in how well they can be measured, they show that outcome-based payments steer efforts away from some of the tasks. In their model
a fixed wage may be optimal.
Laux~\cite{laux2001limited} introduces the model we extend, %
and considers identical independent tasks, showing that bundling lowers the expected payment, and that as the number of tasks increases the expected payment converges to the first-best cost. 
Zhao~\cite{zhao2008all} extends this model to a principal who can also observe the agent's effort on some of the tasks, as well as to the case where the probability of full success is supermodular in the strategy --- also covered by Chen~\cite{chen2012all}.\footnote{Chen~\cite{chen2012all} states this result also for heterogeneous tasks and a general signal, but its proof holds only when shirking on all tasks is the only binding constraint, which in our setting is guaranteed only for identical tasks. For a counterexample with heterogeneous tasks, see Appendix~\ref{app:chen-heterogeneous}.} 
See \Cref{tab:contrib-minpay} for how the above results and our contributions complement one another.
Bond and Gomes~\cite{bond2009multitask} extend Laux's model to a principal who maximizes her utility subject to a budget, and show that some optimal contract is then a threshold contract on the number of successes. 
Our work extends their model to heterogeneous tasks, more general dependence structures, and includes also the objective of Min-Budget.
 
\medskip\noindent{\bf Multi-action and  multi-outcome combinatorial contracts.}
Our strategy and performance spaces are both combinatorial, which places our model within the growing literature on combinatorial contracts.
In the \emph{combinatorial actions} model of D{\"u}tting, Ezra, Feldman and Kesselheim~\cite{dutting2022combinatorial}, the agent chooses a set $S$ of actions, the project succeeds with probability $f(S)$, and the principal maximizes her utility. Finding the optimal contract is NP-hard when $f$ is submodular, while D{\"u}tting, Feldman and Gal-Tzur~\cite{dutting2024combinatorial} show that it is tractable when $f$ is supermodular.
In the \emph{combinatorial outcomes} model of D{\"u}tting, Roughgarden and Talgam-Cohen~\cite{dutting2021complexity}, a single agent takes a single action, which induces a distribution over a set of items, and the outcome is the realized subset, again when the principal wishes to maximize her utility.
Our model combines the two, since both the agent's strategy and his performance are combinatorial, but it differs in the principal's objective. Under Min-Pay, with all-or-nothing contracts, the agent's best-response problem is the same as in the combinatorial-actions model. This lets us use their algorithm for supermodular $f$, while their negative results do not carry over: for submodular $f$, which is NP-hard in their model, we find an optimal contract with linearly many value queries.

\medskip\noindent{\bf Multi-agent combinatorial contracts.}
Another common combinatorial setting is the delegation of a single project to multiple agents. It was first introduced by Babaioff, Feldman and Nisan~\cite{babaioff2006combinatorial}, who consider a project that either succeeds or fails, that is determined by a Boolean function of the agents' successes.
D{\"u}tting, Ezra, Feldman and Kesselheim~\cite{dutting2026multi} generalize this model by considering a general success probability $f \colon 2^{\mathcal{A}} \to [0,1]$, which is a function of the set of agents who exert effort.
Castiglioni, Marchesi and Gatti~\cite{castiglioni2023multi} consider the case in which each agent determines his own individual outcome, that the principal observes. Alon et al.~\cite{alon2025multi} consider a principal who delegates several projects to a team of agents, where each agent can work on at most one project. Aharoni, Hoefer and Talgam-Cohen~\cite{aharoni2025welfare} and Feldman, Gal-Tzur, Ponitka and Schlesinger~\cite{feldman2025budget} study a single project that either succeeds or fails, delegated to a team of agents, under budget constraints and with objectives beyond the principal's utility, such as social welfare. Results for multiple agents rarely carry over to our model, since there each agent best-responds to the others, while our single agent chooses his effort on all tasks jointly, which can be thought of as a coalition of agents. %

\medskip\noindent{\bf Paying on the Strongest Indicator.} In the single-task setting, D{\"u}tting, Roughgarden and Talgam-Cohen~\cite{dutting2019simple} show that under MLRP, the optimal contract for the highest-cost action pays only on the largest outcome. Under MLRP, this is the outcome that maximizes the likelihood ratio.
Although their lemma is stated under MLRP, its proof uses only that the largest outcome maximizes the likelihood ratio of the implemented action against every other action, which is the assumption in Eq.~\eqref{eq:max-lr} that we use.
This was also observed in the economic literature by Zhao~\cite{zhao2008all} and Chen~\cite{chen2012all}, who also coined the name \emph{all-or-nothing} for contracts that pay only on the strongest indicator.

\medskip\noindent{\bf Bundling in mechanism and scoring rule design.} 
Finally, in mechanism design, bundling usually refers to the setting of Babaioff, Immorlica, Lucier and Weinberg~\cite{babaioff2020simple}, where a seller of $n$ heterogeneous items faces a single additive buyer with independent values, and they show that the better of selling the items separately and selling them as one bundle is a $6$-approximation to the optimal revenue. Despite the similar terminology, their problem is one of adverse selection, where the buyer's values are private, while ours is one of moral hazard, where the principal cannot observe the agent's actions.

Scoring rules are similar to contracts. The agent exerts costly effort to learn about an unknown state, and is paid according to his report and the realized state. Hence, unlike in contracts, the principal must also incentivize truthful reporting. Hartline, Shan, Li and Wu~\cite{hartline2023optimal} study multiple tasks, each with its own state, where the principal has a budget of $1$. Her objective also differs from contracts, as it depends neither on the outcomes nor on the payment, but only on the set of tasks the agent exerts effort on. They show that computing the optimal scoring rule is NP-hard, and that the better of two simple scoring rules is a constant approximation, in the spirit of~\cite{babaioff2020simple}. Because both the incentive constraints and the objective differ, their results do not carry over to our setting.

\newcommand{\aH}{\mathrm H}
\newcommand{\aL}{\mathrm L}
\newcommand{\Set}[1]{\left\{{#1}\right\}}
\newcommand{\actions}{\Set{\aL,\aH}}

\section{Problem Setting}
\label{sec:model}

We adopt the setting of \cite{zhao2008all}, where multitask delegation is formulated as a principal-agent game. Consider a setting in which a principal (she) delegates a finite set of tasks $\Tasks$ to a strategic agent (he).
On each task $\task\in\Tasks$, the agent can either exert effort or shirk, and each task then either succeeds or fails, with probabilities that depend on the agent's level of effort.
Task $\task$ succeeds with marginal probability $\pk{\task}$ under effort and with marginal probability $\qk{\task}$ under shirking, where $0 \leq \qk{\task} < \pk{\task} \leq 1$. Exerting effort on task $\task$ costs the agent $\ck{\task} > 0$, while shirking is free. 

The agent's \emph{strategy} $\strat\subseteq K$ 
is the subset of tasks he chooses to exert effort on, and
the observable \emph{performance} $\perf\subseteq K$ is the random subset of tasks that succeed. 
We denote the %
strategy space by $\Strats := 2^{\Tasks}$. The complementary subset of tasks on which the agent shirks is denoted by $\overline{\strat}=\Tasks\setminus \strat$.
Similarly, the space of observable performance is denoted by $\Perfs := 2^{\Tasks}$, and the tasks that fail are denoted by $\overline{\perf}=\Tasks\setminus \perf$.
A strategy $\strat$ induces a joint distribution $\pmid{\cdot}{\strat}$ over performances $\Perfs$, such that $P_S(Y)$ is the probability of observing success on tasks $Y\subseteq K$ when effort is invested in tasks $S\subseteq K$.
The marginals of the induced distribution are the success probabilities above, that is,
\begin{equation}
\label{eq:marginal}
  \sum_{\perf'\subseteq \Tasks: \task \in \perf'} \pmid{\perf'}{\strat} = \pk{\task} \text{ for } \task \in \strat, \qquad \sum_{\perf'\subseteq \Tasks: \task \in \perf'} \pmid{\perf'}{\strat} = \qk{\task} \text{ for } \task \in \overline{\strat}.
\end{equation}
We additionally assume that the joint cost of effort is additive, such that the agent incurs cost $\cost{\strat} := \sum_{\task \in \strat} \ck{\task}$ when choosing strategy $\strat$.

\paragraph{Dependence between tasks.}
To study the interplay between computational tractability and the structure of the joint performance distribution $P_S(Y)$, we consider a hierarchy of probabilistic dependence structures.
We assume throughout that full effort leads to success on all tasks with positive probability, $\pmid{\fullsuccess}{\fulleffort} > 0$, and distinguish between four classes of dependence structures, each containing the former (Observations~\ref{obs:mmlrp-max-lr} and~\ref{obs:independent-mmlrp}). %
In the first, tasks are \emph{independent}, that is, $\pmid{\cdot}{\strat}$ is the product of its marginals in Eq.~\eqref{eq:marginal} for every strategy $\strat$,
\begin{equation*}
  \pmid{\perf}{\strat} = \prod_{\task \in \perf \cap \strat} \pk{\task} \prod_{\task \in \perf \setminus \strat} \qk{\task} \prod_{\task \in \strat \setminus \perf} (1 - \pk{\task}) \prod_{\task \notin \strat \cup \perf} (1 - \qk{\task}) .
\end{equation*}
In the second, the \emph{Multivariate Monotone Likelihood Ratio Property} (MMLRP) holds, that is, for every pair of strategies $\strat \subseteq \strat'$ and every pair of performances $\perf \subseteq \perf'$,
\begin{equation}
\label{eq:mmlrp}
  \pmid{\perf'}{\strat'} \pmid{\perf}{\strat} \geq \pmid{\perf}{\strat'} \pmid{\perf'}{\strat} .
\end{equation}
MMLRP generalizes the classical monotone likelihood ratio property (MLRP) to our partially ordered strategy and performance spaces.%
\footnote{A formal definition of MMLRP appears as Definition~\ref{def:mmlrp} in Section~\ref{app:mmlrp-structure}.}
In the third, success on all tasks is the \emph{strongest indicator} of full effort, that is,
\begin{equation}
\label{eq:max-lr}
  \pmid{\fullsuccess}{\fulleffort} \pmid{\perf}{\strat} \geq \pmid{\perf}{\fulleffort} \pmid{\fullsuccess}{\strat} \qquad \forall \strat \in \Strats, \perf \in \Perfs .
\end{equation}
For example, this class captures tasks that are independent up to an event in which all of them fail, such as a power outage that shuts down an entire facility %
(see \Cref{app:dependence-examples} for a delegation setting satisfying strongest indicator but not MMLRP). %
The fourth allows \emph{arbitrary dependence}.
Hence,
\begin{equation*}
  \text{Independent} \subset \text{MMLRP} \subset \text{Strongest indicator} \subset \text{Arbitrary} .
\end{equation*}

\paragraph{Multitask contract.}
In the multitask setting, the principal wants the agent to exert full effort on every task he is assigned.
However, since tasks are delegated, the principal only observes the joint performance $Y$, and
not the level of effort exerted by the agent. This information gap gives rise to \emph{moral hazard}, as a strategic agent may maximize his utility by a hidden choice of shirking, to reduce costs.
To incentivize exertion of effort, the principal commits to a performance-based payment scheme, encoded as a \emph{contract}, and denoted by $t:\Perfs\to\Reals_{\ge 0}$, such that the principal commits to transfer $t(Y)\ge0$ monetary units to the agent upon observing performance $Y$. 
We assume that the agent is rational,
and best-responds to a contract by selecting a strategy which maximizes his expected utility:
\begin{equation}
    \Strats^*_t:=\operatorname{argmax}_{\strat\in\Strats} \Set{\Ex{\strat}{t(\perf)}-\cost{\strat}}.
\end{equation}
We say that $t$ \emph{implements} a strategy $\strat$ if $\strat \in \Strats^*_t$. %

\paragraph{Contract design.}
To implement effort, the principal's goal is to design an economically-efficient contract $t$ such that $ \fulleffort \in \Strats^*_t$ (using the standard assumption that ties are broken in favor of the principal). For economic efficiency, we study and compare different economic objectives derived from the general \emph{Budgeted Min-Pay} objective. Formally, given a budget $B\ge 0$ and a non-empty class of contracts $\mathcal T\subseteq \Reals_{\ge 0}^\Perfs$, %
the Budgeted Min-Pay contract implements full effort while minimizing the expected monetary transfer over all contracts in $\mathcal T$, and not exceeding worst-case transfer $B$. The expected pay of Budgeted Min-Pay contracts is denoted by $\OPT^{\mathcal{T}}_{\BudgetedMinPay}(B)$, and given by:
\begin{equation}
\label{eq:budgeted-min-pay}
\begin{aligned}
  \min_{t \in \mathcal{T}} \quad & \Ex{\fulleffort}{t(\perf)} \\
  \text{s.t.} \quad & \Ex{\fulleffort}{t(\perf)} - \cost{\fulleffort} \ge  \Ex{\strat}{t(\perf)} - \cost{\strat} \qquad && \forall \strat \in \Strats \qquad && \text{(IC)} \\
  & t(\perf) \le B && \forall \perf \in \Perfs \quad && \text{(BC)}
\end{aligned}
\end{equation}
Here, IC stands for \emph{incentive compatibility}, ensuring that $K\in \Strats^*_t$, and BC stands for \emph{budget compatibility}.
When Eq.~\eqref{eq:budgeted-min-pay} does not admit a feasible solution, we set $\OPT^{\mathcal{T}}_{\BudgetedMinPay}(B) = \infty$.
The Budgeted Min-Pay objective 
unifies
two central objectives studied in the contract design literature. First, we consider the \emph{Min-Pay} objective (e.g., \citep{grossman1983analysis,dutting2019simple}), which associates economic efficiency with expected transfer, disregarding budget constraints:
\begin{equation}
    \label{eq:min-pay}
    \OPT^{\mathcal{T}}_{\MinPay}:=\lim_{B\to\infty}\OPT^{\mathcal{T}}_{\BudgetedMinPay}(B).
\end{equation}
In addition to Min-Pay, we consider the \emph{Min-Budget} objective (e.g., \citep{saig2023delegated,saig2024incentivizing}), which associates economic efficiency with worst-case transfer, disregarding expected pay:
\begin{equation}
    \label{eq:min-budget}
    \OPT^{\mathcal{T}}_{\MinBudget} := \min \Set{B \ge 0 : \OPT^{\mathcal{T}}_{\BudgetedMinPay}(B) < \infty}.
\end{equation}

\paragraph{Classes of contracts.}
We consider two main classes of contracts $\mathcal{T}$. First is the class of \emph{separable} contracts, which correspond to contracting each task separately, and serve as our benchmark to quantify the value of bundling. A contract $t$ is separable if it pays a fixed amount $t_0 \ge 0$, plus an additive payment $\tk{\task} \ge 0$ for success in every task~$k$, regardless of the outcome of the other tasks:
\begin{equation}
\label{eq:separable}
  t(\perf) = t_0 + \sum_{\task \in \perf} \tk{\task} .
\end{equation}
The second is general \emph{bundle contracts}, formally $\mathcal{T}=\Reals_{\ge 0}^\Perfs$, which may depend arbitrarily 
on the combination of outcomes of the different tasks.

\paragraph{Price of Separation.} 
To quantify the gain of the principal from bundling, for each objective $\obj$ (Budgeted Min-Pay, Min-Pay or Min-Budget), we measure the worst-case ratio between the optimum over separable contracts ($\Sep$; Eq.~\eqref{eq:separable}) and the optimum over bundle contracts ($\Bun$).
\begin{definition}[Price of separation]
\label{def:posep}
The \emph{price of separation} of an objective $\obj$ over a class $\Inst$ of instances is
\begin{equation*}
  \PoSep_{\obj}(\Inst) := \sup_{I \in \Inst} \frac{\OPTsep{\obj}(I)}{\OPTbun{\obj}(I)} , \qquad \text{where } \infty/\infty := 1 .
\end{equation*}
\end{definition}

\noindent Since every separable contract is a bundle contract, it holds that $\PoSep_{\obj}(\Inst) \geq 1$.

\paragraph{Instance representation and efficient solutions.}
The space required for an explicit description of the joint distributions $P = (P_\strat)_{\strat \subseteq \Tasks}$ is exponential in the number of tasks, so we assume a succinct representation with query access (e.g., as in \cite{papadimitriou2008computing}). The representation size and type of query depend on the type of tasks, and we distinguish between two classes.
\emph{Heterogeneous} tasks may differ from one another. An instance has size linear in $\nTasks$, and a \emph{value query} takes a strategy $\strat$ and a performance $\perf$ and returns $\pmid{\perf}{\strat}$.
\emph{Identical} tasks are exchangeable%
. Formally, they share $c$, $\pid$ and $\qid$, and their joint distribution is equivariant under any permutation $\sigma$ of the tasks, that is,
\begin{equation}
\label{eq:equivariant}
  \pmid{\sigma\perf}{\sigma\strat} = \pmid{\perf}{\strat} \qquad \forall \strat \in \Strats, \perf \in \Perfs,
\end{equation}
where $\sigma\strat := \{\sigma(\task) : \task \in \strat\}$ and likewise $\sigma\perf$. An instance with identical tasks has size logarithmic in $\nTasks$, and a \emph{value query} takes $\ell, m \in \{0, \ldots, \nTasks\}$ and returns the probabilities $\pmid{N = m}{\ell}$ and $\pmid{N \leq m}{\ell}$ that exactly $m$ and at most $m$ tasks succeed when the agent exerts effort on $\ell$ tasks (see, e.g.,~\cite{daskalakis2012symmetries}).
An algorithm is \emph{efficient} if it uses polynomially many queries and arithmetic operations in the size of the instance. We count each query and each arithmetic operation as one step, and allow payments to be returned as succinct arithmetic expressions.%

\section{Technical Overview} %
\label{sec:overview}

In \Cref{sec:our-results} we give an overview of our results in Sections~\ref{sec:minpay}-\ref{sec:min-budget}. Our exposition of the results loosely follows the order of their derivation in the relevant sections. We give simple intuitions for the results where applicable. In \Cref{sec:techniques} we highlight some of our techniques, including MMLRP (to which \Cref{app:structural} is devoted).

\subsection{Our Results}
\label{sec:our-results}

\paragraph{Min-Pay (Section~\ref{sec:minpay}).}

Our positive results hold when success on all tasks is the strongest indicator of full effort (Eq.~\eqref{eq:max-lr}), where it suffices to consider all-or-nothing contracts (Lemma~\ref{lem:aon-optimality}). Min-Pay then reduces to finding the minimum payment for success on all tasks, for which the agent's best response is full effort.
This is a combinatorial optimization problem over the agent's $2^{\nTasks}$ strategies, which depends on the instance only through the costs and the \emph{full-success probability} $f(\strat):= \pmid{\fullsuccess}{\strat}$, i.e., the probability that all tasks succeed under strategy $\strat$. 
We characterize its tractability for different classes of $f$, including submodular, supermodular, and monotone.

\begin{maintheorem}[Computational landscape of Min-Pay; informal, see Table~\ref{tab:contrib-minpay}]
\label{mthm:minpay-frontier}
Assume that success on all tasks is the strongest indicator of full effort (Eq.~\eqref{eq:max-lr}).
\begin{enumerate} %
  \item If $f$ is submodular or supermodular (holds in particular for independent tasks), an optimal Min-Pay contract can be computed in polynomial time.
  \item If $f$ is non-decreasing (holds in particular under MMLRP), computing an optimal Min-Pay contract requires exponentially-many value queries. With polynomially-many value queries and polynomial time, for identical tasks there is an FPTAS, while for heterogeneous tasks the best approximation factor %
  is $\Theta(\nTasks / \log \nTasks)$ 
  .
  \item For general $f$, no algorithm with polynomially-many value queries achieves a finite approximation factor.
\end{enumerate}
\end{maintheorem}
\noindent It also follows that the assumption of Strongest Indicator is essential --- Min-Pay is hard to approximate %
under arbitrary dependence (Corollaries~\ref{cor:general-dependence-identical} and~\ref{cor:general-dependence-heterogeneous}).

\begin{maintheorem}[Price of separation of Min-Pay; informal, see Table~\ref{tab:contrib-posep} Row 1]
\label{mthm:minpay-posep}
The $\PoSep$ of Min-Pay is $\nTasks$ for independent tasks, and is unbounded beyond independence, already for two identical tasks under MMLRP and with a modular $f$. 
\end{maintheorem}

\begin{table}[t]
\centering
\footnotesize
\renewcommand{\arraystretch}{1.2}
\setlength{\tabcolsep}{4pt}
\newlength{\minpaycol}
\setlength{\minpaycol}{\dimexpr 0.35\textwidth + 2\tabcolsep + \arrayrulewidth \relax}
\begin{tabular}{|>{\centering\arraybackslash}m{0.17\textwidth}|>{\centering\arraybackslash}m{\minpaycol}|>{\centering\arraybackslash}m{\minpaycol}|}
\hline
\hd{\emph{Min-Pay}}
& \hd{Identical Tasks} & \hd{Heterogeneous Tasks} \\
\hline
\hd{Independent tasks}
  & \cellcolor{closure} $1$, follows from~\cite{laux2001limited}
  & \entry{$1$}{Corollary~\ref{cor:minpay-runtime}} \\
\hline
\hd{Supermodular}
  & \cellcolor{closure} $1$, follows from~\cite{zhao2008all,chen2012all}
  & \entry{$1$}{Proposition~\ref{prop:correlated-supermodular}} \\
\hline
\hd{Submodular}
  & \entry{$1$}{Proposition~\ref{prop:correlated-identical-submodular}}
  & \entry{$1$}{Proposition~\ref{prop:correlated-submodular}} \\
\hline
\hd{Non-decreasing}
  & \entry{FPTAS}{Proposition~\ref{prop:query-approx-identical} and Corollary~\ref{cor:query-hardness-identical-nondecreasing}}
  & \entry{$\Theta(\nTasks / \log \nTasks)$}{Proposition~\ref{prop:query-approx} and Corollary~\ref{cor:query-inapprox}} \\
\hline
\hd{General}
  & \entry{$\infty$}{Proposition~\ref{prop:general-f-identical}}
  & \entry{$\infty$}{Proposition~\ref{prop:general-f-heterogeneous}} \\
\hline
\end{tabular}
\caption{\small {\bf Approximation of Min-Pay by dependence structure and task heterogeneity.} Dependence structure refers to the full-success probability function $f$,
assuming value query access. All entries are tight. The two upper-left entries that follow from previous work are shaded. } 
\label{tab:contrib-minpay}
\end{table}

\begin{table}[t]
\centering
\footnotesize
\renewcommand{\arraystretch}{1.2}
\setlength{\tabcolsep}{4pt}
\setlength{\minpaycol}{\dimexpr 0.35\textwidth + 2\tabcolsep + \arrayrulewidth \relax}
\begin{tabular}{|>{\centering\arraybackslash}m{0.17\textwidth}|>{\centering\arraybackslash}m{\minpaycol}|>{\centering\arraybackslash}m{\minpaycol}|}
\hline
\hd{\emph{Budgeted objectives}}
& \hd{Identical Tasks} & \hd{Heterogeneous Tasks} \\
\hline
\hd{Min-Budget}
  & \entry{$1$}{Theorem~\ref{thm:lineartime} and Proposition~\ref{prop:sure-success}}
  & \entry{$10$}{Theorem~\ref{thm:min-budget-approx}}; NP-hard (Theorem~\ref{thm:min-budget-np-hard}) \\
\hline
\hd{Budgeted Min-Pay}
  & \entry{$1$}{Theorem~\ref{thm:lineartime} and Proposition~\ref{prop:sure-success}}
  & \entry{$\infty$}{Corollary~\ref{cor:budgeted-min-pay-np-hard}} \\
\hline
\end{tabular}
\caption{\small {\bf Approximation of Min-Budget and Budgeted Min-Pay for independent tasks.} 
}
\label{tab:contrib-budget-objectives-new}
\end{table}

\paragraph{Budgeted Objectives (Section~\ref{sec:min-budget}).}
Unlike Min-Pay, optimal Min-Budget and Budgeted Min-Pay contracts cannot pay only for full success, or even only on a fixed set of performances, since the performances with nonzero payments depend on the instance.
As a result, the agent's expected payment for any given strategy is no longer determined by a single function such as $f$.

\begin{maintheorem}[Computational landscape of the budgeted objectives; informal, see Table~\ref{tab:contrib-budget-objectives-new}]
\label{mthm:budgeted-frontier-new}
\leavevmode
\begin{enumerate}
  \item For identical independent tasks, for both Min-Budget and Budgeted Min-Pay, there exists an optimal contract that is a \emph{threshold} contract,\footnote{Recall that a threshold contract pays the budget when the number of successes exceeds a cutoff, and $0$ below it.} and it can be computed in polynomial time in the input size.
  \item For heterogeneous independent tasks, it is NP-hard to determine the minimum budget, and there is a polynomial time $O(1)$-approximation algorithm for Min-Budget.
  \item Budgeted Min-Pay is NP-hard to approximate within any factor.
\end{enumerate}
\end{maintheorem}

\noindent We also prove that the threshold structure holds for identical tasks under MMLRP (Proposition~\ref{prop:count-threshold-dependent}), which may be of interest for future efficient algorithms beyond independence.

For heterogeneous independent tasks (Part~2 of the above theorem), the reduction from \textsc{Subset Sum} encodes its items as the costs of the tasks, so that the agent gains from shirking on a set of tasks exactly when their costs sum to the target.
Part~3 follows from Part~2, since a budget $B$ admits a contract that implements effort on all tasks exactly when $B \geq \OPTbun{\MinBudget}$, so even deciding whether Budgeted Min-Pay has a feasible contract is NP-hard.
Despite the hardness for heterogeneous tasks, we determine the price of separation exactly:

\begin{maintheorem}[Price of separation of the budgeted objectives; informal, see Table~\ref{tab:contrib-posep} Rows 2 and 3]
\label{mthm:budgeted-posep-new}
\leavevmode
\begin{enumerate}
  \item The price of separation of Min-Budget is $\nTasks$, both for independent tasks and for identical tasks that satisfy MMLRP. Without MMLRP, it is unbounded, already for two identical tasks.
  \item The price of separation of Budgeted Min-Pay is unbounded, already for two identical independent tasks.
\end{enumerate}
\end{maintheorem}

\noindent Part~2 follows from Part~1, since the price of separation of Min-Budget is greater than one, so for some budgets only a bundle contract implements effort on all tasks.
Part~1 is in contrast with Min-Pay, for which the price of separation is unbounded already for two identical tasks under MMLRP.
Intuitively, without a budget, a bundle contract can eliminate the agent's information rent when some performance is more likely under full effort, even though the marginals remain almost the same and so separable contracts pay a high information rent.
In Min-Pay there is no budget and so a single such performance suffices; a budget caps the incentive from each performance, and for identical tasks MMLRP rules out distributions that are far enough apart to get unbounded price of separation.

\subsection{Our Techniques}
\label{sec:techniques}
Designing a multitask contract poses a double challenge, since the contract has $2^{\nTasks}$ payments, one for each performance, and must satisfy $2^{\nTasks}$ IC constraints, one for each strategy. We tackle these one at a time. We first identify conditions under which there is an optimal contract with a simple form. We then use this form to reduce the number of constraints, reduce the problem to a known one, or design approximations. %
Here we demonstrate our approach for Min-Pay and Min-Budget.%

\paragraph{Simple forms (Section~\ref{app:structural}).}
In the standard single-task model, a common assumption is the monotone likelihood ratio property (MLRP), which requires that for every two actions, the likelihood ratio of the higher-cost action to the lower-cost one is non-decreasing in the outcome.
We identify MMLRP as an extension of
MLRP to partially ordered spaces (see Eq.~\eqref{eq:mmlrp} and Definition~\ref{def:mmlrp}). This extension requires MLRP to hold only for \emph{comparable} strategies and performances (in our set-based model, nested ones). To our knowledge, a multivariate extension of MLRP is new to contract theory.\footnote{See Section~\ref{app:mmlrp-literature} for the relation of MMLRP to existing multivariate stochastic orders.}

We apply the lens of MMLRP to identify simple forms of optimal contracts.
In fact, for many of the settings we consider, we are able to use weaker assumptions, but it is instructive to describe how MMLRP implies the simple forms.
Consider a chain of nested performances. By definition of MMLRP, the likelihood ratio of full effort vs.~any other strategy grows with the performance, so better performances are stronger evidence of full effort. This implies that optimal contracts pay as much as possible on the best performances, as the best indicators of full effort. In Min-Pay, where payments are not capped, there is an optimal contract that pays only when all tasks succeed (Lemma~\ref{lem:aon-optimality}). Under a budget, there exists an optimal contract that is a \emph{multivariate threshold} contract, that is, pays the budget on an upward closed set of performances, nothing on a downward closed set, and intermediate amounts only on an antichain between them (Proposition~\ref{prop:mmlrp-antichain}). For identical tasks, this form reduces to a threshold contract (Proposition~\ref{prop:count-threshold-dependent}).

\paragraph{Min-Pay: Reduction to fractional combinatorial optimization.}
Assuming an all-or-nothing structure, the Min-Pay objective is equivalent to finding the smallest payment for full success that implements effort on all tasks, since this is the only performance on which the contract pays. Rearranging the IC constraints of such a contract, the optimal payment is
\begin{equation*}
  t^\star = \max_{\strat \subsetneq \fulleffort} \frac{\cost{\fulleffort} - \cost{\strat}}{f(\fulleffort) - f(\strat)} ,
\end{equation*}
which is a fractional combinatorial optimization problem over the $2^{\nTasks}$ strategies (see Eq.~\eqref{eq:opt-price}). We highlight two implications of this connection: an efficient algorithm for independent tasks, and information-theoretic lower bounds beyond independence.

For independent tasks, we sort the tasks by their \emph{stand-alone payments} $\ck{\task}\pk{\task}/(\pk{\task} - \qk{\task})$, the minimum expected payment that implements effort on each task alone (Lemma~\ref{lem:separable-single}). We prove that it suffices to consider the $\nTasks$ prefixes of this order (Theorem~\ref{thm:price-prefix}), which yields an $O(\nTasks \log \nTasks)$-time algorithm for computing $t^\star$ (Corollary~\ref{cor:minpay-runtime}).

For dependence captured by a non-decreasing $f$, we use ``hide-a-set'' arguments --- a well-known powerful way to prove query lower bounds over set functions. In our context, the modified set function must be the full-success probability function of a valid multitask instance. We show that every strictly increasing $f$ is, up to scaling, the full-success probability of a valid instance with fixed marginals (see Eq.~\eqref{eq:marginal}) that even satisfies MMLRP. Moreover, this encoding is local: changing $f(\strat)$ changes only $\pmid{\cdot}{\strat}$, so an algorithm learns about a hidden set $\strat$ only by querying $\pmid{\cdot}{\strat}$ (Lemma~\ref{lem:realize-f-mmlrp}). For general~$f$, a similar encoding satisfies Strongest Indicator (see Eq.~\eqref{eq:max-lr}) instead of MMLRP (Lemma~\ref{lem:realize-f-max-lr}). %

\paragraph{Min-Budget: Approximation via Min-Variance Contracts.}
Since Min-Budget is NP-hard for heterogeneous tasks (Theorem~\ref{thm:min-budget-np-hard}), we turn to approximation. Our approximation rests on two ingredients. The first is a Min-Variance contract, which for independent tasks is separable and efficiently computable (Lemma~\ref{lem:min-variance}). The second is three simple operations, \emph{clipping}, \emph{shifting} and \emph{rescaling} (Figure~\ref{fig:clip-shift-rescale}), which cap the budget while still implementing full effort. Hence our approximate contract is a simple modification of a simple contract.

The payment of a contract is a function of the performance, which is a random variable, hence the payment is a random variable as well. A Min-Variance contract (Definition~\ref{def:min-variance}) minimizes the variance of its payment under full effort among all contracts that implement full effort.
We use a connection between the variance of a random variable and the size of its support, that is, a random variable supported on an interval of length $B$ has variance at most $B^2/4$. The payment of an optimal Min-Budget contract is supported on $[0, \OPTbun{\MinBudget}]$, so its variance is at most $(\OPTbun{\MinBudget})^2/4$. A Min-Variance contract has a lower variance by definition, so $\OPTbun{\MinBudget} \geq 2 \sigma$ for $\sigma$ the standard deviation of its payment (Lemma~\ref{lem:min-budget-lower-bound}).

We clip the payments of a Min-Variance contract to a window $[a, b]$ and shift them down by $a$, which caps the budget at $b - a$. We show that against every strategy, the fraction of the incentive lost is bounded by the tail probabilities of the payment leaving the window.
We carefully choose $a$ and $b$ such that $b - a$ is proportional to a suitable $L$ with $\sigma \le L \le \OPTbun{\MinBudget}$ (Lemma~\ref{lem:min-budget-lower-bound}). Using concentration bounds, we bound the tail probabilities for this window, and hence the fraction of the incentive lost, by a constant strictly smaller than one.
Rescaling then results in a contract that implements full effort, which yields an efficient constant-factor approximation for Min-Budget (Theorem~\ref{thm:min-budget-approx}).

\definecolor{figbar}{HTML}{4A8CAB}
\definecolor{figwindow}{HTML}{F2D4D0}
\definecolor{figline}{HTML}{9B1B1E}
\definecolor{figaxis}{HTML}{000000}
\begin{figure}[t]
\centering
\begin{tikzpicture}[x=0.7cm, y=0.7cm, font=\small,
    axis/.style={->, figaxis, thick},
    level/.style={dashed, figline, thick},
    lab/.style={figline},
    move/.style={->, figaxis, thick}]
  \def\heights{0.30,0.55,0.85,1.25,1.55,1.85,2.25,2.60,2.95,3.30}
  \def\a{0.9}
  \def\b{2.4}
  \def\lam{1.4}
  \begin{scope}
    \fill[figwindow] (0, \a) rectangle (3.7, \b);
    \foreach \h [count=\i] in \heights {
      \fill[figbar] ({0.34*\i - 0.13}, 0) rectangle ({0.34*\i + 0.13}, \h);
    }
    \draw[level] (0, \a) -- (3.7, \a) node[lab, right] {$a$};
    \draw[level] (0, \b) -- (3.7, \b) node[lab, right] {$b$};
    \draw[axis] (0, 0) -- (3.9, 0);
    \draw[axis] (0, 0) -- (0, 3.6);
    \node[below] at (1.95, 0) {performance};
    \node[rotate=90, above] at (0, 1.8) {payment};
  \end{scope}
  \draw[move] (4.4, 1.65) -- node[above] {clip \& shift} (6.4, 1.65);
  \begin{scope}[shift={(7.5,0)}]
    \foreach \h [count=\i] in \heights {
      \pgfmathsetmacro{\c}{min(max(\h, \a), \b) - \a}
      \fill[figbar] ({0.34*\i - 0.13}, 0) rectangle ({0.34*\i + 0.13}, \c);
    }
    \draw[level] (0, \b - \a) -- (3.7, \b - \a) node[lab, right] {$b - a$};
    \draw[axis] (0, 0) -- (3.9, 0);
    \draw[axis] (0, 0) -- (0, 3.6);
    \node[below] at (1.95, 0) {performance};
    \node[rotate=90, above] at (0, 1.8) {payment};
  \end{scope}
  \draw[move] (13.0, 1.65) -- node[above] {rescale} (14.6, 1.65);
  \begin{scope}[shift={(15.5,0)}]
    \foreach \h [count=\i] in \heights {
      \pgfmathsetmacro{\c}{\lam * (min(max(\h, \a), \b) - \a)}
      \fill[figbar] ({0.34*\i - 0.13}, 0) rectangle ({0.34*\i + 0.13}, \c);
    }
    \draw[level] (0, {\lam * (\b - \a)}) -- (3.7, {\lam * (\b - \a)}) node[lab, right] {$\lambda (b - a)$};
    \draw[axis] (0, 0) -- (3.9, 0);
    \draw[axis] (0, 0) -- (0, 3.6);
    \node[below] at (1.95, 0) {performance};
    \node[rotate=90, above] at (0, 1.8) {payment};
  \end{scope}
\end{tikzpicture}
\caption{Clipping and shifting a contract to the window $[a, b]$, and then rescaling it by $\lambda$, drawn for simplicity over an ordered performance space.}
\label{fig:clip-shift-rescale}
\end{figure}
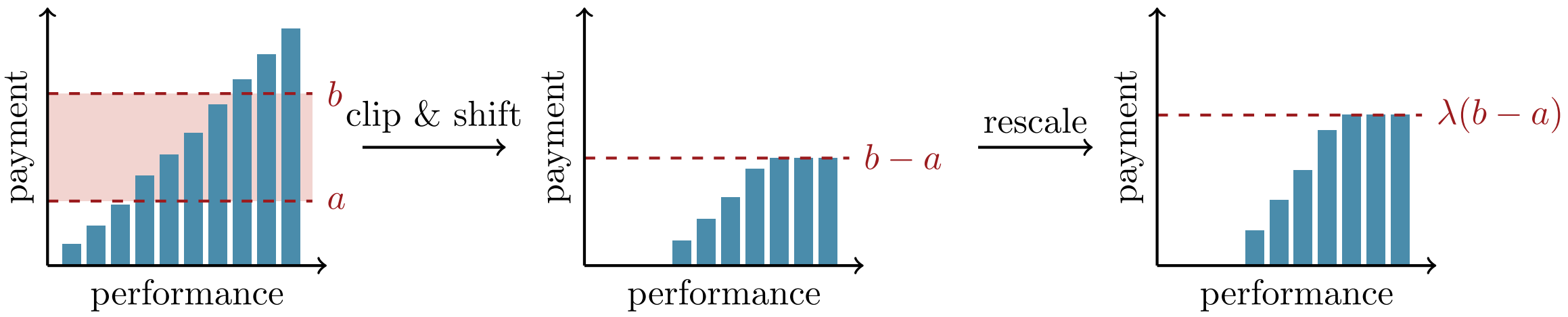

\section{Min-Pay}
\label{sec:minpay}

In this section we consider the Min-Pay objective. We first show that when success on all tasks is the strongest indicator of full effort (Eq.~\eqref{eq:max-lr}), there exists an optimal contract that is AoN (Definition~\ref{def:aon}). For independent tasks, we utilize this structure to find an optimal contract in near-linear time, and show that the price of separation is $\nTasks$. We then drop the independence assumption and give conditions under which finding an optimal contract remains tractable, and when it does not, we give approximation algorithms with matching lower bounds. Finally, we show that beyond independence the price of separation is unbounded, even for two identical tasks under MMLRP.

\begin{definition}[AoN contract]
\label{def:aon}
An \emph{all-or-nothing (AoN) contract} is a bundle contract with a single nonzero payment for success in all tasks, i.e., $t(\perf) = 0$ for every $\perf \subsetneq \fullsuccess$.
\end{definition}

\begin{lemma}
\label{lem:aon-optimality}
If success on all tasks is the strongest indicator of full effort (Eq.~\eqref{eq:max-lr}), there is an optimal Min-Pay contract that is AoN.
\end{lemma}

\begin{proof}
By Corollary~\ref{cor:full-effort-implementable} full effort is implementable, so an optimal contract exists. Let $t$ be one and let $\tilde{t}$ be the AoN contract with the same expected payment under full effort, $\tilde{t}(\fullsuccess) = \Ex{\fulleffort}{t(\perf)} /\pmid{\fullsuccess}{\fulleffort}$. For every deviation $\strat \subsetneq \fulleffort$,
\begin{equation*}
  \cost{\fulleffort} - \cost{\strat}
  \leq \sum_{\perf \in \Perfs} t(\perf) \bigl( \pmid{\perf}{\fulleffort} - \pmid{\perf}{\strat} \bigr)
  \leq \sum_{\perf \in \Perfs} t(\perf) \pmid{\perf}{\fulleffort} \left( 1 - \frac{\pmid{\fullsuccess}{\strat}}{\pmid{\fullsuccess}{\fulleffort}} \right)
  = \tilde{t}(\fullsuccess) \bigl( \pmid{\fullsuccess}{\fulleffort} - \pmid{\fullsuccess}{\strat} \bigr) ,
\end{equation*}
where the first inequality is the IC constraint of $t$ against $\strat$ and the second holds since success on all tasks maximizes the likelihood ratio (Eq.~\eqref{eq:max-lr}). The right-hand side is the agent's gain from full effort over $\strat$ under $\tilde{t}$, so $\tilde{t}$ implements full effort, at the same expected payment as $t$.
\end{proof}

\subsection{Independent Tasks}
\label{subsec:min-pay-independent}

\subsubsection{Identical Tasks}

This case was studied by Laux~\cite{laux2001limited}, who gave a closed form for the optimal contract, and we include it with a short proof sketch for completeness.

\begin{proposition}[Laux~\cite{laux2001limited}]
\label{prop:laux}
For identical independent tasks, the optimal Min-Pay contract is AoN and pays
\begin{equation*}
  t(\fullsuccess) = \frac{\cost{\fulleffort}}{\pmid{\fullsuccess}{\fulleffort} - \pmid{\fullsuccess}{\fullshirk}} = \frac{\nTasks c}{\pid^{\nTasks} - \qid^{\nTasks}} ,
  \qquad \text{so} \qquad
  \OPTbun{\MinPay} = \frac{\nTasks c}{1 - (\qid/\pid)^{\nTasks}} .
\end{equation*}
\end{proposition}

\emph{Proof sketch.} Laux~\cite{laux2001limited} shows that some optimal contract is AoN. Against a strategy $\strat$ with effort on $\ell < \nTasks$ tasks, it implements full effort if and only if $t(\fullsuccess) \bigl( \pmid{\fullsuccess}{\fulleffort} - \pmid{\fullsuccess}{\strat} \bigr) \geq \cost{\fulleffort} - \cost{\strat}$, where $\pmid{\fullsuccess}{\strat} = \pid^{\ell} \qid^{\nTasks - \ell}$ and $\cost{\fulleffort} - \cost{\strat} = (\nTasks - \ell) c$. The probability $\pid^{\ell} \qid^{\nTasks - \ell}$ that all tasks succeed is convex in $\ell$, so the only binding constraint is the IC constraint against shirking on all tasks, $t(\fullsuccess) \bigl( \pmid{\fullsuccess}{\fulleffort} - \pmid{\fullsuccess}{\fullshirk} \bigr) \geq \cost{\fulleffort}$, which gives $t(\fullsuccess)$.

\begin{corollary}
\label{cor:linear-time-identical}
For identical independent tasks, the optimal Min-Pay contract and its expected payment can be computed in $O(1)$ time.
\end{corollary}

\begin{proof}
By Proposition~\ref{prop:laux}, we can return the closed form, whose representation is polynomial in the size of the instance.
\end{proof}

\subsubsection{Heterogeneous Tasks}
\label{subsec:min-pay-heterogeneous}

Unlike identical tasks, heterogeneous tasks admit no closed form. Though there are exponentially many IC constraints, we prove that it suffices to consider $\nTasks$ of them, which gives an $O(\nTasks \log \nTasks)$ algorithm.

By Lemma~\ref{lem:aon-optimality} some optimal contract is AoN, and an AoN contract implements full effort if and only if $t(\fullsuccess) \bigl( \pmid{\fullsuccess}{\fulleffort} - \pmid{\fullsuccess}{\strat} \bigr) \geq \cost{\fulleffort} - \cost{\strat}$ for every $\strat \subsetneq \fulleffort$. Thus, we define the incentive price of a deviation as the smallest payment for success on all tasks that deters it.

\begin{definition}[Incentive price]
\label{def:incentive-price}
The \emph{incentive price} of a strategy $\strat \subsetneq \fulleffort$ is
\begin{equation*}
  \theta(\strat) := \frac{\cost{\fulleffort} - \cost{\strat}}{\pmid{\fullsuccess}{\fulleffort} - \pmid{\fullsuccess}{\strat}} .
\end{equation*}
\end{definition}

\noindent The incentive price is always well defined, since its denominator is positive by Eqs.~\eqref{eq:max-lr} and~\eqref{eq:marginal}: for $\task \notin \strat$, summing $\pmid{\perf}{\strat} \geq \pmid{\perf}{\fulleffort} \pmid{\fullsuccess}{\strat}/\pmid{\fullsuccess}{\fulleffort}$ over the performances in which $\task$ succeeds gives $\pmid{\fullsuccess}{\strat}/\pmid{\fullsuccess}{\fulleffort} \leq \qk{\task}/\pk{\task} < 1$.

Using Definition \ref{def:incentive-price}, an AoN contract implements full effort if and only if its payment for success on all tasks is at least every incentive price, so the optimal payment for success on all tasks and the optimum are
\begin{equation}
\label{eq:opt-price}
  t^\star := \max_{\strat \subsetneq \fulleffort} \theta(\strat) ,
  \qquad
  \OPTbun{\MinPay} = \pmid{\fullsuccess}{\fulleffort} \, t^\star .
\end{equation}
We say that a deviation $\strat$ \emph{binds} if $\theta(\strat) = t^\star$. We call $\emptyset$ \emph{full shirking} and the deviations $\fulleffort \setminus \{\task\}$ \emph{single shirks}.

\begin{definition}[Stand-alone payment]
\label{def:standalone-payment}
The \emph{stand-alone payment} of a task $\task$ is $\ck{\task} / (1 - \qk{\task} / \pk{\task})$.
\end{definition}

\noindent By Lemma~\ref{lem:separable-single}, the stand-alone payment of $\task$ is the optimal Min-Pay for $\task$ alone, that is, the least expected payment that implements effort on $\task$ when it is the only task. 
Stand-alone payments also act as thresholds in bundle contracts. Under an AoN contract, the agent adds a task to his strategy exactly when his expected payment after adding it is at least the task's stand-alone payment (Eq.~\eqref{eq:marginal-gain}). This threshold structure underlies the following theorem.

\begin{theorem}
\label{thm:price-prefix}
Let $\task_{(1)}, \ldots, \task_{(\nTasks)}$ be the tasks in ascending order of stand-alone payment (Definition~\ref{def:standalone-payment}), with ties broken arbitrarily. 
Then
\begin{equation*}
  t^\star = \max_{0 \leq \ell < \nTasks} \theta(\strat_{\ell}) ,
  \qquad \text{where } \strat_{\ell} := \{\task_{(1)}, \ldots, \task_{(\ell)}\} .
\end{equation*}
\end{theorem}

\begin{proof}
The maximum is at most $t^\star$ by Eq.~\eqref{eq:opt-price}, since every $\strat_{\ell}$ with $\ell < \nTasks$ is a deviation. For the converse, fix an AoN contract $t$, a strategy $\strat$ and a task $\task \notin \strat$. By independence, $\Ex{\strat}{t(\perf)} = t(\fullsuccess) \pmid{\fullsuccess}{\strat} = \Ex{\strat \cup \{\task\}}{t(\perf)} \qk{\task} / \pk{\task}$, so the agent's gain from adding $\task$ to $\strat$ is
\begin{equation}
\label{eq:marginal-gain}
  \begin{aligned}
  &\bigl( \Ex{\strat \cup \{\task\}}{t(\perf)} - \cost{\strat \cup \{\task\}} \bigr) - \bigl( \Ex{\strat}{t(\perf)} - \cost{\strat} \bigr) \\
  &= \Bigl( 1 - \frac{\qk{\task}}{\pk{\task}} \Bigr) \Bigl( \Ex{\strat \cup \{\task\}}{t(\perf)} - \frac{\ck{\task}}{1 - \qk{\task} / \pk{\task}} \Bigr) .
  \end{aligned}
\end{equation}
That is, the agent weakly prefers $\strat \cup \{\task\}$ to $\strat$ exactly when the stand-alone payment of $\task$ is at most his expected payment after adding it.

Now let $t$ be the AoN contract paying $t^\star$ for success on all tasks, and let $\strat^\star$ be a smallest best response to $t$. Since $t$ is optimal, $\fulleffort$ is a best response to $t$, and by Eq.~\eqref{eq:opt-price} some deviation $\strat$ has $\theta(\strat) = t^\star$, so $\strat$ is a best response as well. Thus $\strat^\star \neq \fulleffort$ and $\theta(\strat^\star) = t^\star$. For $\task \in \strat^\star$, the strategy $\strat^\star \setminus \{\task\}$ has fewer tasks than $\strat^\star$, so by minimality it is not a best response, and the agent strictly prefers $\strat^\star$ to it. By Eq.~\eqref{eq:marginal-gain}, this implies that the stand-alone payment of $\task$ is strictly less than $\Ex{\strat^\star}{t(\perf)}$. For $\task \notin \strat^\star$, the agent weakly prefers $\strat^\star$ to $\strat^\star \cup \{\task\}$, since $\strat^\star$ is a best response, so again by Eq.~\eqref{eq:marginal-gain} the stand-alone payment of $\task$ is at least $\Ex{\strat^\star \cup \{\task\}}{t(\perf)} \geq \Ex{\strat^\star}{t(\perf)}$. So
\begin{equation*}
  \strat^\star = \{ \task \in \Tasks : \text{the stand-alone payment of } \task \text{ is less than } \Ex{\strat^\star}{t(\perf)} \} ,
\end{equation*}
which is a prefix under every tie-breaking of the sort. Hence $\strat^\star = \strat_{\ell}$ for $\ell = |\strat^\star| < \nTasks$, and $t^\star = \theta(\strat^\star) \leq \max_{0 \leq \ell < \nTasks} \theta(\strat_{\ell})$.
\end{proof}

\begin{remark}
\label{rem:equal-prices}
If all tasks share one stand-alone payment (Definition~\ref{def:standalone-payment}), then in the proof of Theorem~\ref{thm:price-prefix} the smallest best response $\strat^\star$ is $\emptyset$. Hence only full shirking binds, and
\begin{equation*}
  \OPTbun{\MinPay} = \pmid{\fullsuccess}{\fulleffort} \, \theta(\emptyset) = \frac{\cost{\fulleffort}}{1 - \prod_{\task \in \Tasks} \qk{\task} / \pk{\task}} .
\end{equation*}
Identical tasks share the stand-alone payment $c \pid / (\pid - \qid)$, so this recovers Proposition~\ref{prop:laux} of Laux~\cite{laux2001limited}, and extends it to heterogeneous tasks.
\end{remark}

\begin{algorithm}[t]
\caption{An optimal Min-Pay contract for heterogeneous independent tasks}
\label{alg:minpay-heterogeneous}
\KwIn{an instance $I$ with independent tasks.}
\KwOut{the payment $t^\star$ for success on all tasks of an optimal contract.}
Sort the tasks by ascending $\ck{\task} \pk{\task} / (\pk{\task} - \qk{\task})$\;
$\pmid{\fullsuccess}{\strat_{\nTasks}} \gets \prod_{\task \in \Tasks} \pk{\task}$;\quad $\cost{\strat_{\nTasks}} \gets \cost{\fulleffort}$\tcp*{$\strat_{\nTasks} = \fulleffort$}
\For{$\ell = \nTasks - 1, \ldots, 0$}{
  $\pmid{\fullsuccess}{\strat_{\ell}} \gets \pmid{\fullsuccess}{\strat_{\ell + 1}} \qk{\task_{(\ell + 1)}} / \pk{\task_{(\ell + 1)}}$;\quad $\cost{\strat_{\ell}} \gets \cost{\strat_{\ell + 1}} - \ck{\task_{(\ell + 1)}}$\;
  $\theta(\strat_{\ell}) \gets \frac{\cost{\fulleffort} - \cost{\strat_{\ell}}}{\pmid{\fullsuccess}{\fulleffort} - \pmid{\fullsuccess}{\strat_{\ell}}}$\;
}
\Return{$t^\star := \max_{0 \leq \ell < \nTasks} \theta(\strat_{\ell})$}\;
\end{algorithm}

\begin{corollary}
\label{cor:minpay-runtime}
The contract paying the output $t^\star$ of Algorithm~\ref{alg:minpay-heterogeneous} for success on all tasks is an optimal Min-Pay contract for heterogeneous independent tasks, and the algorithm runs in $O(\nTasks \log \nTasks)$ time.
\end{corollary}

\begin{proof}
Removing $\task_{(\ell + 1)}$ from $\strat_{\ell + 1}$ gives $\strat_{\ell}$, so by independence the loop computes $\pmid{\fullsuccess}{\strat_{\ell}}$ and $\cost{\strat_{\ell}}$ correctly, and hence $\theta(\strat_{\ell})$ by Definition~\ref{def:incentive-price}. The algorithm therefore returns the maximum of Theorem~\ref{thm:price-prefix}. Sorting takes $O(\nTasks \log \nTasks)$ time and everything else $O(\nTasks)$.
\end{proof}

\subsubsection{Price of Separation}
\label{subsec:min-pay-posep}

\begin{theorem}
\label{thm:min-pay-posep}
Under independence, the price of separation of Min-Pay, as defined in Definition~\ref{def:posep}, is $\nTasks$.
\end{theorem}

\begin{proof}
\emph{Upper bound.} 
By independence, the stand-alone payment of every task $\task$ (Definition~\ref{def:standalone-payment}) satisfies
\begin{equation*}
  \frac{\ck{\task}}{1 - \qk{\task} / \pk{\task}}
  = \pmid{\fullsuccess}{\fulleffort} \, \theta(\fulleffort \setminus \{\task\})
  \leq \pmid{\fullsuccess}{\fulleffort} \, t^\star
  = \OPTbun{\MinPay} ,
\end{equation*}
where the inequality is Eq.~\eqref{eq:opt-price}. By Lemma~\ref{lem:separable-single}, $\OPTsep{\MinPay}$ is the sum of the stand-alone payments, so summing over the tasks shows that $\OPTsep{\MinPay} \leq \nTasks \cdot \OPTbun{\MinPay}$.

\emph{Lower bound.} If $\nTasks = 1$, the two optima coincide. Otherwise, fix $\varepsilon \in (0, 1)$ and take $\nTasks$ identical tasks with $\pid = 1$ and $\qid = (1 - \varepsilon)^{1/(\nTasks - 1)}$. By Lemma~\ref{lem:separable-single}, $\OPTsep{\MinPay} = \nTasks \pid c / (\pid - \qid) = \nTasks c / (1 - \qid / \pid)$. Together with the closed form of Laux~\cite{laux2001limited} (Proposition~\ref{prop:laux}),
\begin{equation*}
  \frac{\OPTsep{\MinPay}}{\OPTbun{\MinPay}}
  = \frac{1 - (\qid / \pid)^{\nTasks}}{1 - \qid / \pid}
  = \sum_{\ell = 0}^{\nTasks - 1} \Bigl( \frac{\qid}{\pid} \Bigr)^{\ell}
  \geq \nTasks \Bigl( \frac{\qid}{\pid} \Bigr)^{\nTasks - 1}
  = (1 - \varepsilon) \nTasks .
\end{equation*}
As $\varepsilon$ is arbitrary, the supremum in Definition~\ref{def:posep} is $\nTasks$.
\end{proof}

Bundling also brings the optimal payment close to the first-best cost $\cost{\fulleffort}$ as the number of tasks grows, which Laux~\cite{laux2001limited} showed for identical tasks. The following proposition extends this to heterogeneous tasks.

\begin{proposition}[Convergence to first best under bounded parameters]
\label{prop:first-best}
For every sequence of sets of independent tasks with bounded parameters, that is, for which there are constants $0 < \ck{\min} \leq \ck{\max}$ and $\rho < 1$ such that $\ck{\min} \leq \ck{\task} \leq \ck{\max}$ and $\qk{\task} / \pk{\task} \leq \rho$ for every task $\task$ of every set, the optimal expected payment converges to the first-best cost:
\begin{equation*}
  1 \leq \frac{\OPTbun{\MinPay}}{\cost{\fulleffort}} \xrightarrow{\ \nTasks \to \infty\ } 1 .
\end{equation*}
\end{proposition}

The proof is in Appendix~\ref{app:first-best-min-pay}.

\subsection{Beyond Independence}
\label{subsec:beyond-independence}

We now drop the independence assumption and ask when finding an optimal contract remains tractable. We first assume that success on all tasks is the strongest indicator of full effort (Eq.~\eqref{eq:max-lr}), so Lemma~\ref{lem:aon-optimality} still applies and we restrict our attention to AoN contracts. Our analysis is therefore based on the probability that all tasks succeed.

\begin{definition}[Full-success probability]
\label{def:full-success}
The \emph{full-success probability} of a strategy $\strat$ is $f(\strat) := \pmid{\fullsuccess}{\strat}$, the probability that all tasks succeed when the agent works on $\strat$.
\end{definition}

Since we have value-query access to $\pmid{\cdot}{\strat}$, each evaluation of $f$ can be done with a single value query, so our analysis is based on value-query access to $f$, and we denote by $\vqtime$ the time of one value query. We consider four classes of $f$:
\begin{itemize}
  \item $f$ is \emph{submodular} if $f(A) + f(B) \ge f(A \cup B) + f(A \cap B)$ for all $A, B \subseteq \Tasks$, that is, the tasks are substitutes;
  \item $f$ is \emph{supermodular} if the reverse inequality holds, that is, the tasks are complements;
  \item $f$ is \emph{non-decreasing} if $f(A) \le f(B)$ whenever $A \subseteq B$;
  \item $f$ is \emph{general} if no restriction is imposed on it.
\end{itemize}

For identical tasks, an optimal contract can be found efficiently when $f$ is submodular (Proposition~\ref{prop:correlated-identical-submodular}) or supermodular (Proposition~\ref{prop:correlated-identical}). When $f$ is non-decreasing, finding it exactly requires exponentially many value queries in the size of the instance (Proposition~\ref{prop:query-hardness-identical}), but there is an FPTAS (Proposition~\ref{prop:query-approx-identical}). For general $f$, no finite approximation factor is achievable with fewer than exponentially many value queries (Proposition~\ref{prop:general-f-identical}).
For heterogeneous tasks there are efficient algorithms when $f$ is submodular or supermodular (Propositions~\ref{prop:correlated-submodular} and~\ref{prop:correlated-supermodular}). When $f$ is non-decreasing, $\Theta(\nTasks / \log \nTasks)$ is the best approximation factor achievable with polynomially many value queries (Corollary~\ref{cor:query-inapprox} and Proposition~\ref{prop:query-approx}). For general $f$, no finite factor is achievable with polynomially many value queries (Proposition~\ref{prop:general-f-heterogeneous}).

\subsubsection{Identical Tasks}
\label{subsec:correlated-identical}

Since the tasks are identical and every permutation fixes $\fullsuccess$, $f(\strat)$ depends on $\strat$ only through $|\strat|$, and we write $f(\ell)$ for its value at any $\strat$ with $|\strat| = \ell$. In particular, $f(\strat)$ is submodular exactly when $f(\ell)$ is concave in $\ell$, and supermodular exactly when it is convex. The incentive price of a strategy, too, depends on it only through its size, so by Definition~\ref{def:incentive-price}
\begin{equation}
\label{eq:theta-identical}
  \theta(\ell) = c \, \frac{\nTasks - \ell}{f(\nTasks) - f(\ell)} .
\end{equation}

\begin{proposition}
\label{prop:correlated-identical-submodular}
If $f(\ell)$ is concave in $\ell$, an optimal Min-Pay contract can be found in $O(\vqtime)$ time.
\end{proposition}

\begin{proof}
Since $f(\ell)$ is concave, its marginals are non-increasing, so $f(\nTasks) - f(\ell) \geq (\nTasks - \ell) \bigl( f(\nTasks) - f(\nTasks - 1) \bigr)$. Substituting this into Eq.~\eqref{eq:theta-identical} gives $\theta(\ell) \leq \theta(\nTasks - 1)$ for every $\ell < \nTasks$, so the single shirks bind and $t^\star = \theta(\nTasks - 1)$ by Eq.~\eqref{eq:opt-price}. By Lemma~\ref{lem:aon-optimality}, the AoN contract paying $\theta(\nTasks - 1)$ for success on all tasks is optimal, and computing it takes two value queries, $f(\nTasks)$ and $f(\nTasks - 1)$, and $O(1)$ further time.
\end{proof}

The supermodular case already appears in \cite{zhao2008all,chen2012all}, and we include a short proof for completeness.\footnote{Chen~\cite{chen2012all} states Proposition~1 in a more general setting, with heterogeneous tasks and a general signal, but its proof holds only when full shirking binds, which in our setting is not guaranteed for heterogeneous tasks. For a concrete counterexample with heterogeneous tasks, see Appendix~\ref{app:chen-heterogeneous}.}

\begin{proposition}[Zhao~\cite{zhao2008all}; Chen~\cite{chen2012all}]
\label{prop:correlated-identical}
If $f(\ell)$ is convex in $\ell$, an optimal Min-Pay contract can be found in $O(\vqtime)$ time.
\end{proposition}

\begin{proof}
Since $f(\ell)$ is convex, its marginals are non-decreasing, so the $\nTasks - \ell$ marginals that sum to $f(\nTasks) - f(\ell)$ are the largest ones, and $f(\nTasks) - f(\ell) \geq (\nTasks - \ell) \bigl( f(\nTasks) - f(0) \bigr) / \nTasks$. Substituting this into Eq.~\eqref{eq:theta-identical} gives $\theta(\ell) \leq \theta(0)$ for every $\ell < \nTasks$, so full shirking binds and $t^\star = \theta(0)$ by Eq.~\eqref{eq:opt-price}. By Lemma~\ref{lem:aon-optimality}, the AoN contract paying $\theta(0)$ for success on all tasks is optimal, and computing it takes two value queries, $f(\nTasks)$ and $f(0)$, and $O(1)$ further time.
\end{proof}

\begin{remark}
Under independence, $f(\ell) = \pid^{\ell} \qid^{\nTasks - \ell}$ is convex in $\ell$, so $f$ is supermodular, and Proposition~\ref{prop:correlated-identical} recovers Proposition~\ref{prop:laux}.
\end{remark}

We now show that for non-decreasing $f$, no algorithm that uses value queries finds the optimal contract on every instance in polynomial time, since such an algorithm needs $\Omega(\nTasks)$ value queries, exponentially many in the size of an identical instance. This holds already under MMLRP, which implies that $f$ is non-decreasing.

\begin{observation}
\label{obs:mmlrp-monotone}
If $P$ satisfies MMLRP, then its full-success probability $f$ is non-decreasing.
\end{observation}

\begin{proof}
Let $\task \notin \strat$. Definition~\ref{def:mmlrp} for the strategies $\strat \subseteq \strat \cup \{\task\}$ and the performances $\perf \subseteq \fullsuccess$ implies $f(\strat \cup \{\task\}) \pmid{\perf}{\strat} \geq \pmid{\perf}{\strat \cup \{\task\}} f(\strat)$. Summing over the performances $\perf$ in which $\task$ succeeds gives $\qk{\task} f(\strat \cup \{\task\}) \geq \pk{\task} f(\strat)$ by Eq.~\eqref{eq:marginal}, so $f(\strat) \leq (\qk{\task} / \pk{\task}) f(\strat \cup \{\task\}) \leq f(\strat \cup \{\task\})$.
\end{proof}

The proof compares two instances that satisfy MMLRP whose functions $f$ differ but whose marginals are equal, and the following lemma constructs them.

\begin{lemma}[Every strictly increasing function can be translated into an MMLRP instance]
\label{lem:realize-f-mmlrp}
Let $\nTasks \geq 2$, let $f \colon 2^{\Tasks} \to [0, 1]$ be strictly increasing, and let $\delta > 0$ satisfy
\begin{equation}
\label{eq:min-step}
  f(\strat \cup \{k\}) - f(\strat) \geq \delta \qquad \text{for every } \strat \subsetneq \Tasks \text{ and } k \notin \strat ,
\end{equation}
and let
\begin{equation}
\label{eq:canonical-choice}
  p = \frac{1}{\nTasks} ,
  \qquad
  q = p \left( 1 - \frac{\delta}{f(\fulleffort)} \right) ,
  \qquad
  \lambda = \frac{\delta}{6 \nTasks^{2} f(\fulleffort)^{2}} .
\end{equation}
Then there exists $P$ with marginals $\pk{k} = p$ and $\qk{k} = q$ for every task $k$ and in which all tasks succeed with probability $\lambda f$, such that:
\begin{enumerate}[label=(\alph*)]
  \item $P$ satisfies MMLRP, and its optimum (Eq.~\eqref{eq:opt-price}) is that of $f$;
  \item for every strategy $\strat$, the distribution $\pmid{\cdot}{\strat}$ depends only on $\strat$, $f(\strat)$, $\nTasks$, $f(\fulleffort)$ and $\delta$;
  \item if $f$ depends on a strategy only through its size, then $P$ has identical tasks.
\end{enumerate}
\end{lemma}

\begin{proof}
The proof has two steps. We first show that the family in Eq.~\eqref{eq:general-family} built from a function satisfying Eq.~\eqref{eq:min-step} satisfies MMLRP whenever three conditions hold, and then that $\lambda f$ meets them.

For a function $f \colon 2^{\Tasks} \to [0, 1]$ and probabilities $p$ and $q$, consider for every strategy $\strat$ the distribution
\begin{equation}
\label{eq:general-family}
\begin{gathered}
  \pmid{\fullsuccess}{\strat} = f(\strat) ,
  \qquad
  \pmid{\{k\}}{\strat} = \begin{cases} p - \pmid{\fullsuccess}{\strat} & k \in \strat , \\ q - \pmid{\fullsuccess}{\strat} & k \notin \strat , \end{cases}
  \\
  \pmid{\fullfailure}{\strat} = 1 - |\strat| p - \lvert \Tasks \setminus \strat \rvert q + (\nTasks - 1)\pmid{\fullsuccess}{\strat} ,
\end{gathered}
\end{equation}
and $\pmid{\perf}{\strat} = 0$ for every other performance $\perf \in \Perfs$.

\emph{Step 1: MMLRP under three conditions.} Suppose that $p > q > 0$, that $f$ satisfies Eq.~\eqref{eq:min-step} and
\begin{equation*}
  \text{(i) } p \leq \frac{1}{\nTasks} ,
  \qquad
  \text{(ii) } 1 - \frac{\delta}{f(\fulleffort)} \leq \frac{q}{p} ,
  \qquad
  \text{(iii) } 2 f(\fulleffort) \leq (p - q) \bigl( q - f(\fulleffort) \bigr) .
\end{equation*}
Each $\pmid{\cdot}{\strat}$ is a valid distribution. First, the entries of Eq.~\eqref{eq:general-family} sum to one:
\begin{equation*}
  f(\strat) + |\strat| \bigl( p - f(\strat) \bigr) + \lvert \Tasks \setminus \strat \rvert \bigl( q - f(\strat) \bigr) + \pmid{\fullfailure}{\strat}
  = f(\strat) - \nTasks f(\strat) + (\nTasks - 1) f(\strat) + 1
  = 1 .
\end{equation*}
Secondly they are non-negative: $\pmid{\fullfailure}{\strat} \geq 1 - \nTasks p \geq 0$ by (i), and $\pmid{\{k\}}{\strat} \geq q - f(\fulleffort) > 0$ by (iii), whose right-hand side is positive only if $q > f(\fulleffort)$.

The marginals hold, since task $k$ succeeds on the performances $\{k\}$ and $\fullsuccess$ alone, so its success probability under $\strat$ is $\pmid{\{k\}}{\strat} + f(\strat)$, which is $p$ if $k \in \strat$ and $q$ if $k \notin \strat$, and under the family all tasks succeed with probability $f$.

Since for all performances besides success on all tasks, success on a single task and full failure, the probabilities of the performances under all strategies are zero, MMLRP reduces to the two inequalities
\begin{align}
  \label{eq:general-first}
  \pmid{\{k\}}{\strat} \pmid{\fullfailure}{\strat'} &\leq \pmid{\fullfailure}{\strat} \pmid{\{k\}}{\strat'} ,
  \\
  \label{eq:general-second}
  \pmid{\fullsuccess}{\strat} \pmid{\{k\}}{\strat'} &\leq \pmid{\{k\}}{\strat} \pmid{\fullsuccess}{\strat'} ,
\end{align}
for every $\strat \subsetneq \Tasks$, $k' \notin \strat$, $\strat' = \strat \cup \{k'\}$ and $k \in \Tasks$.

\emph{Inequality \eqref{eq:general-second}.} Write $z$ for the common value $p$ or $q$ of the marginal of $k$ under $\strat$ and $\strat'$ when $k \ne k'$. Then Eq.~\eqref{eq:general-second} can be re-written as $f(\strat) \bigl( z - f(\strat') \bigr) \leq \bigl( z - f(\strat) \bigr) f(\strat')$, that is, $z f(\strat) \leq z f(\strat')$, which is monotonicity of $f$. For $k = k'$ it can be rewritten as $f(\strat) \bigl( p - f(\strat') \bigr) \leq \bigl( q - f(\strat) \bigr) f(\strat')$, that is, $p f(\strat) \leq q f(\strat')$, or $f(\strat)/f(\strat') \leq q/p$. Thus it is implied by (ii), since $f(\strat')-f(\strat)\geq \delta$ by Eq.~\eqref{eq:min-step} and $f(\strat') \leq f(\fulleffort)$, so $f(\strat)/f(\strat') = 1 - \bigl( f(\strat') - f(\strat) \bigr)/f(\strat') \leq 1 - \delta/f(\fulleffort) \leq q/p$, where the last inequality is (ii). And since $\delta > 0$ by the strict monotonicity, (ii) can still hold with $p > q$ as we need.

\emph{Inequality \eqref{eq:general-first}.} Passing from $\strat$ to $\strat'$ raises the marginal of $k'$ from $q$ to $p$ and raises $f$ by $\Delta = f(\strat') - f(\strat)$, so by Eq.~\eqref{eq:general-family}
\begin{equation}
\label{eq:general-empty-step}
  \pmid{\fullfailure}{\strat'}
  = 1 - \bigl( |\strat| + 1 \bigr) p - \bigl( \lvert \Tasks \setminus \strat \rvert - 1 \bigr) q + (\nTasks - 1) \bigl( f(\strat) + \Delta \bigr)
  = \pmid{\fullfailure}{\strat} - (p - q) + (\nTasks - 1) \Delta .
\end{equation}
Let first $k \ne k'$, with $z$ as above, so that $\pmid{\{k\}}{\strat} = z - f(\strat)$ and $\pmid{\{k\}}{\strat'} = z - f(\strat) - \Delta$. Substituting Eq.~\eqref{eq:general-empty-step} into Eq.~\eqref{eq:general-first} gives
\begin{equation*}
  \bigl( z - f(\strat) \bigr) \Bigl( \pmid{\fullfailure}{\strat} - (p - q) + (\nTasks - 1) \Delta \Bigr)
  \leq \pmid{\fullfailure}{\strat} \bigl( z - f(\strat) - \Delta \bigr) ,
\end{equation*}
and cancelling the term $\bigl( z - f(\strat) \bigr) \pmid{\fullfailure}{\strat}$ on both sides leaves
\begin{equation}
\label{eq:general-first-reduced}
  \Delta \Bigl( \pmid{\fullfailure}{\strat} + (\nTasks - 1) \bigl( z - f(\strat) \bigr) \Bigr) \leq (p - q) \bigl( z - f(\strat) \bigr) .
\end{equation}
By Eq.~\eqref{eq:general-family} the term $(\nTasks - 1) f(\strat)$ of $\pmid{\fullfailure}{\strat}$ cancels against the $- (\nTasks - 1) f(\strat)$ of $(\nTasks - 1) \bigl( z - f(\strat) \bigr)$, so the bracket does not depend on $f$:
\begin{align*}
  \pmid{\fullfailure}{\strat} + (\nTasks - 1) \bigl( z - f(\strat) \bigr)
  &= 1 - |\strat| p - \lvert \Tasks \setminus \strat \rvert q + (\nTasks - 1) z
  \\
  &\leq 1 + (\nTasks - 1) p \leq 2 ,
\end{align*}
using $z \leq p \leq 1/\nTasks$. Since $\Delta \leq f(\fulleffort)$ and $z - f(\strat) \geq q - f(\fulleffort)$, the left side of Eq.~\eqref{eq:general-first-reduced} is at most $2 f(\fulleffort)$ and the right side is at least $(p - q) \bigl( q - f(\fulleffort) \bigr)$, and (iii) gives Eq.~\eqref{eq:general-first-reduced}.

Let now $k = k'$, so that $\pmid{\{k'\}}{\strat} = q - f(\strat)$ and $\pmid{\{k'\}}{\strat'} = p - f(\strat) - \Delta$. Condition (iii) gives $p - q \geq 2 f(\fulleffort) / q \geq 2 \nTasks f(\fulleffort) \geq (\nTasks - 1) \Delta \geq \Delta$, using $q < p \leq 1/\nTasks$ and $\Delta \leq f(\fulleffort)$. Hence $\pmid{\fullfailure}{\strat'} \leq \pmid{\fullfailure}{\strat}$ by Eq.~\eqref{eq:general-empty-step}, and $\pmid{\{k'\}}{\strat'} = \pmid{\{k'\}}{\strat} + (p - q) - \Delta \geq \pmid{\{k'\}}{\strat} \geq 0$. The product of these two inequalities is Eq.~\eqref{eq:general-first}.

\emph{Step 2: rescaling.} Let $p$, $q$ and $\lambda$ be as in Eq.~\eqref{eq:canonical-choice}, and let $\tilde{f} = \lambda f$. Scaling multiplies $\delta$ and $f(\fulleffort)$ alike, so $\tilde{f}$ satisfies Eq.~\eqref{eq:min-step} with $\lambda \delta$, and every ratio of $\tilde{f}$ is the corresponding ratio of $f$. Condition (i) holds with equality. For $\tilde{f}$, condition (ii) is $1 - \lambda \delta / \tilde{f}(\fulleffort) \leq q/p$, that is $1 - \delta / f(\fulleffort) \leq q/p$, which the choice of $q$ meets with equality, and $q > 0$ since $\delta < f(\fulleffort)$. For $\tilde{f}$, condition (iii) is $2 \tilde{f}(\fulleffort) \leq (p - q) \bigl( q - \tilde{f}(\fulleffort) \bigr)$. By Eq.~\eqref{eq:canonical-choice},
\begin{equation}
\label{eq:scaled-identities}
  \frac{\delta}{f(\fulleffort)} = 6 \nTasks^{2} \tilde{f}(\fulleffort)
  \qquad \text{and} \qquad
  p - q = p \frac{\delta}{f(\fulleffort)} = 6 \nTasks \tilde{f}(\fulleffort) ,
\end{equation}
so the condition is $2 \tilde{f}(\fulleffort) \leq 6 \nTasks \tilde{f}(\fulleffort) \bigl( q - \tilde{f}(\fulleffort) \bigr)$, that is $\nTasks \bigl( q - \tilde{f}(\fulleffort) \bigr) \geq 1/3$. A chain from $\fullshirk$ to $\Tasks$ has $\nTasks$ steps of at least $\delta$ each, so by Eq.~\eqref{eq:scaled-identities} $6 \nTasks^{2} \tilde{f}(\fulleffort) = \delta / f(\fulleffort) \leq 1/\nTasks \leq 1/2$, hence $\nTasks \tilde{f}(\fulleffort) \leq 1/(6 \nTasks^{2}) \leq 1/24$, and these two bounds give $\nTasks \bigl( q - \tilde{f}(\fulleffort) \bigr) = 1 - 6 \nTasks^{2} \tilde{f}(\fulleffort) - \nTasks \tilde{f}(\fulleffort) \geq 1 - 1/2 - 1/24 \geq 1/3$.

So Step~1 applies to $\tilde{f}$, and $P$ satisfies MMLRP. Replacing $f$ by $\tilde{f}$ multiplies $f(\fulleffort)$ by $\lambda$ and divides every incentive price (Definition~\ref{def:incentive-price}) by $\lambda$, so the optimum (Eq.~\eqref{eq:opt-price}) is that of $f$, which proves (a). For (b), by Eq.~\eqref{eq:general-family} the distribution under $\strat$ is determined by $\strat$, $\lambda f(\strat)$, $p$ and $q$, and by Eq.~\eqref{eq:canonical-choice} $p$, $q$ and $\lambda$ are determined by $\nTasks$, $f(\fulleffort)$ and $\delta$. For (c), if $f(\strat)$ depends only on $|\strat|$, then the family in Eq.~\eqref{eq:general-family} satisfies Eq.~\eqref{eq:equivariant}, and its tasks share $p$ and $q$.
\end{proof}

\begin{proposition}
\label{prop:query-hardness-identical}
No (randomized) algorithm that makes fewer than $(\nTasks - 1)/3$ value queries can compute $\OPTbun{\MinPay}$ (with probability at least $2/3$) on every instance with identical tasks that satisfies MMLRP.
\end{proposition}

\begin{proof}
To prove this proposition, we define a probability distribution over instances and show that every deterministic algorithm that makes fewer than $(\nTasks - 1)/3$ value queries fails to compute $\OPTbun{\MinPay}$ on it with probability more than $1/3$. By Yao's principle, this bounds the worst-case success probability of every randomized algorithm that makes that many queries, which proves the proposition.
Let $f_0(\ell) = \ell / \nTasks^{2}$, and, for a level $0 \le \hat{\ell} \le \nTasks - 2$, let
\begin{equation*}
  f_{\hat{\ell}}(\ell) = \begin{cases}
    f_0(\ell) + \dfrac{1}{2 \nTasks^{2}} & \ell = \hat{\ell} , \\[1ex]
    f_0(\ell) & \text{otherwise} .
  \end{cases}
\end{equation*}
Both functions are strictly increasing with every step at least $1/(2\nTasks^{2})$, and both equal $1/\nTasks$ at $\nTasks$. So they satisfy the conditions of Lemma~\ref{lem:realize-f-mmlrp} with $\delta = 1/(2\nTasks^{2})$, and are realized by two instances with identical tasks, the same marginals and the same distribution under full effort, that satisfy MMLRP and whose optima are those of $f_0$ and $f_{\hat{\ell}}$.

Under $f_0$, every strategy $\ell < \nTasks$ has incentive price $\theta(\ell) = c (\nTasks - \ell) / \bigl( (\nTasks - \ell)/\nTasks^{2} \bigr) = c \nTasks^{2}$ by Eq.~\eqref{eq:theta-identical}, so $t^\star[f_0] = c \nTasks^{2}$. Under $f_{\hat{\ell}}$ we have $f_{\hat{\ell}}(\nTasks) - f_{\hat{\ell}}(\hat{\ell}) = (\nTasks - \hat{\ell} - 1/2)/\nTasks^{2}$, so $t^\star[f_{\hat{\ell}}] \geq \theta(\hat{\ell}) = c \nTasks^{2} (\nTasks - \hat{\ell})/(\nTasks - \hat{\ell} - 1/2) > c \nTasks^{2} = t^\star[f_0]$, and hence $\OPTbun{\MinPay}[f_{\hat{\ell}}] > \OPTbun{\MinPay}[f_0]$.

Draw $f_0$ with probability $1/2$, and otherwise $f_{\hat{\ell}}$ with $\hat{\ell}$ uniform over the $\nTasks - 1$ sizes $0, \ldots, \nTasks - 2$. Consider a deterministic algorithm that makes fewer than $(\nTasks - 1)/3$ value queries. Its run on $f_0$ queries fewer than a third of these sizes, so with probability more than $2/3$ the size $\hat{\ell}$ is never queried, and then the algorithm receives the same answers on $f_{\hat{\ell}}$, runs identically, and returns the same value on both, which is wrong on one of the two instances. If the value it returns on $f_0$ is wrong, the algorithm fails with probability at least $1/2$. Otherwise it fails on $f_{\hat{\ell}}$ whenever $\hat{\ell}$ is never queried, so with probability more than $\frac{1}{2} \cdot \frac{2}{3} = \frac{1}{3}$.
\end{proof}

\begin{remark}
\label{rem:value-not-structure}
The lower bounds concern the value $\OPTbun{\MinPay}$, which every contract implementing full effort pays at least in expectation, independent of its form. They therefore rule out finding an optimal contract of any form, not only one that pays for success on all tasks alone.
\end{remark}

\begin{corollary}
\label{cor:query-hardness-identical-nondecreasing}
No (randomized) algorithm that makes fewer than $(\nTasks - 1)/3$ value queries can compute $\OPTbun{\MinPay}$ (with probability at least $2/3$) on every instance with identical tasks and non-decreasing $f$.
\end{corollary}

\begin{proof}
By Observations~\ref{obs:mmlrp-max-lr} and~\ref{obs:mmlrp-monotone}, the instances of Proposition~\ref{prop:query-hardness-identical}, which satisfy MMLRP and have $f(\fulleffort) > 0$, satisfy Eq.~\eqref{eq:max-lr} and have a non-decreasing $f$.
\end{proof}

In contrast, for non-decreasing $f$, there is an FPTAS that makes only $O(\log \nTasks / \varepsilon)$ value queries. Since $f$ is non-decreasing, shirking a few more tasks can raise the price at most in proportion to the number of shirked tasks, so it suffices to evaluate $\theta$ on a geometric grid of numbers of shirked tasks.

\begin{algorithm}[t]
\caption{An FPTAS for Min-Pay with identical tasks}
\label{alg:fptas-identical}
\KwParam{$0 < \varepsilon \leq 1$.}
\KwIn{an instance $I$ with identical tasks, with value-query access to $f$.}
\KwOut{a payment $t$ for success on all tasks.}
$L \gets \bigl\{ \nTasks - \lceil (1 + \varepsilon)^{j} \rceil \mid j \in \{ 0, 1, \ldots, \lfloor \log_{1 + \varepsilon} \nTasks \rfloor \}\bigr\}$\;
\Return{$t := (1 + \varepsilon) \max_{\ell \in L} \theta(\ell)$}\;
\end{algorithm}

\begin{proposition}
\label{prop:query-approx-identical}
Let $f$ be non-decreasing, and let $0 < \varepsilon \leq 1$. The contract paying the output $t$ of Algorithm~\ref{alg:fptas-identical} for success on all tasks implements full effort at an expected payment of at most $(1 + \varepsilon) \cdot \OPTbun{\MinPay}$, and the algorithm runs in $O(\log \nTasks / \varepsilon \cdot \vqtime)$ time.
\end{proposition}

\begin{proof}
By Eq.~\eqref{eq:opt-price}, $t \leq (1 + \varepsilon) t^\star$, so the expected payment of the contract is $t f(\nTasks) \leq (1 + \varepsilon) t^\star f(\nTasks) = (1 + \varepsilon) \cdot \OPTbun{\MinPay}$, and the contract implements full effort if $t \geq \theta(\ell)$ for every $\ell < \nTasks$.

Fix $\ell < \nTasks$, let $j$ be the largest index with $\lceil (1 + \varepsilon)^{j} \rceil \leq \nTasks - \ell$, which exists since $\lceil (1 + \varepsilon)^{0} \rceil = 1$, and let $\ell' = \nTasks - \lceil (1 + \varepsilon)^{j} \rceil \in L$, so that $\ell \leq \ell'$. Assume towards a contradiction that $\nTasks - \ell > (1 + \varepsilon)(\nTasks - \ell')$. Thus it holds that $(1 + \varepsilon)^{j + 1} \leq (1 + \varepsilon) \lceil (1 + \varepsilon)^{j} \rceil =  (1 + \varepsilon)(\nTasks - \ell') < \nTasks - \ell$, so $\lceil (1 + \varepsilon)^{j + 1} \rceil \leq \nTasks - \ell$ since $\nTasks - \ell$ is an integer, contradicting the choice of $j$. Therefore $\nTasks - \ell \leq (1 + \varepsilon)(\nTasks - \ell')$. Since $\ell \leq \ell'$ and $f$ is non-decreasing, $f(\ell) \leq f(\ell')$, so by Eq.~\eqref{eq:theta-identical}
\begin{equation*}
  \theta(\ell)
  = c \, \frac{\nTasks - \ell}{f(\nTasks) - f(\ell)}
  \leq c \, \frac{(1 + \varepsilon) (\nTasks - \ell')}{f(\nTasks) - f(\ell')}
  = (1 + \varepsilon) \theta(\ell')
  \leq t .
\end{equation*}
Finally, the algorithm makes $|L| + 1 \leq \lfloor \log_{1 + \varepsilon} \nTasks \rfloor + 2 = O(\log \nTasks / \varepsilon)$ value queries, since $\ln(1 + \varepsilon) \geq \varepsilon / 2$ for $\varepsilon \leq 1$, and each $\theta(\ell)$ takes $O(1)$ further time by Eq.~\eqref{eq:theta-identical}. This time is polynomial in $1/\varepsilon$ and in the size $O(\log \nTasks)$ of the instance, so Algorithm~\ref{alg:fptas-identical} is an FPTAS.
\end{proof}

We now turn to the approximation hardness for general $f$. As before, we first construct an instance from a given function $f$.

\begin{lemma}
\label{lem:realize-f-max-lr}
Let $\nTasks \geq 2$, $0 < \eta \leq 1/\nTasks$, $p = 1/\nTasks$ and $q = (1 - \eta)/\nTasks$, and let $f \colon 2^{\Tasks} \to [0, 1]$ satisfy $f(\fulleffort) = p$ and $f(\strat) \leq q$ for every $\strat \subsetneq \fulleffort$. Then the family in Eq.~\eqref{eq:general-family} is an instance with marginals $\pk{\task} = p$ and $\qk{\task} = q$ for every task $\task$ that satisfies Eq.~\eqref{eq:max-lr}. Its distribution under full effort does not depend on $f$, its distribution under $\strat$ depends on $f$ only through $f(\strat)$, and if $f$ depends on a strategy only through its size and all tasks have the same cost, then its tasks are identical.
\end{lemma}

\begin{proof}
By the proof of Lemma~\ref{lem:realize-f-mmlrp}, the probabilities in Eq.~\eqref{eq:general-family} sum to one and have marginals $p$ and $q$. They are non-negative: the probability of $\{\task\}$ is at least $q - f(\strat) \geq 0$ for $\strat \neq \fulleffort$ and $p - f(\fulleffort) = 0$ for $\strat = \fulleffort$, and the probability of $\fullfailure$ is $\eta |\overline{\strat}| / \nTasks + (\nTasks - 1) f(\strat) \geq 0$. Under full effort only $\fullsuccess$ and $\fullfailure$ have positive probability, so Eq.~\eqref{eq:max-lr} holds with equality at $\fullsuccess$, and at every other performance except failure on all tasks, $\fullfailure$. At $\fullfailure$, whose probability under full effort is $(\nTasks - 1)/\nTasks$,
\begin{equation*}
  \frac{\pmid{\fullfailure}{\strat}}{\pmid{\fullfailure}{\fulleffort}}
  = \frac{\eta |\overline{\strat}| + \nTasks (\nTasks - 1) f(\strat)}{\nTasks - 1}
  \geq \nTasks f(\strat)
  = \frac{f(\strat)}{f(\fulleffort)} .
\end{equation*}

Finally, by Eq.~\eqref{eq:general-family}, the distribution under $\strat$ is determined by $\strat$, $f(\strat)$, $p$ and $q$, so it depends on $f$ only through $f(\strat)$. Under full effort, since $f(\fulleffort) = 1/\nTasks$, the distribution does not depend on $f$. If $f$ depends on a strategy only through its size, then $f(\sigma \strat) = f(\strat)$ for every permutation $\sigma$ of $\Tasks$, so the family in Eq.~\eqref{eq:general-family} is equivariant under task permutations, and with a common cost the tasks are identical.
\end{proof}

\begin{proposition}
\label{prop:general-f-identical}
Let $\nTasks \geq 2$. No (randomized) algorithm that makes fewer than $\nTasks / 3$ value queries returns a $\rho$-approximate Min-Pay contract (with probability at least $2/3$) on every instance with identical tasks, for any $\rho \geq 1$.
\end{proposition}
\begin{proof}
Fix $\rho \geq 1$, and let $\eta = 1/(2 \rho \nTasks)$ and $q = (1 - \eta)/\nTasks$. Let $f_0(\ell) = \ell / \nTasks^{2}$, and, for a level $0 \leq \hat{\ell} \leq \nTasks - 1$, let
\begin{equation*}
  f_{\hat{\ell}}(\ell) = \begin{cases}
    q & \ell = \hat{\ell} , \\
    f_0(\ell) & \text{otherwise} .
  \end{cases}
\end{equation*}
Both equal $1/\nTasks$ at $\nTasks$, and $f_0(\ell) \leq (\nTasks - 1)/\nTasks^{2} \leq (\nTasks - 1/(2\rho))/\nTasks^{2} = q$ for $\ell < \nTasks$. So by Lemma~\ref{lem:realize-f-max-lr} they are realized by two instances with identical tasks and the same distribution under full effort, which differ only under strategies with $\hat{\ell}$ tasks.

Under $f_0$, every incentive price is $\theta(\ell) = c \nTasks^{2}$ by Eq.~\eqref{eq:theta-identical}, so $\OPTbun{\MinPay}[f_0] = c \nTasks$ by Eq.~\eqref{eq:opt-price}. Under $f_{\hat{\ell}}$, $f(\nTasks) - f(\hat{\ell}) = \eta / \nTasks$, so
\begin{equation*}
  \OPTbun{\MinPay}[f_{\hat{\ell}}]
  \geq f(\nTasks) \, \theta(\hat{\ell})
  = \frac{c (\nTasks - \hat{\ell})}{\eta}
  \geq \frac{c}{\eta}
  = 2 \rho c \nTasks
  > \rho c \nTasks
  = \rho \cdot \OPTbun{\MinPay}[f_0] .
\end{equation*}

By Yao's principle, it suffices to show that every deterministic algorithm that makes fewer than $\nTasks / 3$ value queries fails with probability more than $1/3$ when we draw $f_0$ with probability $1/2$, and otherwise $f_{\hat{\ell}}$ with $\hat{\ell}$ uniform over the $\nTasks$ levels.

Such an algorithm cannot succeed both on $f_0$ and on an $f_{\hat{\ell}}$ whose level it does not query on $f_0$, since it gets the same answers on both and returns the same contract. The two instances share the distribution under full effort, so this contract has the same expected payment on both, which is at most $\rho \cdot \OPTbun{\MinPay}[f_0] < \OPTbun{\MinPay}[f_{\hat{\ell}}]$ if it succeeds on $f_0$.

So if the algorithm fails on $f_0$, it fails with probability at least $1/2$. Otherwise it fails on every level it does not query, which are more than two thirds of the levels, so it fails with probability more than $\frac{1}{2} \cdot \frac{2}{3} = \frac{1}{3}$.
\end{proof}

\begin{corollary}
\label{cor:general-dependence-identical}
For an arbitrary dependence structure, no finite approximation factor for Min-Pay with identical tasks is achievable with polynomially many value queries in $\log \nTasks$.
\end{corollary}

\subsubsection{Heterogeneous Tasks}
\label{subsec:correlated-heterogeneous}

We again start with the positive results for submodular and supermodular $f$. Unlike identical tasks, where both shapes of $f$ lead to a closed form, heterogeneous tasks separate the two in how they are solved. When $f$ is submodular, the $\nTasks$ local constraints imply all the others, and the optimum is again a closed form (Proposition~\ref{prop:correlated-submodular}). When $f$ is supermodular, no closed form is available, already under independence, and the optimum is instead found by a reduction to the linear contracts of D{\"u}tting, Feldman, and Gal-Tzur~\cite{dutting2024combinatorial} (Proposition~\ref{prop:correlated-supermodular}).
We then turn to hardness: for non-decreasing $f$, unlike for identical tasks, $\Theta(\nTasks / \log \nTasks)$ is the best approximation factor achievable with polynomially many value queries (Corollary~\ref{cor:query-inapprox}), and we provide an algorithm that attains it (Algorithm~\ref{alg:block-max} and Proposition~\ref{prop:query-approx}). Finally, for general $f$, no finite approximation factor is achievable with polynomially many value queries (Proposition~\ref{prop:general-f-heterogeneous}).

\begin{proposition}
\label{prop:correlated-submodular}
If $f$ is submodular, an optimal Min-Pay contract can be found in $O(\nTasks \cdot \vqtime)$ time.
\end{proposition}

\begin{proof}
Since $f$ is submodular, $f(\fulleffort) - f(\strat) \geq \sum_{\task \in \overline{\strat}} \bigl( f(\fulleffort) - f(\fulleffort \setminus \{\task\}) \bigr)$ for every $\strat \subsetneq \fulleffort$. Hence, by Definition~\ref{def:incentive-price},
\begin{equation*}
  \theta(\strat)
  = \frac{\sum_{\task \in \overline{\strat}} \ck{\task}}{f(\fulleffort) - f(\strat)}
  \leq \frac{\sum_{\task \in \overline{\strat}} \ck{\task}}{\sum_{\task \in \overline{\strat}} \bigl( f(\fulleffort) - f(\fulleffort \setminus \{\task\}) \bigr)}
  \leq \max_{\task \in \overline{\strat}} \theta(\fulleffort \setminus \{\task\}) ,
\end{equation*}
where the last inequality holds since a ratio of two sums is at most the largest ratio of their terms. So the single shirks bind, and by Eq.~\eqref{eq:opt-price} and Lemma~\ref{lem:aon-optimality} the AoN contract paying $\max_{\task \in \Tasks} \theta(\fulleffort \setminus \{\task\})$ for success on all tasks is optimal. Computing it takes the $\nTasks + 1$ value queries $f(\fulleffort)$ and $f(\fulleffort \setminus \{\task\})$ and $O(\nTasks)$ further time.
\end{proof}

When $f$ is supermodular, we reduce the problem to the setting of D{\"u}tting, Feldman, and Gal-Tzur~\cite{dutting2024combinatorial}, who compute optimal linear contracts for supermodular rewards and submodular costs. Their model requires a monotone success probability, so we first replace $f$ by its monotone closure, which leaves the agent's best responses unchanged (Lemma~\ref{lem:monotone-closure}), and then run their algorithm using value queries to $f$.

\begin{definition}
\label{def:monotone-closure}
The \emph{monotone closure} of a set function $f$ is
\begin{equation*}
  \tilde{f}(\strat) := \max_{T \subseteq \strat} f(T) .
\end{equation*}
\end{definition}

\begin{lemma}
\label{lem:monotone-closure}
Let $f$ be supermodular. Then its monotone closure $\tilde{f}$ is supermodular and non-decreasing, and for every AoN contract (Definition~\ref{def:aon}), the agent's best responses are the same under $f$ and under $\tilde{f}$, and $\tilde{f} = f$ at them.
\end{lemma}

\begin{proof}
First, $\tilde{f}$ is supermodular and non-decreasing, with $\tilde{f}(\fulleffort) = f(\fulleffort)$. For $A, B \subseteq \Tasks$, let $A' \subseteq A$ and $B' \subseteq B$ attain $\tilde{f}(A)$ and $\tilde{f}(B)$. Then
\begin{equation*}
  \tilde{f}(A) + \tilde{f}(B)
  = f(A') + f(B')
  \leq f(A' \cup B') + f(A' \cap B')
  \leq \tilde{f}(A \cup B) + \tilde{f}(A \cap B) ,
\end{equation*}
since $A' \cup B' \subseteq A \cup B$ and $A' \cap B' \subseteq A \cap B$. The closure is non-decreasing by definition, and $\tilde{f}(\fulleffort) = f(\fulleffort)$ by Eq.~\eqref{eq:max-lr}.

Second, the best responses are the same. Under the AoN contract paying $t$, the agent's utility from $\strat$ is $t f(\strat) - \cost{\strat}$ under $f$ and $t \tilde{f}(\strat) - \cost{\strat}$ under $\tilde{f}$. Fix $t \geq 0$ and $\strat$, and let $T \subseteq \strat$ attain $\tilde{f}(\strat)$. Then
\begin{equation*}
  t \tilde{f}(\strat) - \cost{\strat}
  = t f(T) - \cost{\strat}
  \leq t f(T) - \cost{T} ,
\end{equation*}
with equality only if $T = \strat$. Since $\tilde{f} \geq f$, the agent's best utility is therefore the same under $f$ and under $\tilde{f}$, every best response under $\tilde{f}$ has $\tilde{f}(\strat) = f(\strat)$ and is hence a best response under $f$, and every best response under $f$ is one under $\tilde{f}$.
\end{proof}

\begin{proposition}
\label{prop:correlated-supermodular}
If $f$ is supermodular, an optimal Min-Pay contract can be found in $O\bigl((\nTasks^{6} \cdot \vqtime + \nTasks^{7}) \log \nTasks\bigr)$ time.
\end{proposition}

\begin{proof}
By Lemma~\ref{lem:aon-optimality} and Eq.~\eqref{eq:opt-price}, it suffices to find $t^\star$, the smallest payment for success on all tasks at which full effort is a best response to the AoN contract. By Lemma~\ref{lem:monotone-closure}, the best responses are the same under $\tilde{f}$, so $t^\star$ is also the smallest such payment under $\tilde{f}$.

Treating success on all tasks as success and every other performance as failure, the agent's best response under $\tilde{f}$ is his best response in the combinatorial-action model of D{\"u}tting, Feldman, and Gal-Tzur~\cite{dutting2024combinatorial}, with the monotone supermodular success probability $\tilde{f}$ and an additive, hence submodular, cost. There, best responses grow with the payment, so there are at most $\nTasks$ critical values, the payments at which the best response changes \cite[Claim~4]{dutting2024combinatorial}, and $t^\star$ is the last of them, since full effort is a best response at $t^\star$ and at no smaller payment. Their algorithm enumerates the critical values in an interval of payments with $O(1)$ best-response computations per critical value \cite[Section~3]{dutting2024combinatorial}. We ensure that ties are broken consistently toward a higher success probability by choosing the unique inclusion-wise maximal best response, computed by the algorithm of Iwata and Orlin~\cite{iwata2009simple}. We run their critical-value enumeration algorithm, after rescaling the payments, on $[0, \OPTsep{\MinPay} / f(\fulleffort)]$, which contains $t^\star$ since every separable contract is a bundle contract, where $\OPTsep{\MinPay} = \sum_{\task \in \Tasks} \pk{\task} \ck{\task} / (\pk{\task} - \qk{\task})$ by Lemma~\ref{lem:separable-single}. The algorithm queries $\tilde{f}$ only for best responses and their values, so by Lemma~\ref{lem:monotone-closure} we can query $f$ instead in each such query, and a best response under $f$ maximizes the supermodular function $t f(\strat) - \cost{\strat}$, which is a submodular minimization. Since the best responses under $f$ and under $\tilde{f}$ coincide, so do their inclusion-wise maximal ones.

In total, the algorithm makes $O(\nTasks)$ best-response computations, each finding the inclusion-wise maximal minimizer of a submodular function on $\nTasks$ elements, which the algorithm of Iwata and Orlin~\cite{iwata2009simple} does in $O\bigl((\nTasks^{5} \cdot \vqtime + \nTasks^{6}) \log \nTasks\bigr)$ time.
\end{proof}

For non-decreasing $f$, unlike for identical tasks, no constant-factor approximation is achievable with polynomially many value queries: the best achievable factor grows with the number of tasks, as the following lemma shows.

\begin{lemma}
\label{lem:query-inapprox}
Consider the instances that satisfy MMLRP, and let $1 \leq m \leq \lfloor \nTasks/2 \rfloor$ be an integer. Every (randomized) algorithm that makes at most $2^{m-1}$ value queries and returns a $\rho$-approximate Min-Pay contract (with probability at least $2/3$) has $\rho \geq (1 - 1/\nTasks) \lfloor \nTasks/2 \rfloor / m$.
\end{lemma}

\begin{proof}
We consider the case where every task has the same cost $c$, so that $\cost{\fulleffort} - \cost{\strat} = c \lvert \overline{\strat} \rvert$, and let $\eta = 1/\nTasks^{4}$ and
\begin{equation*}
  f_0(\strat) = \frac{|\strat|}{\nTasks^{2}} + \eta |\strat| .
\end{equation*}
Under $f_0$, every strategy $\strat \subsetneq \fulleffort$ has incentive price $\theta(\strat) = c \lvert \overline{\strat} \rvert / \bigl( (1/\nTasks^{2} + \eta) \lvert \overline{\strat} \rvert \bigr) = c / (1/\nTasks^{2} + \eta)$, so $\OPTbun{\MinPay}[f_0] = f_0(\fulleffort) \, c / (1/\nTasks^{2} + \eta) = c \nTasks$ by Eq.~\eqref{eq:opt-price}, as $f_0(\fulleffort) = \nTasks (1/\nTasks^{2} + \eta)$.

For every strategy $\hat{\strat}$ of $\lceil \nTasks/2 \rceil$ tasks, we raise $f_0$ on the strategies containing $\hat{\strat}$ to the value of $f_0$ on $\nTasks - m$ tasks,
\begin{equation*}
  f_{\hat{\strat}}(\strat) = \max \Bigl\{ \frac{|\strat|}{\nTasks^{2}} ,\ \frac{\nTasks - m}{\nTasks^{2}} \cdot \ind\bigl[ \hat{\strat} \subseteq \strat \bigr] \Bigr\} + \eta |\strat|
  \qquad \text{for every } \strat \subseteq \fulleffort .
\end{equation*}
The term $\eta |\strat|$ makes both functions strictly increasing, with every step at least $\eta$, and both equal $1/\nTasks + \eta \nTasks$ at $\fulleffort$. So they satisfy the conditions of Lemma~\ref{lem:realize-f-mmlrp} with $\delta = \eta$, and are realized by two instances with the same marginals and the same distribution under full effort, that satisfy MMLRP and whose optima are those of $f_0$ and $f_{\hat{\strat}}$. Since $f_{\hat{\strat}}(\hat{\strat}) = (\nTasks - m)/\nTasks^{2} + \eta \lceil \nTasks/2 \rceil$ as $m \leq \lfloor \nTasks/2 \rfloor = \nTasks - \lceil \nTasks/2 \rceil$, the incentive price of $\hat{\strat}$ under $f_{\hat{\strat}}$ gives
\begin{align*}
  \OPTbun{\MinPay}[f_{\hat{\strat}}]
  \geq f_{\hat{\strat}}(\fulleffort) \, \theta(\hat{\strat})
  &= \frac{\bigl( \frac{1}{\nTasks} + \eta \nTasks \bigr) c \lfloor \nTasks/2 \rfloor}{\frac{m}{\nTasks^{2}} + \eta \lfloor \nTasks/2 \rfloor}
  = c \nTasks \lfloor \nTasks/2 \rfloor \, \frac{1 + \eta \nTasks^{2}}{m + \eta \nTasks^{2} \lfloor \nTasks/2 \rfloor} \\
  &\geq \frac{c \nTasks \lfloor \nTasks/2 \rfloor}{m (1 + 1/\nTasks)}
  \geq \Bigl( 1 - \frac{1}{\nTasks} \Bigr) \frac{\lfloor \nTasks/2 \rfloor}{m} \cdot \OPTbun{\MinPay}[f_0] ,
\end{align*}
where the first inequality drops $\eta \nTasks^{2}$ from the numerator and uses $\eta \nTasks^{2} \lfloor \nTasks/2 \rfloor \leq 1/\nTasks \leq m/\nTasks$, and the second uses $1/(1 + 1/\nTasks) \geq 1 - 1/\nTasks$.

\emph{A deterministic algorithm.} Fix $\rho < (1 - 1/\nTasks) \lfloor \nTasks/2 \rfloor / m$ and a deterministic algorithm that makes at most $2^{m-1}$ value queries, and let $\strat_1, \ldots, \strat_{n}$, with $n \leq 2^{m-1}$, be the strategies it queries on $f_0$. Say that $\hat{\strat}$ is \emph{hidden} if no $\strat_i$ with $\lvert \overline{\strat_i} \rvert > m$ contains $\hat{\strat}$, so that $f_{\hat{\strat}}(\strat_i) = f_0(\strat_i)$ for every $i$. If $\hat{\strat}$ is hidden, the algorithm runs identically on $f_{\hat{\strat}}$: by induction on $i$, its $i$-th query on $f_{\hat{\strat}}$ is $\strat_i$, since all the previous answers agree. It therefore returns the same contract on both instances. So if this contract is $\rho$-approximate on $f_0$, its expected payment is at most $\rho \cdot \OPTbun{\MinPay}[f_0] < \OPTbun{\MinPay}[f_{\hat{\strat}}]$, and since the two instances share the distribution under full effort, its expected payment is the same on $f_{\hat{\strat}}$, so it does not implement full effort on $f_{\hat{\strat}}$, and the algorithm fails on $f_{\hat{\strat}}$.

\emph{Adding the distribution.} Draw $f_0$ with probability $1/2$, and otherwise $f_{\hat{\strat}}$ with $\hat{\strat}$ uniform over the strategies of $\lceil \nTasks/2 \rceil$ tasks. A queried strategy $\strat_i$ with $\lvert \overline{\strat_i} \rvert = s > m$ contains $\hat{\strat}$ with probability
\begin{equation*}
  \binom{\nTasks - s}{\lceil \nTasks/2 \rceil} \Big/ \binom{\nTasks}{\lceil \nTasks/2 \rceil}
  = \prod_{j = 0}^{s - 1} \frac{\lfloor \nTasks/2 \rfloor - j}{\nTasks - j}
  \leq 2^{-s}
  \leq 2^{-(m+1)} .
\end{equation*}
By a union bound over the $n \leq 2^{m-1}$ queries, $\hat{\strat}$ is hidden with probability at least $1 - 2^{m-1} \cdot 2^{-(m+1)} = 3/4$. If the algorithm fails on $f_0$, it fails with probability at least $1/2$. Otherwise, by the previous paragraph, it fails on $f_{\hat{\strat}}$ whenever $\hat{\strat}$ is hidden, so it fails with probability at least $\frac{1}{2} \cdot \frac{3}{4} = \frac{3}{8} > \frac{1}{3}$. As in the proof of Proposition~\ref{prop:query-hardness-identical}, by Yao's principle this bounds the worst-case success probability of every randomized algorithm that makes at most $2^{m-1}$ value queries, which proves the lemma.
\end{proof}

\begin{corollary}
\label{cor:query-inapprox}
No (randomized) algorithm that makes polynomially many value queries returns an $o(\nTasks / \log \nTasks)$-approximate Min-Pay contract (with probability at least $2/3$) on every instance that satisfies MMLRP, and hence on every instance with non-decreasing $f$.
\end{corollary}

\begin{proof}
Such an algorithm makes at most $Q(\nTasks)$ value queries for a polynomial $Q$, so at most $2^{m-1}$ for $m = \lceil \log_2 Q(\nTasks) \rceil + 1 = O(\log \nTasks)$, and $m \leq \lfloor \nTasks/2 \rfloor$ for $\nTasks$ large enough. By Lemma~\ref{lem:query-inapprox}, $\rho \geq (1 - 1/\nTasks) \lfloor \nTasks/2 \rfloor / m = \Omega(\nTasks/\log \nTasks)$. By Observations~\ref{obs:mmlrp-max-lr} and~\ref{obs:mmlrp-monotone}, the instances of Lemma~\ref{lem:query-inapprox}, which satisfy MMLRP and have $f(\fulleffort) > 0$, satisfy Eq.~\eqref{eq:max-lr} and have a non-decreasing $f$, so the bound holds for every instance with non-decreasing $f$.
\end{proof}

Algorithm~\ref{alg:block-max} matches this lower bound for non-decreasing $f$ (Proposition~\ref{prop:query-approx}). Inspired by maximal-in-range algorithms~\cite{dobzinski2007mechanisms}, which optimize exactly over a restricted range of outcomes, it partitions the tasks into blocks of about $\log_2 \nTasks / \alpha$ tasks each, for a parameter $0 < \alpha \leq 1$, computes the incentive prices exactly on a restricted family of strategies, those whose shirked tasks all lie in a single block, and scales their maximum by the number of blocks.

\begin{algorithm}[t]
\caption{An $O(\nTasks / \log \nTasks)$-approximate Min-Pay contract for heterogeneous tasks}
\label{alg:block-max}
\KwIn{an instance $I$, with value-query access to $f$, and a parameter $0 < \alpha \leq 1$.}
\KwOut{a payment $t$ for success on all tasks.}
Partition $\Tasks$ into $r := \bigl\lceil \nTasks / \lceil \log_2 \nTasks / \alpha \rceil \bigr\rceil$ blocks $B_1, \ldots, B_r$ of at most $\lceil \log_2 \nTasks / \alpha \rceil$ tasks each\;
\Return{$t := r \max \bigl\{ \theta(\strat) : \strat \subsetneq \fulleffort, \ \overline{\strat} \subseteq B_i \text{ for some } i \bigr\}$}\;
\end{algorithm}

\begin{proposition}
\label{prop:query-approx}
Let $f$ be non-decreasing, let $\nTasks \geq 2$, and let $0 < \alpha \leq 1$. The contract paying the output $t$ of Algorithm~\ref{alg:block-max} for success on all tasks implements full effort at an expected payment $t f(\fulleffort)$ with $\OPTbun{\MinPay} \leq t f(\fulleffort) \leq (\alpha \nTasks / \log_2 \nTasks + 1) \cdot \OPTbun{\MinPay}$, and the algorithm runs in $O(\nTasks^{1 + 1/\alpha} / \log \nTasks \cdot \vqtime)$ time.
\end{proposition}

\begin{proof}
Let $\strat' \subsetneq \fulleffort$ attain the maximum in Eq.~\eqref{eq:opt-price}. Since $B_1, \ldots, B_r$ partition $\Tasks$ and costs are additive, some block $B_i$ has $\cost{B_i \setminus \strat'} \geq \bigl( \cost{\fulleffort} - \cost{\strat'} \bigr) / r > 0$. Let $\strat'' = \strat' \cup (\fulleffort \setminus B_i)$ be the strategy that keeps the shirks of $\strat'$ inside $B_i$ and works on every task outside $B_i$. It shirks exactly the tasks of $B_i \setminus \strat'$, so $\cost{\fulleffort} - \cost{\strat''} = \cost{B_i \setminus \strat'}$, and it contains $\strat'$, so $f(\strat') \leq f(\strat'')$ since $f$ is non-decreasing. Hence
\begin{equation*}
  t^\star
  = \frac{\cost{\fulleffort} - \cost{\strat'}}{f(\fulleffort) - f(\strat')}
  \leq \frac{r \bigl( \cost{\fulleffort} - \cost{\strat''} \bigr)}{f(\fulleffort) - f(\strat'')}
  = r \theta(\strat'')
  \leq t .
\end{equation*}
So $t$ is at least every incentive price, and the contract implements full effort by Eq.~\eqref{eq:opt-price}. On the other hand, $t^\star \geq \theta(\strat)$ for every $\strat \subsetneq \fulleffort$ by Eq.~\eqref{eq:opt-price}, in particular for every strategy over which the algorithm maximizes, so $t \leq r t^\star$, and multiplying by $f(\fulleffort)$ gives $\OPTbun{\MinPay} \leq t f(\fulleffort) \leq r \cdot \OPTbun{\MinPay}$, where $r \leq \nTasks / \lceil \log_2 \nTasks / \alpha \rceil + 1 \leq \alpha \nTasks / \log_2 \nTasks + 1$. Finally, each block has at most $2^{\lceil \log_2 \nTasks / \alpha \rceil} - 1 < 2 \nTasks^{1/\alpha}$ nonempty subsets, and $r \leq 2 \nTasks / \log_2 \nTasks$ since $\alpha \leq 1$ and $\nTasks / \log_2 \nTasks \geq 1$, so the algorithm makes at most $2 r \nTasks^{1/\alpha} + 1 = O(\nTasks^{1 + 1/\alpha} / \log \nTasks)$ value queries. Computing the cost savings $\cost{\fulleffort} - \cost{\strat}$ incrementally over the subsets of each block adds $O(1)$ time per subset, so the algorithm runs in $O(\nTasks^{1 + 1/\alpha} / \log \nTasks \cdot \vqtime)$ time.
\end{proof}

Together with Corollary~\ref{cor:query-inapprox}, for non-decreasing $f$ no factor of $o(\nTasks / \log \nTasks)$ is achievable with polynomially many value queries, while a factor of $\alpha \nTasks / \log_2 \nTasks + 1$ is achievable for every constant $0 < \alpha \leq 1$, so the best achievable factor is $\Theta(\nTasks / \log \nTasks)$.

\begin{remark}
\label{rem:best-of-two}
Since the price of separation is unbounded beyond independence (Theorem~\ref{thm:correlated-posep-unbounded}), Proposition~\ref{prop:query-approx} is also a positive result. The contract of Algorithm~\ref{alg:block-max} and the optimal separable contract are both computed in polynomial time, and for non-decreasing $f$ the cheaper of the two is within a factor $O(\nTasks / \log \nTasks)$ of $\OPTbun{\MinPay}$ while never paying more than the optimal separable contract.
\end{remark}

Finally, for general $f$, no finite approximation factor is achievable with polynomially many value queries, not even one that grows with the number of tasks.

\begin{proposition}
\label{prop:general-f-heterogeneous}
Let $\nTasks \geq 2$. No (randomized) algorithm that makes fewer than $\binom{\nTasks}{\lfloor \nTasks/2 \rfloor} / 3$ value queries returns a $\rho$-approximate Min-Pay contract (with probability at least $2/3$) on every instance, for any $\rho \geq 1$. In particular, no polynomial-time algorithm does so.
\end{proposition}

\begin{proof}
Fix $\rho \geq 1$, let every task have cost $c$, and let $\eta = 1/(2 \rho \nTasks)$ and $q = (1 - \eta)/\nTasks$. Let $f_0(\strat) = |\strat| / \nTasks^{2}$, and, for a strategy $\hat{\strat}$ of $\lfloor \nTasks/2 \rfloor$ tasks, let
\begin{equation*}
  f_{\hat{\strat}}(\strat) = \begin{cases}
    q & \strat = \hat{\strat} , \\
    f_0(\strat) & \text{otherwise} .
  \end{cases}
\end{equation*}
Both equal $1/\nTasks$ at $\fulleffort$, and $f_0(\strat) \leq (\nTasks - 1)/\nTasks^{2} \leq q$ for $\strat \neq \fulleffort$, so by Lemma~\ref{lem:realize-f-max-lr} they are realized by two instances with the same distribution under full effort, which differ only under $\hat{\strat}$. Under $f_0$, every incentive price is $c |\overline{\strat}| / (|\overline{\strat}| / \nTasks^{2}) = c \nTasks^{2}$, so $\OPTbun{\MinPay}[f_0] = c \nTasks$ by Eq.~\eqref{eq:opt-price}, while
\begin{equation*}
  \OPTbun{\MinPay}[f_{\hat{\strat}}]
  \geq f(\fulleffort) \, \theta(\hat{\strat})
  = \frac{c \lceil \nTasks/2 \rceil}{\eta}
  \geq 2 \rho c \nTasks
  > \rho \cdot \OPTbun{\MinPay}[f_0] .
\end{equation*}
By Yao's principle, it suffices to show that every deterministic algorithm that makes fewer than $\binom{\nTasks}{\lfloor \nTasks/2 \rfloor} / 3$ value queries fails with probability more than $1/3$ when we draw $f_0$ with probability $1/2$, and otherwise $f_{\hat{\strat}}$ with $\hat{\strat}$ uniform over the $\binom{\nTasks}{\lfloor \nTasks/2 \rfloor}$ strategies of $\lfloor \nTasks/2 \rfloor$ tasks.

Such an algorithm cannot succeed both on $f_0$ and on an $f_{\hat{\strat}}$ whose strategy it does not query on $f_0$, since it gets the same answers on both and returns the same contract. The two instances share the distribution under full effort, so this contract has the same expected payment on both, which is at most $\rho \cdot \OPTbun{\MinPay}[f_0] < \OPTbun{\MinPay}[f_{\hat{\strat}}]$ if it succeeds on $f_0$.

So if the algorithm fails on $f_0$, it fails with probability at least $1/2$. Otherwise it fails on every such strategy it does not query, which are more than two thirds of them, so it fails with probability more than $\frac{1}{2} \cdot \frac{2}{3} = \frac{1}{3}$.
\end{proof}

\begin{corollary}
\label{cor:general-dependence-heterogeneous}
For an arbitrary dependence structure, no finite approximation factor for Min-Pay is achievable with polynomially many value queries.
\end{corollary}

\subsubsection{Price of Separation}
\label{subsec:correlated-posep}

We now turn to the price of separation. Under independence it is $\nTasks$ (Theorem~\ref{thm:min-pay-posep}), but, perhaps surprisingly, it is unbounded as soon as the tasks may depend on each other, even under MMLRP and with only two identical tasks.

\begin{theorem}
\label{thm:correlated-posep-unbounded}
Beyond independence, $\PoSep_{\MinPay} = \infty$, even for two identical tasks under MMLRP with a modular, hence both submodular and supermodular, $f$.
\end{theorem}

\begin{proof}
For $0 < \varepsilon \leq 1/6$, take two tasks of cost $1$ with $\pid = 1/2$, $\qid = 1/2 - \varepsilon$ and
\begin{equation*}
\begin{array}{c|cccc}
 & \emptyset & \{1\} & \{2\} & \{1,2\} \\ \hline
 \pmid{\cdot}{\{1,2\}} & \varepsilon & 1/2 - \varepsilon & 1/2 - \varepsilon & \varepsilon \\
 \pmid{\cdot}{\{1\}} & 3\varepsilon/2 & 1/2 - \varepsilon/2 & 1/2 - 3\varepsilon/2 & \varepsilon/2 \\
 \pmid{\cdot}{\{2\}} & 3\varepsilon/2 & 1/2 - 3\varepsilon/2 & 1/2 - \varepsilon/2 & \varepsilon/2 \\
 \pmid{\cdot}{\emptyset} & 2 \varepsilon & 1/2 - \varepsilon & 1/2 - \varepsilon & 0
\end{array}
\end{equation*}
Every row is a distribution with the marginals in Eq.~\eqref{eq:marginal}. The two tasks are identical, so for MMLRP it suffices to check the pairs $\{1\} \subseteq \{1,2\}$ and $\emptyset \subseteq \{1\}$, whose likelihood ratios
\begin{equation*}
\begin{array}{c|cccc}
 & \emptyset & \{1\} & \{2\} & \{1,2\} \\ \hline
 \pmid{\cdot}{\{1,2\}} / \pmid{\cdot}{\{1\}} & 2/3 & (1 - 2\varepsilon)/(1 - \varepsilon) & (1 - 2\varepsilon)/(1 - 3\varepsilon) & 2 \\
 \pmid{\cdot}{\{1\}} / \pmid{\cdot}{\emptyset} & 3/4 & (1 - \varepsilon)/(1 - 2\varepsilon) & (1 - 3\varepsilon)/(1 - 2\varepsilon) & \infty
\end{array}
\end{equation*}
are non-decreasing along the inclusion of performances, since $2/3 \leq (1 - 2\varepsilon)/(1 - \varepsilon) \leq 1 \leq (1 - 2\varepsilon)/(1 - 3\varepsilon) \leq 2$ for $\varepsilon \leq 1/4$ and $3/4 \leq (1 - 3\varepsilon)/(1 - 2\varepsilon) \leq 1 \leq (1 - \varepsilon)/(1 - 2\varepsilon)$ for $\varepsilon \leq 1/6$. The function $f(\strat) = \varepsilon |\strat| / 2$ is modular, so every strategy $\strat \subsetneq \fulleffort$ has incentive price $\theta(\strat) = (2 - |\strat|) / \bigl( \varepsilon (2 - |\strat|) / 2 \bigr) = 2 / \varepsilon$, and $\OPTbun{\MinPay} = f(\fulleffort) \cdot 2 / \varepsilon = 2$ by Eq.~\eqref{eq:opt-price}. By Lemma~\ref{lem:separable-single}, $\OPTsep{\MinPay} = 2\pid/(\pid - \qid) = 1/\varepsilon$, so the ratio $\OPTsep{\MinPay} / \OPTbun{\MinPay} = 1/(2\varepsilon)$ is unbounded as $\varepsilon \to 0$.
\end{proof}

In the instance above, the optimal contract pays exactly the first-best cost, $\OPTbun{\MinPay} = 2 = \cost{\fulleffort}$, so the agent gets no information rent, however close $\qid$ is to $\pid$. Under independence with $\qk{\task} > 0$ for every task this is impossible: the optimal expected payment exceeds $\cost{\fulleffort}$ and only approaches it as the number of tasks grows (Proposition~\ref{prop:first-best}). Separate contracts, in contrast, pay an information rent that grows without bound as $\qid \to \pid$, which is what makes the price of separation unbounded.

\begin{remark}
\label{rem:first-best-mmlrp}
Convergence to first best (Proposition~\ref{prop:first-best}) extends to MMLRP. Its proof uses independence only through the bound $f(\strat)/f(\fulleffort) \leq \rho^{\lvert \overline{\strat} \rvert}$. Under MMLRP, for every $\task \notin \strat$, MMLRP (Definition~\ref{def:mmlrp}) applied to the strategies $\strat \subseteq \strat \cup \{\task\}$ and the performances $\perf \subseteq \fullsuccess$ reads $f(\strat \cup \{\task\}) \pmid{\perf}{\strat} \geq \pmid{\perf}{\strat \cup \{\task\}} f(\strat)$, and summing it over all the performances $\perf$ in which $\task$ succeeds gives $\qk{\task} f(\strat \cup \{\task\}) \geq \pk{\task} f(\strat)$, and chaining these inequalities up to $\fulleffort$ gives the bound.
\end{remark}

\section{Budgeted Objectives}
\label{sec:min-budget}
\label{sec:budgeted-min-pay}
In this section we consider Min-Budget, the smallest budget that suffices to implement full effort, and Budgeted Min-Pay, the smallest expected payment that implements full effort with a given budget. For identical independent tasks, there exists an optimal contract that is a threshold contract, and it can be efficiently computed. For heterogeneous tasks, the problem is NP-hard, which implies hardness of approximation for Budgeted Min-Pay, and for Min-Budget we give an efficient $10$-approximation. We show that the price of separation of Min-Budget is $\nTasks$, which implies that it is infinite for Budgeted Min-Pay. Finally, for identical tasks, the structure of optimal contracts and the price of separation extend beyond independence under MMLRP.

\subsection{Identical Tasks}
\label{subsec:min-budget-identical}

For identical tasks, for both Min-Budget and Budgeted Min-Pay, there is always an optimal contract that is a threshold contract (Definition~\ref{def:threshold-contract} and Proposition~\ref{prop:count-threshold}). We utilize the results of Bond and Gomes~\cite[Propositions~2 and~3]{bond2009multitask} to find such a contract efficiently.

\begin{definition}[Threshold contract]
\label{def:threshold-contract}
For identical tasks, the \emph{threshold contract} with budget $B$, threshold $m \in \{0, \ldots, \nTasks\}$ and payment $\tau \in [0, B]$ is the contract that pays
\begin{equation*}
  t(\perf) =
  \begin{cases}
    B & \text{if } N > m, \\
    \tau & \text{if } N = m, \\
    0 & \text{if } N < m,
  \end{cases}
\end{equation*}
where $N = \lvert \perf \rvert$ is the number of tasks that succeed.
\end{definition}

\begin{lemma}[{Bond and Gomes~\cite[Lemma~3]{bond2009multitask}}]
\label{lem:count-mlrp}
Let the tasks be independent and identical, and let $\ell < \ell'$. Then for every $m < m'$,
\begin{equation*}
  \pmid{N = m'}{\ell'} \pmid{N = m}{\ell} \geq \pmid{N = m}{\ell'} \pmid{N = m'}{\ell} ,
\end{equation*}
with strict inequality if all four probabilities are positive.
\end{lemma}

\begin{proposition}
\label{prop:count-threshold}
Let the tasks be independent and identical. For every budget $B \geq \OPTbun{\MinBudget}$, some optimal contract for $\OPTbun{\BudgetedMinPay}(B)$ is a threshold contract with budget $B$. In particular, at $B = \OPTbun{\MinBudget}$ this is an optimal Min-Budget contract.
\end{proposition}

\begin{proof}
\begin{claim}
\label{claim:symmetrization}
Some optimal contract for $\OPTbun{\BudgetedMinPay}(B)$ is symmetric, that is, its payment depends on a performance only through its size.
\end{claim}

\begin{proof}
Let $t$ be an optimal contract for $\OPTbun{\BudgetedMinPay}(B)$, and let $\bar{t}(\perf) = \frac{1}{\nTasks!} \sum_{\sigma} t(\sigma \perf)$ be its average over all permutations $\sigma$ of $\Tasks$. It is symmetric, since any two performances of the same size are equivalent up to a permutation, and it pays at most $B$. For every strategy $\strat$,
\begin{equation*}
  \Ex{\strat}{\bar{t}(\perf)}
  = \frac{1}{\nTasks!} \sum_{\sigma} \sum_{\perf \in \Perfs} \pmid{\perf}{\strat} t(\sigma \perf)
  = \frac{1}{\nTasks!} \sum_{\sigma} \Ex{\sigma \strat}{t(\perf)} ,
\end{equation*}
where the second equality holds since $\pmid{\perf}{\strat} = \pmid{\sigma \perf}{\sigma \strat}$ by Eq.~\eqref{eq:equivariant}. Since $\sigma \fulleffort = \fulleffort$ and $\cost{\sigma \strat} = \cost{\strat}$, it follows that $\Ex{\fulleffort}{\bar{t}(\perf)} = \Ex{\fulleffort}{t(\perf)}$, and that averaging the IC constraints of $t$ against the strategies $\sigma \strat$ gives the IC constraint of $\bar{t}$ against $\strat$.
\end{proof}

By Claim~\ref{claim:symmetrization}, some optimal contract $t$ for $\OPTbun{\BudgetedMinPay}(B)$ is symmetric, and we write $t(m)$ for its payment when $m$ tasks succeed. By the IC constraint for full shirking and since $t \leq B$, it holds that $0 < \Ex{\fulleffort}{t(\perf)} \leq B$. Let $m^\star$ be the largest $m \in \{0, \ldots, \nTasks\}$ such that $B \pmid{N \geq m}{\nTasks} \geq \Ex{\fulleffort}{t(\perf)}$, which exists since this holds at $m = 0$. Then
\begin{equation*}
  B \pmid{N > m^\star}{\nTasks} < \Ex{\fulleffort}{t(\perf)} \leq B \pmid{N \geq m^\star}{\nTasks} ,
\end{equation*}
where the left inequality holds by the maximality of $m^\star$ if $m^\star < \nTasks$, and since $\pmid{N > \nTasks}{\nTasks} = 0$ if $m^\star = \nTasks$. In particular $\pmid{N = m^\star}{\nTasks} > 0$, so the threshold contract $t^\star$ with budget $B$, threshold $m^\star$ and payment
\begin{equation*}
  \tau = \frac{\Ex{\fulleffort}{t(\perf)} - B \pmid{N > m^\star}{\nTasks}}{\pmid{N = m^\star}{\nTasks}} \in (0, B]
\end{equation*}
satisfies $\Ex{\fulleffort}{t^\star(\perf)} = \Ex{\fulleffort}{t(\perf)}$.

It remains to show that $t^\star$ pays at most as much as $t$ under every deviation. Fix $\ell < \nTasks$ and a strategy $\strat$ with $\lvert \strat \rvert = \ell$. Since $t^\star$ pays $B$ above $m^\star$ and $0$ below it, $t^\star(m) - t(m)$ is non-negative for $m > m^\star$ and non-positive for $m < m^\star$. By Lemma~\ref{lem:count-mlrp} with $\ell' = \nTasks$, at the counts $m^\star$ and $m$, divided by $\pmid{N = m^\star}{\nTasks} > 0$,
\begin{equation*}
  \pmid{N = m}{\ell} \leq \frac{\pmid{N = m^\star}{\ell}}{\pmid{N = m^\star}{\nTasks}} \pmid{N = m}{\nTasks} \quad \text{for } m > m^\star ,
\end{equation*}
and the reverse inequality holds for $m < m^\star$. Hence, term by term,
\begin{align*}
  \Ex{\strat}{t^\star(\perf)} - \Ex{\strat}{t(\perf)}
  &= \sum_{m = 0}^{\nTasks} \pmid{N = m}{\ell} \bigl( t^\star(m) - t(m) \bigr) \\
  &\leq \frac{\pmid{N = m^\star}{\ell}}{\pmid{N = m^\star}{\nTasks}} \sum_{m = 0}^{\nTasks} \pmid{N = m}{\nTasks} \bigl( t^\star(m) - t(m) \bigr) \\
  &= 0 .
\end{align*}
So $t^\star$ implements full effort, since $t$ does, and it is optimal since its expected payment is that of $t$.
\end{proof}

We now utilize this structure to find an optimal contract efficiently.

\begin{proposition}[{Bond and Gomes~\cite[Proposition~3]{bond2009multitask}}]
\label{prop:bond-gomes-ic}
Let the tasks be independent and identical, and let $t$ be a threshold contract. If $t$ satisfies the IC constraints for full shirking and for shirking on a single task, then $t$ implements $\fulleffort$.
\end{proposition}

\begin{proof}[Proof sketch]
The agent's utility from exerting effort on $\ell \in \{0, \ldots, \nTasks\}$ tasks is convex and then concave in $\ell$ \cite[Proposition~2]{bond2009multitask}. For the convex part, the utility is maximized at one of its endpoints, either at $\ell = 0$, which is ruled out by the IC constraint for full shirking, or at the first point of the concave part. For the concave part, the difference in utility between $\ell + 1$ and $\ell$ tasks is non-increasing in $\ell$, so it is minimized at $\ell = \nTasks - 1$, where it is non-negative by the IC constraint for shirking on a single task.
\end{proof}

Our algorithm searches over the threshold $m$, and for each threshold it uses the smallest budget that implements full effort.

\begin{definition}[Threshold budget]
\label{def:threshold-budget}
For a threshold $m \in \{0, \ldots, \nTasks\}$, the \emph{threshold budget} $B(m)$ is the smallest budget of a threshold contract (Definition~\ref{def:threshold-contract}) with threshold $m$ that implements $\fulleffort$, that is, by Proposition~\ref{prop:bond-gomes-ic},
\begin{equation*}
  \begin{aligned}
    B(m) = \min_{B, \tau} \quad & B \\
    \text{s.t.} \quad & \tau \bigl( \pmid{N = m}{\nTasks} - \pmid{N = m}{\nTasks - 1} \bigr) + B \bigl( \pmid{N > m}{\nTasks} - \pmid{N > m}{\nTasks - 1} \bigr) \geq c \qquad (\mathrm{IC}_{\nTasks - 1}) \\
    & \tau \bigl( \pmid{N = m}{\nTasks} - \pmid{N = m}{0} \bigr) + B \bigl( \pmid{N > m}{\nTasks} - \pmid{N > m}{0} \bigr) \geq \nTasks c \qquad (\mathrm{IC}_0) \\
    & 0 \leq \tau \leq B ,
  \end{aligned}
\end{equation*}
where $c$ is the per-task cost.
\end{definition}

\begin{lemma}
\label{lem:min-budget-threshold}
Let the tasks be independent and identical with $\pid < 1$. Then $\OPTbun{\MinBudget} = \min_{m \in \{0, \ldots, \nTasks\}} B(m)$, and $B(m)$ is quasi-convex in $m$ and constant only at its minimum.
\end{lemma}

\begin{proof}
By Propositions~\ref{prop:count-threshold} and~\ref{prop:bond-gomes-ic}, $\OPTbun{\MinBudget} =\min_{m \in \{0, \ldots, \nTasks\}} B(m)$. It remains to show that $B(m)$ is quasi-convex and constant only at its minimum, that is, strictly decreasing in $m$, then constant at its minimum, then strictly increasing.

Write the payment at the threshold as $\tau = \alpha B$ with $\alpha \in [0, 1]$. With effort on $\ell$ tasks, the contract pays in expectation
\begin{equation*}
  B \bigl( \pmid{N > m}{\ell} + \alpha \pmid{N = m}{\ell} \bigr) = B \bigl( (1 - \alpha) \pmid{N > m}{\ell} + \alpha \pmid{N > m - 1}{\ell} \bigr) .
\end{equation*}
So for $\ell \in \{0, \nTasks - 1\}$ its $\mathrm{IC}_\ell$ constraint is equivalent to $B \cdot G_\ell(m - \alpha) \geq (\nTasks - \ell) c$, where $G_\ell \colon [-1, \nTasks] \to \Reals_{\geq 0}$ is defined by
\begin{equation*}
  G_\ell(x) = (1 - x + \lfloor x \rfloor) \bigl( \pmid{N > \lfloor x \rfloor}{\nTasks} - \pmid{N > \lfloor x \rfloor}{\ell} \bigr) + (x - \lfloor x \rfloor) \bigl( \pmid{N > \lfloor x \rfloor + 1}{\nTasks} - \pmid{N > \lfloor x \rfloor + 1}{\ell} \bigr) ,
\end{equation*}
the gap between the probabilities of exceeding $x$ under full effort and under effort on $\ell$ tasks, interpolated linearly between consecutive integers. For $x = m - \alpha$,
\begin{equation*}
  G_\ell(m - \alpha) = (1 - \alpha) \bigl( \pmid{N > m}{\nTasks} - \pmid{N > m}{\ell} \bigr) + \alpha \bigl( \pmid{N > m - 1}{\nTasks} - \pmid{N > m - 1}{\ell} \bigr)
\end{equation*}
is the gap between the expected payments per unit of budget under full effort and under effort on $\ell$ tasks. Hence at any threshold $m$ the minimum attainable budget is\footnote{Here $c/0 = +\infty$, which occurs only at the endpoints $x \in \{-1, \nTasks\}$, where the contract pays on every performance or on none.}
\begin{equation*}
  B(m) = \min_{\alpha \in [0, 1]} \max \biggl\{ \frac{c}{G_{\nTasks - 1}(m - \alpha)} , \frac{\nTasks c}{G_0(m - \alpha)} \biggr\} .
\end{equation*}

We first show that $G_\ell$ is quasi-concave on $[-1, \nTasks]$ and constant only at its maximum. On the integers, $G_\ell(m) - G_\ell(m-1) = \pmid{N = m}{\ell} - \pmid{N = m}{\nTasks}$, which is positive exactly when the likelihood ratio $\pmid{N = m}{\nTasks} / \pmid{N = m}{\ell} \in (0, \infty]$ is below one, where the numerator is positive since $\pid < 1$. By Lemma~\ref{lem:count-mlrp} with $\ell' = \nTasks$, the ratio is non-decreasing in $m$ and strictly increasing while finite, so it equals one for at most one $m$. Hence these differences are positive, then zero for at most one value of $m$, then negative. Since $G_\ell$ is linear between consecutive integers, it is strictly increasing on $[-1, \nTasks]$, then constant at its maximum on at most one unit interval, then strictly decreasing, as claimed.

Consequently, $c / G_{\nTasks - 1}$ and $\nTasks c / G_0$ are quasi-convex and constant only at their minimum, and so is their maximum, since where the maximum is constant it equals one of the two at its minimum. $B(m)$ is the minimum of this maximum over $x = m - \alpha \in [m-1, m]$, and minimizing over the sliding interval $[m-1, m]$ keeps the maximum quasi-convex and constant only at its minimum, now as a function of $m$.
\end{proof}

\begin{lemma}
\label{lem:budgeted-threshold}
Let the tasks be independent and identical with $\pid < 1$, and let $B \geq \OPTbun{\MinBudget}$. The thresholds $m$ with $B(m) \leq B$ form an interval that contains every minimizer of $B(m)$. If $m^\dagger$ is the largest of them, then the cheapest threshold contract with budget $B$ and threshold $m^\dagger$ that implements $\fulleffort$ is an optimal contract for $\OPTbun{\BudgetedMinPay}(B)$.
\end{lemma}

\begin{proof}
By Propositions~\ref{prop:count-threshold} and~\ref{prop:bond-gomes-ic}, it suffices to find the cheapest threshold contract with budget $B$ that satisfies the IC constraints for full shirking and for shirking on a single task.

First of all, the higher the threshold, the lower the expected payment. If $t$ and $t'$ are threshold contracts with budget $B$ and thresholds $m < m'$, then $t'(\perf) = 0 \leq t(\perf)$ for $\lvert \perf \rvert < m'$ and $t'(\perf) \leq B = t(\perf)$ for $\lvert \perf \rvert \geq m'$. At a fixed threshold, a lower $\tau$ also lowers the payment.

Second, the feasible thresholds form an interval. A threshold $m$ admits a threshold contract with budget $B$ that satisfies both IC constraints if and only if $B(m) \leq B$, since the MLRP of Lemma~\ref{lem:count-mlrp} implies first-order stochastic dominance, so the coefficients $\pmid{N > m}{\nTasks} - \pmid{N > m}{\ell}$ of $B$ in Definition~\ref{def:threshold-budget} are non-negative. By Lemma~\ref{lem:min-budget-threshold}, $B(m)$ is quasi-convex, and since its minimum is $\OPTbun{\MinBudget} \leq B$, the thresholds with $B(m) \leq B$ form an interval that contains every minimizer.

Since a higher threshold and a lower $\tau$ are cheaper, the cheapest contract is the one at the largest of these thresholds, $m^\dagger$, with the smallest feasible payment.
\end{proof}

\begin{algorithm}[t]
\caption{Optimal Min-Budget and Budgeted Min-Pay contracts for identical independent tasks}
\label{alg:min-budget-search}
\SetKwBlock{StepMinBudget}{Step 1 (Min-Budget).}{}
\SetKwBlock{StepBudgeted}{Step 2 (Budgeted Min-Pay).}{}
\SetArgSty{textup}
\KwIn{an instance $I$ with identical independent tasks and an objective, Min-Budget or Budgeted Min-Pay with a budget $B$.}
\KwOut{an optimal contract for the given objective, or $\OPTbun{\BudgetedMinPay}(B) = \infty$.}
\StepMinBudget{
$m^\star \gets$ ternary search over $m \in \{0, \ldots, \nTasks\}$ minimizing $B(m)$\;
$\tau^\star \gets$ the payment of an optimal solution of the program in Definition~\ref{def:threshold-budget} at $m^\star$\;
\lIf{the objective is Min-Budget}{\Return{the threshold contract with budget $B(m^\star)$, threshold $m^\star$ and payment $\tau^\star$}}
}
\StepBudgeted{
\lIf{$B < B(m^\star)$}{\Return{$\OPTbun{\BudgetedMinPay}(B) = \infty$}}
$m^\dagger \gets$ binary search for the largest $m \in \{m^\star, \ldots, \nTasks\}$ with $B(m) \leq B$\;
$\tau^\dagger \gets$ the smallest $\tau \in [0, B]$ such that $(B, \tau)$ satisfies the constraints of Definition~\ref{def:threshold-budget} at $m^\dagger$\;
\Return{the threshold contract with budget $B$, threshold $m^\dagger$ and payment $\tau^\dagger$}\;
}
\end{algorithm}

\begin{theorem}
\label{thm:lineartime}
\label{prop:budgeted-lineartime}
Let the tasks be independent and identical with $\pid < 1$. For Min-Budget, and for Budgeted Min-Pay with a budget $B$, Algorithm~\ref{alg:min-budget-search} returns an optimal contract, or correctly reports $\OPTbun{\BudgetedMinPay}(B) = \infty$, using $O(\log \nTasks)$ queries of the cumulative distribution and $O(\log \nTasks)$ additional arithmetic operations and comparisons.
\end{theorem}

\begin{proof}
\emph{Min-Budget.} By Lemma~\ref{lem:min-budget-threshold}, $\OPTbun{\MinBudget}$ is the minimum of $B(m)$, and since $B(m)$ is quasi-convex and constant only at its minimum, ternary search over $m$ finds a minimizer $m^\star$. By Definition~\ref{def:threshold-budget}, the returned threshold contract, with budget $B(m^\star) = \OPTbun{\MinBudget}$, threshold $m^\star$ and payment $\tau^\star$, implements $\fulleffort$, so it is an optimal Min-Budget contract.

\emph{Budgeted Min-Pay.} If $B < B(m^\star) = \OPTbun{\MinBudget}$, then $\OPTbun{\BudgetedMinPay}(B) = \infty$ by Eq.~\eqref{eq:budgeted-min-pay}. Otherwise, by Lemma~\ref{lem:budgeted-threshold}, the thresholds with $B(m) \leq B$ form an interval that contains $m^\star$, so the binary search over $\{m^\star, \ldots, \nTasks\}$ returns the largest of them, $m^\dagger$. With the smallest feasible payment $\tau^\dagger$, the returned contract is the cheapest threshold contract with budget $B$ and threshold $m^\dagger$ that implements $\fulleffort$, so it is optimal by Lemma~\ref{lem:budgeted-threshold}.

\emph{Running time.} The algorithm performs a ternary search and a binary search over $m$, and each of them takes $O(\log \nTasks)$ iterations. In each iteration we compute $B(m)$. Each coefficient of the program in Definition~\ref{def:threshold-budget} requires $O(1)$ queries and arithmetic operations, and since the program has two variables and four constraints, it is solved with $O(1)$ arithmetic operations and comparisons. The same holds for the computation of $\tau^\dagger$. Hence, the algorithm uses $O(\log \nTasks)$ queries and $O(\log \nTasks)$ additional arithmetic operations and comparisons.
\end{proof}

\begin{proposition}
\label{prop:sure-success}
\label{cor:budgeted-sure-success}
For identical independent tasks with $\pid = 1$, the AoN contract that pays $\nTasks c / (1 - \qid^{\nTasks})$ on success on all tasks is an optimal Min-Budget contract, and for every budget $B \geq \OPTbun{\MinBudget}$ it is an optimal contract for $\OPTbun{\BudgetedMinPay}(B)$.
\end{proposition}

\noindent The proof is in Appendix~\ref{app:sure-success}.

\subsection{Heterogeneous Tasks}

We first show that deciding whether $\OPTbun{\MinBudget} > B$ for a given budget $B$ is NP-hard, and hence so is finding an optimal Min-Budget contract. This implies that Budgeted Min-Pay cannot be approximated within any factor. Finally, we give an efficient $10$-approximation for Min-Budget.

\begin{theorem}
\label{thm:min-budget-np-hard}
Given an instance with independent tasks and a rational budget $B$, it is NP-hard to decide whether $\OPTbun{\MinBudget} > B$.
\end{theorem}

\emph{Proof sketch.} We reduce from \textsc{Subset Sum}~\cite{karp2009reducibility}, with positive integers $\omega_1, \ldots, \omega_n$ and a target $M$, to an instance with $n+1$ tasks in which the cost of each task $k \in [n]$ is $\omega_k$. We choose the success probabilities so that the probability that all tasks of $D \subseteq [n]$ fail under effort is approximately $e^{-\delta \cost{D}}$ for a small $\delta > 0$, and thus depends on $D$ only through $\cost{D}$. With a suitable task $n+1$ and budget $B$, the agent's gain from shirking on $D$ under a contract with budget $B$ is then, up to a small error, a downward parabola in $\cost{D}$ with its top at $\cost{D} = M$, minus a constant that lies halfway between its value at the top and its value at $\cost{D} = M \pm 1$. Since $\cost{D}$ is an integer, this gain is positive if and only if $\cost{D} = M$. For a yes-instance, we use the positive gain, a mixed deviation and MMLRP to show that deterring the deviation requires a budget strictly larger than $B$. For a no-instance, every gain is negative, and we give a contract with budget $B$ that implements full effort.

\begin{proof}
We prove the theorem by a reduction from \textsc{Subset Sum}~\cite{karp2009reducibility}. This problem receives as input positive integers $\omega_1, \dots, \omega_n$, possibly with repetitions, and a positive integer $M$. The question is whether there exists a subset $D \subseteq [n]$ such that $\sum_{k \in D} \omega_k = M$.

\emph{(i) Instance construction.} Given an instance of \textsc{Subset Sum}, we construct an instance with $n+1$ tasks, denoted $K = [n+1]$, where for every $k \in [n]$ it holds that $\ck{k} = \omega_k$, $\qk{k} = 0$, and the success probability $\pk{k}$ is the sole solution of
\begin{equation*}
  \frac{1}{1 - \pk{k}} = 1 + \delta \omega_k + \frac{\delta^2 \omega_k^2}{2},
  \quad
  \delta = \frac{1}{8M^3},
\end{equation*}
the second-order Taylor polynomial of $e^{\delta \omega_k}$ (which is rational). Write $\psi(D) = \prod_{k \in D} (1 - \pk{k})$ for the probability that every task of $D$ fails under effort. The task $n+1$ has $\qk{n+1} = 0$, and its success probability and cost are given by
\begin{equation*}
  (1 - \pk{n+1}) \cost{[n]} = \frac{g \delta^2}{2} \Bigl( M^2 - \frac{1}{2} \Bigr) ,
  \quad
  \ck{n+1} = \frac{g}{\psi([n])} + \frac{\cost{[n]}}{\prod_{k \in [n]} \pk{k}} ,
  \quad \text{where} \quad
  g = \frac{1}{\delta + \delta^2 M} ,
\end{equation*}
and the budget is
\begin{equation*}
  B = \frac{\ck{n+1} + g}{\pk{n+1}} + \cost{[n]} .
\end{equation*}
Since $0 < \frac{g \delta^2}{2} (M^2 - \frac{1}{2}) < \delta M^2 \le \cost{[n]}$ it holds that $\pk{n+1} \in (0, 1)$. All parameters are rationals of polynomial bit length, hence the construction takes polynomial time.

\emph{(ii) Lower bound on $\OPTbun{\MinBudget}$ for a yes-instance.}
Suppose that $\cost{D} = M$ for some $D \subseteq [n]$, which is nonempty since $M > 0$. Consider the mixed deviation that shirks on task $n+1$ with probability $1 - \pk{n+1}$, on $D$ with probability $\psi(D)$, and on every task with probability $\pk{n+1} - \psi(D)$. The last weight is positive. For every $D \subseteq [n]$ it holds that
\begin{equation}
\label{eq:psi-lower}
  \frac{1}{\psi(D)} = \prod_{k \in D} \Bigl( 1 + \delta \omega_k + \frac{\delta^2 \omega_k^2}{2} \Bigr) \ge 1 + \delta \cost{D} + \frac{\delta^2 \cost{D}^2}{2} ,
\end{equation}
So $\pk{n+1} - \psi(D) \ge \pk{n+1} - 1/(1 + \delta M) = g \delta^2 M - (1 - \pk{n+1}) > g \delta^2 M / 2$, by the choice of $g$ and since $1 - \pk{n+1} < g \delta^2 M / 2$ as $\cost{[n]} \ge M$.

By LP duality, as in~\cite{saig2024incentivizing}, every contract that implements full effort has budget at least the expected cost that this mixed deviation saves divided by its total variation distance from full effort. We compute both.

For the distance, independent tasks satisfy MMLRP by Observation~\ref{obs:independent-mmlrp} thus it holds that:
\begin{equation*}
  \frac{(1 - \pk{n+1}) \pmid{\perf}{[n]} + \psi(D) \pmid{\perf}{K \setminus D} + (\pk{n+1} - \psi(D)) \pmid{\perf}{\emptyset}}{\pmid{\perf}{K}}
\end{equation*}
is non-increasing in $\perf$. At $\perf = [n]$ only the strategy that shirks on task $n+1$ can produce $\perf$, and at $\perf = K \setminus D$ only the strategy that shirks on $D$ can. In both cases the ratio is $1$, since $(1 - \pk{n+1}) \pmid{[n]}{[n]} = \pmid{[n]}{K}$ and $\psi(D) \pmid{K \setminus D}{K \setminus D} = \pmid{K \setminus D}{K}$. So the mixed deviation is at least as likely as full effort to produce every outcome in which task $n+1$ fails or every task of $D$ fails. It never produces the remaining outcomes, in which task $n+1$ and some task of $D$ succeed. Their probability under full effort, $\pk{n+1} (1 - \psi(D))$, is therefore the total variation distance.

The expected cost that the mixed deviation saves is
\begin{equation*}
\begin{aligned}
  &(1 - \pk{n+1}) \ck{n+1} + \psi(D) \cost{D} + \bigl( \pk{n+1} - \psi(D) \bigr) \cost{K} \\
  &\quad = \pk{n+1} \bigl( 1 - \psi(D) \bigr) B + \psi(D) \Bigl( \cost{D} - (1 - \pk{n+1}) \cost{[n]} - g \Bigl( \frac{1}{\psi(D)} - 1 \Bigr) \Bigr) \\
  &\quad > \pk{n+1} \bigl( 1 - \psi(D) \bigr) B ,
\end{aligned}
\end{equation*}
where the equality substitutes $\cost{K} = \ck{n+1} + \cost{[n]}$ and $\ck{n+1} = \pk{n+1} B - g - \pk{n+1} \cost{[n]}$, the choice of $B$, and the inequality holds since the bracket is positive, as we show now. By the choice of $g$ we have $1 - g \delta = g \delta^2 M$, so for every $x \in \Reals$
\begin{equation}
\label{eq:ss-square}
  x - g \Bigl( \delta x + \frac{\delta^2 x^2}{2} \Bigr)
  = g \delta^2 M x - \frac{g \delta^2 x^2}{2}
  = \frac{g \delta^2}{2} \bigl( 2 M x - x^2 \bigr)
  = \frac{g \delta^2}{2} \bigl( M^2 - (x - M)^2 \bigr) ,
\end{equation}
a parabola with its top at $x = M$, and by the definition of $\pk{n+1}$ the term $(1 - \pk{n+1}) \cost{[n]} = \frac{g \delta^2}{2} (M^2 - \frac{1}{2})$ lies halfway between its top and its value at distance one from the top. Hence
\begin{equation*}
\begin{aligned}
  \cost{D} - (1 - \pk{n+1}) \cost{[n]} - g \Bigl( \frac{1}{\psi(D)} - 1 \Bigr)
  &\ge M - g \Bigl( \delta M + \frac{\delta^2 M^2}{2} + \delta^3 M^3 \Bigr) - \frac{g \delta^2}{2} \Bigl( M^2 - \frac{1}{2} \Bigr) \\
  &= \frac{g \delta^2}{2} \Bigl( \frac{1}{2} - 2 \delta M^3 \Bigr)
  = \frac{g \delta^2}{8}
  > 0 ,
\end{aligned}
\end{equation*}
where the inequality uses $1/\psi(D) \le e^{\delta M} \le 1 + \delta M + \delta^2 M^2/2 + \delta^3 M^3$, by the Taylor series of $e^y$ and $\delta M \le 1$, and the first equality uses Eq.~\eqref{eq:ss-square} at $x = M$ and $2 \delta M^3 = 1/4$. Dividing the cost by the distance $\pk{n+1}(1 - \psi(D))$, every contract that implements full effort has budget above $B$, so $\OPTbun{\MinBudget} > B$.

\emph{(iii) Upper bound on $\OPTbun{\MinBudget}$ for a no-instance.}
Suppose next that no subset sums to $M$. We show that the contract
\begin{equation*}
  t(\perf) =
  \begin{cases}
    B & \text{if } n+1 \in \perf \text{ and } \perf \ne \{n+1\}, \\
    B - \dfrac{g}{\pk{n+1} \psi([n])} & \text{if } \perf = \{n+1\}, \\
    \dfrac{\cost{[n]}}{\prod_{k \in [n]} \pk{k}} & \text{if } \perf = [n], \\
    0 & \text{otherwise},
  \end{cases}
\end{equation*}
implements full effort. Full effort, shirking on task $n+1$ and shirking on every task all give the agent utility $0$, since $\prod_{k \in [n]} \pk{k} \cdot t([n]) = \cost{[n]}$ and $\Ex{K}{t(\perf)} = \pk{n+1} B - g + (1 - \pk{n+1}) \cost{[n]} = \cost{K}$ by the choice of $B$. By the choice of $\ck{n+1}$ and $B$, both $\frac{g}{\pk{n+1} \psi([n])}$ and $\frac{\cost{[n]}}{\prod_{k \in [n]} \pk{k}}$ are at most $\frac{\ck{n+1}}{\pk{n+1}} \le B$, so $0 \le t \le B$. Every other strategy $\strat \subsetneq [n]$ is never paid, so its utility is $-\cost{\strat} \le 0$. The remaining strategies are $K \setminus D$ for nonempty $D \subseteq [n]$. It leaves the probability $\pk{n+1}$ that task $n+1$ succeeds unchanged, never produces $[n]$, and makes task $n+1$ the only success with probability $\pk{n+1} \psi([n]) / \psi(D)$. Its utility is therefore
\begin{equation*}
  \Ex{K \setminus D}{t(\perf)} - \cost{K \setminus D}
  = \pk{n+1} B - \frac{g}{\psi(D)} - \cost{K} + \cost{D}
  = \cost{D} - (1 - \pk{n+1}) \cost{[n]} - g \Bigl( \frac{1}{\psi(D)} - 1 \Bigr) ,
\end{equation*}
the same quantity as the bracket in step~(ii). It is negative for every nonempty $D \subseteq [n]$, as
\begin{equation*}
\begin{aligned}
  \cost{D} - (1 - \pk{n+1}) \cost{[n]} - g \Bigl( \frac{1}{\psi(D)} - 1 \Bigr)
  &\le \cost{D} - g \Bigl( \delta \cost{D} + \frac{\delta^2 \cost{D}^2}{2} \Bigr) - (1 - \pk{n+1}) \cost{[n]} \\
  &= \frac{g \delta^2}{2} \bigl( M^2 - (\cost{D} - M)^2 \bigr) - \frac{g \delta^2}{2} \Bigl( M^2 - \frac{1}{2} \Bigr) \\
  &\le \frac{g \delta^2}{2} \bigl( M^2 - 1 \bigr) - \frac{g \delta^2}{2} \Bigl( M^2 - \frac{1}{2} \Bigr)
  = - \frac{g \delta^2}{4}
  < 0 ,
\end{aligned}
\end{equation*}
by Eq.~\eqref{eq:psi-lower}, Eq.~\eqref{eq:ss-square} and the definition of $\pk{n+1}$, and since $\cost{D} - M$ is a nonzero integer. So $t$ implements full effort with budget $B$, and $\OPTbun{\MinBudget} \le B$.
\end{proof}

\begin{corollary}
\label{cor:budgeted-min-pay-np-hard}
For independent tasks and every $\rho \geq 1$, it is NP-hard to approximate $\OPTbun{\BudgetedMinPay}(B)$ to within a multiplicative factor $\rho$.
\end{corollary}

\begin{proof}
By Eq.~\eqref{eq:budgeted-min-pay}, $\OPTbun{\BudgetedMinPay}(B) = \infty$ exactly when $\OPTbun{\MinBudget} > B$, and this is NP-hard to decide by Theorem~\ref{thm:min-budget-np-hard}. Since $\rho \cdot \OPTbun{\BudgetedMinPay}(B)$ is finite if and only if $\OPTbun{\BudgetedMinPay}(B)$ is, a $\rho$-approximation decides whether $\OPTbun{\BudgetedMinPay}(B) = \infty$.
\end{proof}

We now turn to the positive result of an $O(1)$ approximation for  $\OPTbun{\MinBudget}$.

\begin{theorem}
\label{thm:min-budget-approx}
For independent tasks, there exists a contract that implements full effort with budget at most $10 \cdot \OPTbun{\MinBudget}$, and it can be computed efficiently.
\end{theorem}

The proof rests on a connection between Min-Budget and Min-Variance contracts, in three steps.
\begin{enumerate}
  \item \emph{Tractability.} Unlike Min-Budget, which is NP-hard (Theorem~\ref{thm:min-budget-np-hard}), a Min-Variance contract is computationally tractable for independent tasks (Lemma~\ref{lem:min-variance}).
  \item \emph{Lower bound.} The payment of a contract $t$ on the (random) performance is a random variable supported on $[0, \max_{\perf} t(\perf)]$, so we can lower bound the budget by the standard deviation (up to a constant). Applied to an optimal Min-Budget contract, whose variance is at least that of a Min-Variance contract, this bounds $\OPTbun{\MinBudget}$ from below in terms of the variance of the Min-Variance contract (Lemma~\ref{lem:min-budget-lower-bound}).
  \item \emph{Approximation.} We clip and shift a Min-Variance contract (Figure~\ref{fig:clip-shift}) and then rescale it (Figure~\ref{fig:rescale}), so that its budget is at most $10 \cdot \OPTbun{\MinBudget}$. Using the lower bound and known concentration bounds, we prove it still implements full effort.
\end{enumerate}
We start by formally defining Min-Variance contracts.

\begin{definition}[Min-Variance contract~\cite{saig2024incentivizing}]
\label{def:min-variance}
A \emph{Min-Variance contract} is a contract in
\begin{equation*}
  \operatorname*{arg\,min}_{t \in \mathcal{T}^{\star}} \Varx{\fulleffort}{t(\perf)} ,
  \qquad
  \mathcal{T}^{\star} = \bigl\{ t \in \Reals_{\ge 0}^{\Perfs} : t \text{ implements full effort} \bigr\} ,
\end{equation*}
that is, it minimizes the variance of the payment under full effort among all contracts that implement full effort.
\end{definition}

\begin{lemma}
\label{lem:min-variance}
Let the tasks be independent. The separable contract $t^{\Sep}$ of Lemma~\ref{lem:separable-single},
\begin{equation*}
  t^{\Sep}(\perf) = \sum_{\task \in \perf} \frac{\ck{\task}}{\pk{\task} - \qk{\task}} ,
\end{equation*}
is a Min-Variance contract (Definition~\ref{def:min-variance}), with variance
\begin{equation*}
  \sigma^2 = \Varx{\fulleffort}{t^{\Sep}(\perf)} = \sum_{\task \in \Tasks} \Bigl( \frac{\ck{\task}}{\pk{\task} - \qk{\task}} \Bigr)^2 \pk{\task} (1 - \pk{\task}) .
\end{equation*}
\end{lemma}

\begin{proof}
Let $t$ implement full effort. We first make $t$ separable without increasing its variance, and then minimize the variance of a separable contract.

For every task $\task$, let $\bar{t}_{\task}(1)$ and $\bar{t}_{\task}(0)$ be the expected payment of $t$ given a success and given a failure on task $\task$,
\begin{equation*}
  \bar{t}_{\task}(1) = \Ex{\fulleffort}{t(\perf) \mid \task \in \perf} ,
  \qquad
  \bar{t}_{\task}(0) =
  \begin{cases}
    \Ex{\fulleffort}{t(\perf) \mid \task \notin \perf} & \text{if } \pk{\task} < 1 , \\
    0 & \text{if } \pk{\task} = 1 ,
  \end{cases}
\end{equation*}
and let $\bar{t}$ be the contract that pays $\bar{t}_{\task}(1)$ for a success on task $\task$ and $\bar{t}_{\task}(0)$ for a failure, that is, $\bar{t}(\perf) = \sum_{\task \in \Tasks} \bar{t}_{\task}(\ind[\task \in \perf])$. By the law of total expectation, conditioning on the outcome of task $\task$,
\begin{equation*}
  \Ex{\fulleffort}{t(\perf)} = \pk{\task} \bar{t}_{\task}(1) + (1 - \pk{\task}) \bar{t}_{\task}(0), \qquad \Ex{\fulleffort \setminus \{\task\}}{t(\perf)} \ge \qk{\task} \bar{t}_{\task}(1) + (1 - \qk{\task}) \bar{t}_{\task}(0) ,
\end{equation*}
where the inequality holds since, given the outcome of task $\task$, the other tasks have the same distribution under $\fulleffort \setminus \{\task\}$ as under $\fulleffort$. It is an equality if $\pk{\task} < 1$, and if $\pk{\task} = 1$ it holds since $t \ge 0$. Since $t$ implements full effort, the agent weakly prefers full effort to shirking on task $\task$, so
\begin{equation*}
  \ck{\task} \le \Ex{\fulleffort}{t(\perf)} - \Ex{\fulleffort \setminus \{\task\}}{t(\perf)} \le (\pk{\task} - \qk{\task}) \bigl( \bar{t}_{\task}(1) - \bar{t}_{\task}(0) \bigr) .
\end{equation*}
Hence $\bar{t}$ is separable (Eq.~\eqref{eq:separable}), with $t_0 = \sum_{\task \in \Tasks} \bar{t}_{\task}(0)$ and $\tk{\task} = \bar{t}_{\task}(1) - \bar{t}_{\task}(0) \ge \ck{\task}/(\pk{\task} - \qk{\task}) > 0$. By Lemma~\ref{lem:separable-decouple}, $\bar{t}$ implements full effort as well.

Fix a task $\task$. We show that $\mathrm{Cov}_{\perf \sim P_{\fulleffort}}( t(\perf), \bar{t}_{\task}(\ind[\task \in \perf]) ) = \Varx{\fulleffort}{\bar{t}_{\task}(\ind[\task \in \perf])}$. If $\pk{\task} = 1$, then $\bar{t}_{\task}(\ind[\task \in \perf]) = \bar{t}_{\task}(1)$ with probability one, so its variance is zero, and hence so is its covariance with $t(\perf)$. If $\pk{\task} < 1$, then by definition $\Ex{\fulleffort}{t(\perf) \mid \task \in \perf} = \bar{t}_{\task}(1)$ and $\Ex{\fulleffort}{t(\perf) \mid \task \notin \perf} = \bar{t}_{\task}(0)$. Hence, by the law of total expectation,
\begin{equation*}
  \begin{aligned}
  &\Ex{\fulleffort}{t(\perf) \, \bar{t}_{\task}(\ind[\task \in \perf])} \\
  &= \pk{\task} \Ex{\fulleffort}{t(\perf) \, \bar{t}_{\task}(\ind[\task \in \perf]) \mid \task \in \perf} + (1 - \pk{\task}) \Ex{\fulleffort}{t(\perf) \, \bar{t}_{\task}(\ind[\task \in \perf]) \mid \task \notin \perf} \\
  &= \pk{\task} \bar{t}_{\task}(1) \Ex{\fulleffort}{t(\perf) \mid \task \in \perf} + (1 - \pk{\task}) \bar{t}_{\task}(0) \Ex{\fulleffort}{t(\perf) \mid \task \notin \perf} \\
  &= \pk{\task} \bar{t}_{\task}(1)^2 + (1 - \pk{\task}) \bar{t}_{\task}(0)^2
  = \Ex{\fulleffort}{\bar{t}_{\task}(\ind[\task \in \perf])^2},
    \end{aligned}
\end{equation*}
where the second equality holds since, given the outcome of task $\task$, the term $\bar{t}_{\task}(\ind[\task \in \perf])$ is a constant. Similarly,
\begin{equation*}
  \Ex{\fulleffort}{t(\perf)}
  = \pk{\task} \bar{t}_{\task}(1) + (1 - \pk{\task}) \bar{t}_{\task}(0)
  = \Ex{\fulleffort}{\bar{t}_{\task}(\ind[\task \in \perf])} .
\end{equation*}
Hence, subtracting the product of the two means from the first display,
\begin{equation*}
  \mathrm{Cov}_{\perf \sim P_{\fulleffort}}\bigl( t(\perf), \bar{t}_{\task}(\ind[\task \in \perf]) \bigr) = \Varx{\fulleffort}{\bar{t}_{\task}(\ind[\task \in \perf])} .
\end{equation*}
 Summing over $\task$, and since the terms of $\bar{t}$ are independent across tasks, $\mathrm{Cov}_{\perf \sim P_{\fulleffort}}( t(\perf), \bar{t}(\perf) ) = \Varx{\fulleffort}{\bar{t}(\perf)}$. Hence
\begin{equation*}
  \begin{aligned}
  0 \le \Varx{\fulleffort}{t(\perf) - \bar{t}(\perf)}
  &= \Varx{\fulleffort}{t(\perf)} - 2 \, \mathrm{Cov}_{\perf \sim P_{\fulleffort}}\bigl( t(\perf), \bar{t}(\perf) \bigr) + \Varx{\fulleffort}{\bar{t}(\perf)} \\
  &= \Varx{\fulleffort}{t(\perf)} - \Varx{\fulleffort}{\bar{t}(\perf)} .
  \end{aligned}
\end{equation*}

\emph{Among separable contracts, task by task.} Since the tasks are independent, so are the payments of a separable contract for the different tasks, and its variance is the sum of their variances. By Lemma~\ref{lem:separable-decouple}, a separable contract implements full effort if and only if the single-task contract paying $\tk{\task}$ on success implements effort for every task $\task$ when $\task$ is the only task. Hence minimizing the variance over separable contracts that implement full effort amounts to minimizing it for each task separately, over single-task contracts that implement effort. With two outcomes, the contract paying $\ck{\task}/(\pk{\task} - \qk{\task})$ on success and nothing on failure minimizes this variance~\cite[Proposition~3]{saig2024incentivizing}, so
\begin{equation*}
  \Varx{\fulleffort}{\bar{t}(\perf)}
  \ge \Varx{\fulleffort}{t^{\Sep}(\perf)} ,
\end{equation*}
which together with the previous paragraph shows that $\Varx{\fulleffort}{t(\perf)} \ge \Varx{\fulleffort}{t^{\Sep}(\perf)}$. By Lemma~\ref{lem:separable-single}, $t^{\Sep}$ implements full effort, so it is a Min-Variance contract. Its variance is $\sigma^2$ since $t^{\Sep}$ pays $\ck{\task}/(\pk{\task}-\qk{\task})$ on the success of each task, independently across tasks.
\end{proof}

\begin{lemma}
\label{lem:min-budget-lower-bound}
For independent tasks,
\begin{equation*}
  \OPTbun{\MinBudget} \geq \max \Bigl\{ \cost{\fulleffort}, \max_{\task \in \Tasks} \frac{\ck{\task}}{\pk{\task} - \qk{\task}}, 2 \sigma \Bigr\} .
\end{equation*}
\end{lemma}

\begin{proof}
Let $t$ implement full effort, and let $t_{\max} = \max_{\perf \in \Perfs} t(\perf)$. By the IC constraint for full shirking,
\begin{align*}
  \cost{\fulleffort}
  &\leq \Ex{\fulleffort}{t(\perf)} - \Ex{\fullshirk}{t(\perf)} \\
  &= \sum_{\perf \in \Perfs} t(\perf) \bigl( \pmid{\perf}{\fulleffort} - \pmid{\perf}{\fullshirk} \bigr) \\
  &\leq t_{\max} \sum_{\perf \in \Perfs} \bigl( \pmid{\perf}{\fulleffort} - \pmid{\perf}{\fullshirk} \bigr)^+ \\
  &\leq t_{\max}.
\end{align*}
By the IC constraint for shirking on task $\task$,
\begin{equation*}
  \ck{\task}
  \leq \Ex{\fulleffort}{t(\perf)} - \Ex{\fulleffort \setminus \{\task\}}{t(\perf)}
  \leq t_{\max} \sum_{\perf \in \Perfs} \bigl( \pmid{\perf}{\fulleffort} - \pmid{\perf}{\fulleffort \setminus \{\task\}} \bigr)^+
  = t_{\max} (\pk{\task} - \qk{\task}) ,
\end{equation*}
where the equality holds since, by independence, the other tasks have the same distribution under both strategies, so the difference is positive exactly when $\task$ succeeds, and then it is $\pk{\task} - \qk{\task}$ times their probability. Finally, by Lemma~\ref{lem:min-variance},
\begin{equation*}
  \sigma^2 \leq \Varx{\fulleffort}{t(\perf)} \leq \frac{t_{\max}^2}{4} ,
\end{equation*}
where the second inequality is Popoviciu's inequality~\cite{popoviciu1935equations} for a random variable with values between $0$ and $t_{\max}$. Taking square roots, $t_{\max} \geq 2 \sigma$. Hence every contract that implements full effort has budget at least the maximum of the three terms, and so does an optimal one.
\end{proof}

\begin{proof}[Proof of Theorem~\ref{thm:min-budget-approx}]
Let
\begin{equation*}
  L = \max \Bigl\{ \cost{\fulleffort}, \max_{k \in \Tasks} \frac{\ck{k}}{\pk{k} - \qk{k}}, 2 \sigma \Bigr\} ,
\end{equation*}
so that $L \le \OPTbun{\MinBudget}$ by Lemma~\ref{lem:min-budget-lower-bound}.

\emph{Clip and shift.} For $a < b$, let
\begin{equation*}
  \tilde{t}(\perf) = \min \bigl\{ b - a, \max \{ 0, t^{\Sep}(\perf) - a \} \bigr\} .
\end{equation*}
That is, we \emph{clip} $t^{\Sep}$ to the window $[a, b]$ and \emph{shift} it down by $a$, so that its payments lie in $[0, b - a]$ (Figure~\ref{fig:clip-shift}). The contract $\tilde{t}$ has budget $b - a$, but it may not implement full effort any more.

\definecolor{figbar}{HTML}{4A8CAB}
\definecolor{figwindow}{HTML}{F2D4D0}
\definecolor{figline}{HTML}{9B1B1E}
\definecolor{figaxis}{HTML}{000000}
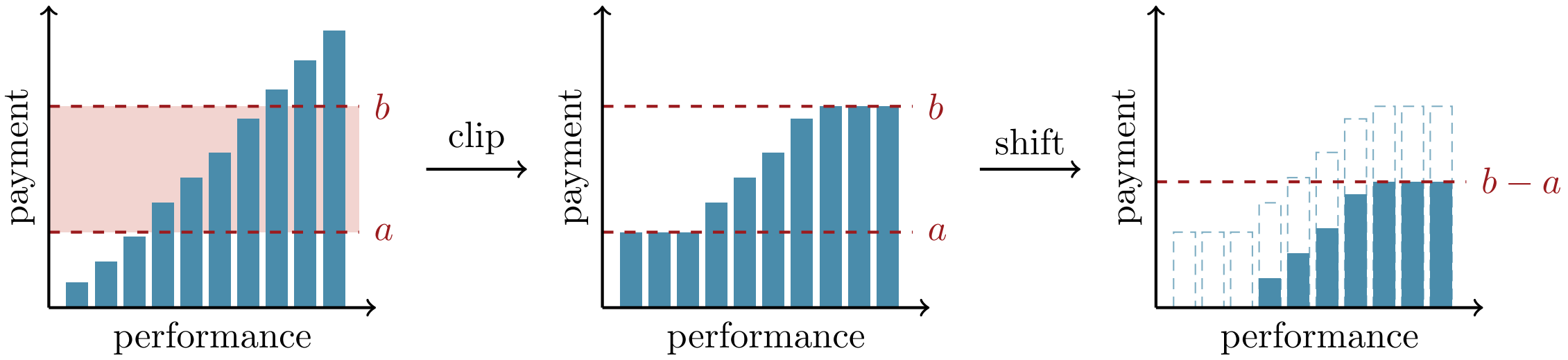
\begin{figure}[t]
\centering
\begin{tikzpicture}[x=0.8cm, y=0.8cm, font=\small,
    axis/.style={->, figaxis, thick},
    level/.style={dashed, figline, thick},
    lab/.style={figline},
    move/.style={->, figaxis, thick}]
  \def\heights{0.30,0.55,0.85,1.25,1.55,1.85,2.25,2.60,2.95,3.30}
  \def\a{0.9}
  \def\b{2.4}
  \begin{scope}
    \fill[figwindow] (0, \a) rectangle (3.7, \b);
    \foreach \h [count=\i] in \heights {
      \fill[figbar] ({0.34*\i - 0.13}, 0) rectangle ({0.34*\i + 0.13}, \h);
    }
    \draw[level] (0, \a) -- (3.7, \a) node[lab, right] {$a$};
    \draw[level] (0, \b) -- (3.7, \b) node[lab, right] {$b$};
    \draw[axis] (0, 0) -- (3.9, 0);
    \draw[axis] (0, 0) -- (0, 3.6);
    \node[below] at (1.95, 0) {performance};
    \node[rotate=90, above] at (0, 1.8) {payment};
  \end{scope}
  \draw[move] (4.5, 1.65) -- node[above] {clip} (5.7, 1.65);
  \begin{scope}[shift={(6.6,0)}]
    \foreach \h [count=\i] in \heights {
      \pgfmathsetmacro{\c}{min(max(\h, \a), \b)}
      \fill[figbar] ({0.34*\i - 0.13}, 0) rectangle ({0.34*\i + 0.13}, \c);
    }
    \draw[level] (0, \a) -- (3.7, \a) node[lab, right] {$a$};
    \draw[level] (0, \b) -- (3.7, \b) node[lab, right] {$b$};
    \draw[axis] (0, 0) -- (3.9, 0);
    \draw[axis] (0, 0) -- (0, 3.6);
    \node[below] at (1.95, 0) {performance};
    \node[rotate=90, above] at (0, 1.8) {payment};
  \end{scope}
  \draw[move] (11.1, 1.65) -- node[above] {shift} (12.3, 1.65);
  \begin{scope}[shift={(13.2,0)}]
    \foreach \h [count=\i] in \heights {
      \pgfmathsetmacro{\c}{min(max(\h, \a), \b)}
      \draw[figbar!70, densely dashed] ({0.34*\i - 0.13}, 0) rectangle ({0.34*\i + 0.13}, \c);
      \fill[figbar] ({0.34*\i - 0.13}, 0) rectangle ({0.34*\i + 0.13}, \c - \a);
    }
    \draw[level] (0, \b - \a) -- (3.7, \b - \a) node[lab, right] {$b - a$};
    \draw[axis] (0, 0) -- (3.9, 0);
    \draw[axis] (0, 0) -- (0, 3.6);
    \node[below] at (1.95, 0) {performance};
    \node[rotate=90, above] at (0, 1.8) {payment};
  \end{scope}
\end{tikzpicture}
\caption{Clipping and shifting a contract, drawn for simplicity over a totally ordered performance space. Clipping to the window $[a, b]$ raises the payments below $a$ to $a$ and lowers those above $b$ to $b$. Shifting down by $a$ then leaves payments in $[0, b - a]$, so the budget is $b - a$.}
\label{fig:clip-shift}
\end{figure}

The following claim bounds how much of the incentive $\tilde{t}$ loses against every other strategy.

\begin{claim}
\label{claim:incentive-loss}
Every strategy $\strat \subsetneq \fulleffort$ satisfies
\begin{equation*}
  \Ex{\fulleffort}{\tilde{t}(\perf)} - \Ex{\strat}{\tilde{t}(\perf)}
  \ge \bigl( \cost{\fulleffort} - \cost{\strat} \bigr) \Bigl( 1 - P_{\fulleffort}\bigl( t^{\Sep}(\perf) > b - L \bigr) - P_{\strat}\bigl( t^{\Sep}(\perf) < a + L \bigr) \Bigr) .
\end{equation*}
\end{claim}

\begin{proof}
Fix a strategy $\strat \subsetneq \fulleffort$. Draw $\perf \sim \pmid{\cdot}{\fulleffort}$, and let $\perf'$ be obtained from $\perf$ by erasing each success on a task $k \in \overline{\strat}$ independently with probability $1 - \qk{k}/\pk{k}$. The outcome of each task in $\perf'$ depends only on its outcome in $\perf$ and on its own erasure, so the tasks remain independent in $\perf'$. A task $k \in \overline{\strat}$ succeeds in $\perf'$ with probability $\pk{k} \cdot \qk{k}/\pk{k} = \qk{k}$, and every task in $\strat$ with probability $\pk{k}$, so $\perf' \sim \pmid{\cdot}{\strat}$. Writing $\mathcal{C}_{\fulleffort, \strat}$ for the joint distribution of $(\perf, \perf')$, it holds that $\Exc{\strat}{t(\perf) - t(\perf')} = \Ex{\fulleffort}{t(\perf)} - \Ex{\strat}{t(\perf)}$ for every contract $t$.

Only successes on tasks outside $\strat$ are erased, so $\perf' \subseteq \perf$, $\perf \setminus \perf' \subseteq \overline{\strat}$, and $t^{\Sep}(\perf) - t^{\Sep}(\perf') = \sum_{k \in \perf \setminus \perf'} \ck{k}/(\pk{k} - \qk{k})$. Let $A$ be the event that $t^{\Sep}(\perf) \le b$ and $t^{\Sep}(\perf') \ge a$. On $A$, both values lie in $[a, b]$, where $\tilde{t}$ equals $t^{\Sep} - a$, so $\tilde{t}(\perf) - \tilde{t}(\perf') = t^{\Sep}(\perf) - t^{\Sep}(\perf')$. Off $A$, $\tilde{t}(\perf) - \tilde{t}(\perf') \ge 0$, since $\tilde{t}$ is non-decreasing. Hence
\begin{equation}
\label{eq:ct-split}
  \Exc{\strat}{\tilde{t}(\perf) - \tilde{t}(\perf')}
  \ge \mathbb{E}_{\mathcal{C}_{\fulleffort, \strat}}\Bigl[ \ind[A] \sum_{k \in \perf \setminus \perf'} \frac{\ck{k}}{\pk{k} - \qk{k}} \Bigr]
  = \sum_{k \in \overline{\strat}} \frac{\ck{k}}{\pk{k} - \qk{k}} \Pc{\strat}{k \in \perf \setminus \perf', A} ,
\end{equation}
where the equality holds by linearity of expectation, since $\perf \setminus \perf' \subseteq \overline{\strat}$.

Fix $k \in \overline{\strat}$. To bound the probability that the success on task $k$ is erased and $A$ holds, we use an event that depends only on the other tasks. Let $A_k$ be the event that $t^{\Sep}(\perf \setminus \{k\}) \le b - L$ and $t^{\Sep}(\perf' \setminus \{k\}) \ge a$, that is, $A$ for the other tasks, with the top of the window lowered by $L$. Then
\begin{equation}
\label{eq:ct-task}
\begin{aligned}
  \Pc{\strat}{k \in \perf \setminus \perf', A}
  &\ge \Pc{\strat}{k \in \perf \setminus \perf', A_k}
  = (\pk{k} - \qk{k}) \, \Pc{\strat}{A_k} \\
  &\ge (\pk{k} - \qk{k}) \Bigl( 1 - P_{\fulleffort}\bigl( t^{\Sep}(\perf) > b - L \bigr) - P_{\strat}\bigl( t^{\Sep}(\perf) < a + L \bigr) \Bigr) .
\end{aligned}
\end{equation}
For the first inequality, the payment for the success of task $k$ is $\ck{k}/(\pk{k} - \qk{k}) \le L$, so if the success on task $k$ is erased, $A_k$ implies $A$. For the equality, $A_k$ depends only on the other tasks, so it is independent of the erasure of task $k$, which happens with probability $\pk{k} - \qk{k}$. Finally, the last inequality holds since if $A_k$ fails, then $t^{\Sep}(\perf) > b - L$ or $t^{\Sep}(\perf') < a + L$ (again, since removing task $k$ changes the payment by at most $L$), and $\perf' \sim \pmid{\cdot}{\strat}$.

Plugging Eq.~\eqref{eq:ct-task} into Eq.~\eqref{eq:ct-split}, and since $\sum_{k \in \overline{\strat}} \ck{k} = \cost{\fulleffort} - \cost{\strat}$, proves the claim.
\end{proof}

\emph{Rescaling.} Suppose that for some $a < b$ and $\delta < 1$, every strategy $\strat \subsetneq \fulleffort$ satisfies
\begin{equation*}
  P_{\fulleffort}\bigl( t^{\Sep}(\perf) > b - L \bigr) + P_{\strat}\bigl( t^{\Sep}(\perf) < a + L \bigr) \le \delta .
\end{equation*}
Then the \emph{rescaled} contract $\hat{t} = \tilde{t}/(1 - \delta)$ (Figure~\ref{fig:rescale}) implements full effort, since every $\strat \subsetneq \fulleffort$ satisfies
\begin{equation*}
\begin{aligned}
  &\frac{1}{1 - \delta} \Bigl( \Ex{\fulleffort}{\tilde{t}(\perf)} - \Ex{\strat}{\tilde{t}(\perf)} \Bigr) \\
  &\ge \frac{1}{1 - \delta} \bigl( \cost{\fulleffort} - \cost{\strat} \bigr) \Bigl( 1 - P_{\fulleffort}\bigl( t^{\Sep}(\perf) > b - L \bigr) - P_{\strat}\bigl( t^{\Sep}(\perf) < a + L \bigr) \Bigr) \\
  &\ge \frac{1}{1 - \delta} \bigl( \cost{\fulleffort} - \cost{\strat} \bigr) (1 - \delta)
  = \cost{\fulleffort} - \cost{\strat} ,
\end{aligned}
\end{equation*}
and $\hat{t}$ has budget $(b - a)/(1 - \delta)$.

\definecolor{figbar}{HTML}{4A8CAB}
\definecolor{figline}{HTML}{9B1B1E}
\definecolor{figaxis}{HTML}{000000}
\begin{figure}[t]
\centering
\begin{tikzpicture}[x=0.8cm, y=0.8cm, font=\small,
    axis/.style={->, figaxis, thick},
    level/.style={dashed, figline, thick},
    lab/.style={figline},
    move/.style={->, figaxis, thick}]
  \def\heights{0.20,0.40,0.60,0.85,1.05,1.30,1.50,1.70,1.95,2.20}
  \def\lam{1.4}
  \begin{scope}
    \foreach \h [count=\i] in \heights {
      \fill[figbar] ({0.34*\i - 0.13}, 0) rectangle ({0.34*\i + 0.13}, \h);
    }
    \draw[level] (0, 2.2) -- (3.7, 2.2) node[lab, right] {$B$};
    \draw[axis] (0, 0) -- (3.9, 0);
    \draw[axis] (0, 0) -- (0, 3.5);
    \node[below] at (1.95, 0) {performance};
    \node[rotate=90, above] at (0, 1.75) {payment};
  \end{scope}
  \draw[move] (4.6, 1.6) -- node[above] {$\times \lambda$} (5.9, 1.6);
  \begin{scope}[shift={(6.8,0)}]
    \foreach \h [count=\i] in \heights {
      \fill[figbar] ({0.34*\i - 0.13}, 0) rectangle ({0.34*\i + 0.13}, {\lam * \h});
    }
    \draw[level] (0, {\lam * 2.2}) -- (3.7, {\lam * 2.2}) node[lab, right] {$\lambda B$};
    \draw[axis] (0, 0) -- (3.9, 0);
    \draw[axis] (0, 0) -- (0, 3.5);
    \node[below] at (1.95, 0) {performance};
    \node[rotate=90, above] at (0, 1.75) {payment};
  \end{scope}
\end{tikzpicture}
\caption{Rescaling a contract by $\lambda \ge 1$, drawn for simplicity over an ordered performance space.}
\label{fig:rescale}
\end{figure}
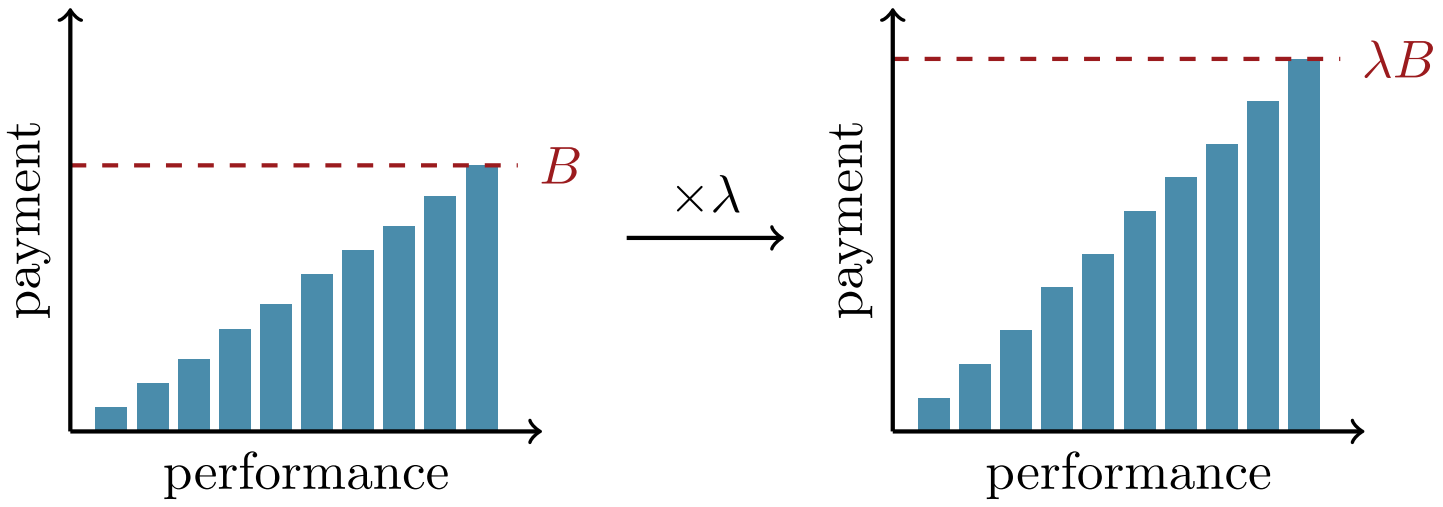

Therefore, to approximate $\OPTbun{\MinBudget}$ within a constant factor using $t^{\Sep}$, it suffices to find a window $[a, b]$ of length at most a constant times $L$ such that the two tail probabilities $\pmid{t^{\Sep}(\perf) > b - L}{\fulleffort}$ and $\pmid{t^{\Sep}(\perf) < a + L}{\strat}$ sum to at most a constant $\delta < 1$ for every $\strat \subsetneq \fulleffort$. Since $L \le \OPTbun{\MinBudget}$, the contract $\hat{t}$ then approximates $\OPTbun{\MinBudget}$ within a factor $(b - a)/\bigl( (1 - \delta) L \bigr)$, which is $10$ for the window below.

\emph{The window.} Let $\mu$ be the mean of $t^{\Sep}(\perf)$ under full effort,
\begin{equation*}
  \mu = \Ex{\fulleffort}{t^{\Sep}(\perf)} = \sum_{k \in \Tasks} \pk{k} \frac{\ck{k}}{\pk{k} - \qk{k}} .
\end{equation*}
Let $[a, b] = [\mu - \frac{11}{2} L, \mu + \frac{5}{2} L]$ and $\delta = \frac{1}{5}$, so $\hat{t} = \frac{5}{4} \tilde{t}$, that is,
\begin{equation}
  \label{eq:clipped-contract}
  \begin{aligned}
  \hat{t}(\perf)
  = \frac{5}{4} \min \Bigl\{ 8L, \max \Bigl\{ 0, t^{\Sep}(\perf) - \mu + \frac{11}{2} L \Bigr\} \Bigr\} ,
  \end{aligned}
\end{equation}
whose budget is $\frac{5}{4} \cdot 8L = 10\cdot L \le 10 \cdot \OPTbun{\MinBudget}$. It remains to show that $\pmid{t^{\Sep}(\perf) > \mu + \frac{3}{2} L}{\fulleffort}$ and $\pmid{t^{\Sep}(\perf) < \mu - \frac{9}{2} L}{\strat}$ sum to at most $\frac{1}{5}$ for every $\strat \subsetneq \fulleffort$.

Under $\fulleffort$, $t^{\Sep}(\perf)$ has mean $\mu$ and variance $\sigma^2 \le L^2/4$. Under every strategy $\strat \in \Strats$, by linearity of expectation,
\begin{equation}
\label{eq:sep-binding}
\begin{aligned}
  \Ex{\strat}{t^{\Sep}(\perf)}
  &= \sum_{k \in \strat} \pk{k} \frac{\ck{k}}{\pk{k} - \qk{k}} + \sum_{k \in \overline{\strat}} \qk{k} \frac{\ck{k}}{\pk{k} - \qk{k}} \\
  &= \mu - \sum_{k \in \overline{\strat}} (\pk{k} - \qk{k}) \frac{\ck{k}}{\pk{k} - \qk{k}}
  = \mu - \bigl( \cost{\fulleffort} - \cost{\strat} \bigr)
  \ge \mu - L .
\end{aligned}
\end{equation}
By independence, the variance of $t^{\Sep}(\perf)$ is the sum of the variances of the payments for the single tasks, so
\begin{align*}
  \Varx{\strat}{t^{\Sep}(\perf)}
  &= \sum_{\task \in \strat} \Bigl( \frac{\ck{\task}}{\pk{\task} - \qk{\task}} \Bigr)^2 \pk{\task} (1 - \pk{\task}) + \sum_{\task \in \overline{\strat}} \Bigl( \frac{\ck{\task}}{\pk{\task} - \qk{\task}} \Bigr)^2 \qk{\task} (1 - \qk{\task}) \\
  &\le \sum_{\task \in \Tasks} \Bigl( \frac{\ck{\task}}{\pk{\task} - \qk{\task}} \Bigr)^2 \pk{\task} (1 - \pk{\task}) + \sum_{\task \in \overline{\strat}} \Bigl( \frac{\ck{\task}}{\pk{\task} - \qk{\task}} \Bigr)^2 (\pk{\task} - \qk{\task}) \\
  &= \sigma^2 + \sum_{\task \in \overline{\strat}} \frac{\ck{\task}}{\pk{\task} - \qk{\task}} \, \ck{\task}
  \le \sigma^2 + L \cost{\fulleffort}
  \le \frac{5}{4} L^2 ,
\end{align*}
where the first inequality holds since $\qk{\task} (1 - \qk{\task}) - \pk{\task} (1 - \pk{\task}) = (\pk{\task} - \qk{\task})(\pk{\task} + \qk{\task} - 1) \le \pk{\task} - \qk{\task}$, and the last two since $\ck{\task}/(\pk{\task} - \qk{\task}) \le L$, $\cost{\fulleffort} \le L$ and $\sigma \le L/2$.
By Cantelli's inequality~\cite{cantelli1929sui},
\begin{align*}
  P_{\fulleffort}\Bigl( t^{\Sep}(\perf) > \mu + \frac{3}{2} L \Bigr)
  &\le \frac{L^2/4}{L^2/4 + 9L^2/4} = \frac{1}{10} , \\
  P_{\strat}\Bigl( t^{\Sep}(\perf) < \mu - \frac{9}{2} L \Bigr)
  &\le \frac{5L^2/4}{5L^2/4 + 49L^2/4} < \frac{1}{10} .
\end{align*}
Hence the two probabilities sum to at most $\frac{1}{5}$, so $\hat{t}$ implements full effort with budget $10\cdot L \le 10 \cdot \OPTbun{\MinBudget}$.

\emph{Running time.} Computing $\mu$, $\sigma$ and $L$ takes one pass over the tasks, and so does evaluating $t^{\Sep}(\perf) = \sum_{\task \in \perf} \ck{\task}/(\pk{\task} - \qk{\task})$, and hence $\hat{t}(\perf)$, for a given performance $\perf$.
\end{proof}

\subsection{Price of Separation}
\label{subsec:min-budget-posep}

We show that the price of separation of Min-Budget is $\nTasks$, and it follows that the price of separation of Budgeted Min-Pay is infinite.

\begin{theorem}
\label{thm:min-budget-posep}
Under independence, the price of separation of Min-Budget, as defined in Definition~\ref{def:posep}, is $\nTasks$.
\end{theorem} 

\begin{proof}
\emph{Upper bound.}
By Lemma~\ref{lem:min-budget-lower-bound}, for every task $\task \in \Tasks$ it holds that $\ck{\task}/(\pk{\task}-\qk{\task}) \leq \OPTbun{\MinBudget}$. Hence, by Lemma~\ref{lem:separable-single},
\begin{equation*}
  \OPTsep{\MinBudget} = \sum_{\task \in \Tasks} \frac{\ck{\task}}{\pk{\task}-\qk{\task}} \leq \nTasks \cdot \OPTbun{\MinBudget}.
\end{equation*}

\emph{Lower bound.} Fix $\varepsilon \in (0, 1)$ and take $\nTasks$ identical tasks with cost $c$, $\pid = \varepsilon / \nTasks$ and $\qid = 0$. By Lemma~\ref{lem:separable-single}, $\OPTsep{\MinBudget} = \nTasks c / \pid$. Let $t$ be a contract that pays $B = c / \bigl( \pid (1 - \pid)^{\nTasks - 1} \bigr)$ on every performance $\perf \neq \fullfailure$ and nothing on $\fullfailure$. Since $\qid = 0$, a shirked task never succeeds, so for every $\strat \subsetneq \fulleffort$ it holds that
\begin{align*}
  \Ex{\fulleffort}{t(\perf)} - \Ex{\strat}{t(\perf)}
  &= B \bigl( 1 - \pmid{\fullfailure}{\fulleffort} \bigr) - B \bigl( 1 - \pmid{\fullfailure}{\strat} \bigr)
  = B \bigl( (1 - \pid)^{\lvert \strat \rvert} - (1 - \pid)^{\nTasks} \bigr) \\
  &= B \sum_{j = \lvert \strat \rvert}^{\nTasks - 1} \pid (1 - \pid)^{j}
  \geq B (\nTasks - \lvert \strat \rvert) \pid (1 - \pid)^{\nTasks - 1}
  = \cost{\fulleffort} - \cost{\strat} ,
\end{align*}
Hence $t$ implements $\fulleffort$, $\OPTbun{\MinBudget} \leq B$, and
\begin{equation*}
  \frac{\OPTsep{\MinBudget}}{\OPTbun{\MinBudget}}
  \geq \frac{\nTasks c / \pid}{B}
  = \nTasks (1 - \pid)^{\nTasks - 1}
  \geq \nTasks \bigl( 1 - (\nTasks - 1) \pid \bigr)
  \geq (1 - \varepsilon) \nTasks ,
\end{equation*}
where the second inequality is Bernoulli's inequality. As $\varepsilon$ is arbitrary, the supremum in Definition~\ref{def:posep} is $\nTasks$.
\end{proof}

\begin{corollary}
\label{cor:budgeted-posep}
The price of separation of Budgeted Min-Pay is infinite, already for two identical independent tasks.
\end{corollary}

\begin{proof}
By the lower bound of Theorem~\ref{thm:min-budget-posep} with $\nTasks = 2$, there is an instance with two identical independent tasks in which $\OPTbun{\MinBudget} < \OPTsep{\MinBudget}$. Take the budget $B = \OPTbun{\MinBudget}$. Then some contract with budget $B$ implements $\fulleffort$, so $\OPTbun{\BudgetedMinPay}(B) < \infty$, while no separable contract with budget $B$ does, so $\OPTsep{\BudgetedMinPay}(B) = \infty$.
\end{proof}

The infinite price of separation captures a feasibility advantage, since bundling can implement full effort under budgets for which no separable contract can. If we restrict attention to budgets $B \geq \OPTsep{\MinBudget}$, under which some separable contract implements full effort, then under independence the price of separation is $\nTasks$, as for Min-Pay (Theorem~\ref{thm:min-pay-posep}).

\begin{proposition}[Convergence to first best under bounded parameters]
\label{prop:min-budget-first-best}
For every sequence of sets of independent tasks with bounded parameters, that is, for which there are constants $0 < \ck{\min} \leq \ck{\max}$, $\pk{\min} > 0$ and $\rho_{\max} < 1$ such that $\ck{\min} \leq \ck{\task} \leq \ck{\max}$, $\pk{\task} \geq \pk{\min}$ and $\qk{\task} / \pk{\task} \leq \rho_{\max}$ for every task $\task$ of every set, the minimum budget converges to the first-best cost:
\begin{equation*}
  1 \leq \frac{\OPTbun{\MinBudget}}{\cost{\fulleffort}} \xrightarrow{\ \nTasks \to \infty\ } 1 .
\end{equation*}
\end{proposition}

The proof is in Appendix~\ref{app:first-best-min-budget}.

\subsection{Beyond Independence}
\label{subsec:min-budget-dependence}

For identical tasks, we show that MMLRP alone, without independence, preserves the simple structure of optimal contracts, which suggests that efficient algorithms may extend beyond independence as well. The price of separation also remains $\nTasks$, in contrast with Min-Pay, whose price of separation becomes unbounded beyond independence even under MMLRP (Theorem~\ref{thm:correlated-posep-unbounded}). For Budgeted Min-Pay, it remains infinite.

\begin{lemma}
\label{lem:count-mlrp-dependent}
Let the tasks be identical and satisfy MMLRP, and let $\ell < \nTasks$. Then for every $m < m'$ it holds that
\begin{equation*}
  \pmid{N = m'}{\nTasks} \pmid{N = m}{\ell} \geq \pmid{N = m}{\nTasks} \pmid{N = m'}{\ell} .
\end{equation*}
\end{lemma}

\begin{proof}
Fix a strategy $\strat$ with $\lvert \strat \rvert = \ell$. Since effort on all tasks, $\fulleffort$ is equivalent under any permutation, by Eq.~\eqref{eq:equivariant} every performance $\perf$ with $\lvert \perf \rvert = m$ satisfies
\begin{equation*}
  \pmid{\perf}{\fulleffort} = \frac{\pmid{N = m}{\nTasks}}{\binom{\nTasks}{m}} .
\end{equation*}
By MMLRP, every pair $\perf \subseteq \perf'$ with $\lvert \perf \rvert = m$ and $\lvert \perf' \rvert = m'$ satisfies
\begin{equation*}
  \pmid{\perf'}{\fulleffort} \pmid{\perf}{\strat} \geq \pmid{\perf}{\fulleffort} \pmid{\perf'}{\strat} .
\end{equation*}
Every $\perf$ of size $m$ is contained in $\binom{\nTasks - m}{m' - m}$ sets of size $m'$, and every $\perf'$ of size $m'$ contains $\binom{m'}{m}$ sets of size $m$. Moreover, $\sum_{\lvert \perf \rvert = m} \pmid{\perf}{\strat} = \pmid{N = m}{\ell}$. Hence, summing over all such pairs,
\begin{align*}
  \binom{\nTasks - m}{m' - m} \biggl( \frac{\pmid{N = m'}{\nTasks}}{\binom{\nTasks}{m'}} \biggr) \pmid{N = m}{\ell}
  &= \sum_{\lvert \perf \rvert = m} \pmid{\perf}{\strat} \sum_{\perf': \perf \subseteq \perf', \lvert \perf' \rvert = m'} \pmid{\perf'}{\fulleffort} \\
  &= \sum_{\perf \subseteq \perf'} \pmid{\perf'}{\fulleffort} \pmid{\perf}{\strat} \\
  &\geq \sum_{\perf \subseteq \perf'} \pmid{\perf}{\fulleffort} \pmid{\perf'}{\strat} \\
  &= \sum_{\lvert \perf' \rvert = m'} \pmid{\perf'}{\strat} \sum_{\perf \subseteq \perf' : \lvert \perf \rvert = m} \pmid{\perf}{\fulleffort} \\
  &= \binom{m'}{m} \biggl( \frac{\pmid{N = m}{\nTasks}}{\binom{\nTasks}{m}} \biggr) \pmid{N = m'}{\ell} .
\end{align*}
The lemma follows since the two coefficients are equal:
\begin{equation*}
  \frac{\binom{\nTasks - m}{m' - m}}{\binom{\nTasks}{m'}}
  = \frac{(\nTasks - m)!}{(m' - m)! (\nTasks - m')!} \cdot \frac{m'! (\nTasks - m')!}{\nTasks!}
  = \frac{m'!}{m! (m' - m)!} \cdot \frac{m! (\nTasks - m)!}{\nTasks!}
  = \frac{\binom{m'}{m}}{\binom{\nTasks}{m}} .
\end{equation*}
\end{proof}

\begin{proposition}
\label{prop:count-threshold-dependent}
Let identical tasks satisfy MMLRP (Definition~\ref{def:mmlrp}). For every budget $B \geq \OPTbun{\MinBudget}$, some optimal contract for $\OPTbun{\BudgetedMinPay}(B)$ is a threshold contract with budget $B$. In particular, at $B = \OPTbun{\MinBudget}$ this is an optimal Min-Budget contract.
\end{proposition}

\begin{proof}
The proof of Proposition~\ref{prop:count-threshold} uses independence in one place only, the inequality of Lemma~\ref{lem:count-mlrp} for $\ell' = \nTasks$,
\begin{equation*}
  \pmid{N = m'}{\nTasks} \pmid{N = m}{\ell} \geq \pmid{N = m}{\nTasks} \pmid{N = m'}{\ell} \qquad \forall \ell < \nTasks, \ m < m' ,
\end{equation*}
which compares each deviation only with full effort. Under MMLRP this is exactly Lemma~\ref{lem:count-mlrp-dependent}, and the proof of Claim~\ref{claim:symmetrization} uses only that the tasks are identical, not that they are independent, so it applies here as well.
\end{proof}

\begin{remark}
\label{rem:count-mlrp-deviations}
Under independence, the number of successes satisfies MLRP between any two strategies (Lemma~\ref{lem:count-mlrp}), whereas under MMLRP we only show it against full effort (Lemma~\ref{lem:count-mlrp-dependent}). This suffices for implementing full effort: the proofs of Propositions~\ref{prop:count-threshold-dependent} and~\ref{thm:min-budget-posep-dependent} compare each deviation only with full effort.
\end{remark}

\begin{proposition}
\label{thm:min-budget-posep-dependent}
For identical tasks that satisfy MMLRP (Definition~\ref{def:mmlrp}), the price of separation of Min-Budget, as defined in Definition~\ref{def:posep}, is $\nTasks$.
\end{proposition}

\begin{proof}
\emph{Upper bound.}
By Lemma~\ref{lem:separable-single}, $\OPTsep{\MinBudget} = \nTasks c / (\pid - \qid)$, so it suffices to show that $\OPTbun{\MinBudget} \geq c / (\pid - \qid)$. Let $t$ be a contract with budget $B = \OPTbun{\MinBudget}$ that implements full effort. By the IC constraint for full shirking it holds that
\begin{equation*}
  \nTasks c
  \leq \sum_{\perf \in \Perfs} t(\perf) \bigl( \pmid{\perf}{\fulleffort} - \pmid{\perf}{\fullshirk} \bigr)
  \leq B \sum_{\perf \in \Perfs} \bigl( \pmid{\perf}{\fulleffort} - \pmid{\perf}{\fullshirk} \bigr)^+
  = B \sum_{m = 0}^{\nTasks} \bigl( \pmid{N = m}{\nTasks} - \pmid{N = m}{0} \bigr)^+ ,
\end{equation*}
where the equality holds since every permutation fixes $\fulleffort$ and $\fullshirk$, so by Eq.~\eqref{eq:equivariant} both distributions are uniform on the performances with $m$ successes.

By Lemma~\ref{lem:count-mlrp-dependent}, the number of successes under full effort dominates that under full shirking in the likelihood ratio order, and hence also in first-order stochastic dominance. By the former, the last sum equals $\pmid{N \geq m_0}{\nTasks} - \pmid{N \geq m_0}{0}$ for some $m_0$, and by the latter every such difference is non-negative, so
\begin{align*}
  \pmid{N \geq m_0}{\nTasks} - \pmid{N \geq m_0}{0}
  &\leq \sum_{m = 1}^{\nTasks} \bigl( \pmid{N \geq m}{\nTasks} - \pmid{N \geq m}{0} \bigr) \\
  &= \Ex{\fulleffort}{\lvert \perf \rvert} - \Ex{\fullshirk}{\lvert \perf \rvert}
  = \nTasks (\pid - \qid) ,
\end{align*}
by the tail-sum formula, linearity of expectation and Eq.~\eqref{eq:marginal}. Hence $\OPTbun{\MinBudget} \geq c / (\pid - \qid)$.

\emph{Lower bound.}
Independent identical tasks satisfy MMLRP (Observation~\ref{obs:independent-mmlrp}), so by the lower bound of Theorem~\ref{thm:min-budget-posep} the ratio comes arbitrarily close to $\nTasks$.
\end{proof}

The price of separation of Budgeted Min-Pay remains infinite, since independent identical tasks satisfy MMLRP (Observation~\ref{obs:independent-mmlrp}), so the instance of Corollary~\ref{cor:budgeted-posep} lies in this class.

\begin{proposition}[Unbounded price of separation without MMLRP]
\label{prop:min-budget-posep-no-mmlrp}
When the distributions do not satisfy MMLRP, the price of separation of Min-Budget is unbounded, even for two identical tasks.
\end{proposition}

\begin{proof}
Let $0 < \varepsilon < 1/2$, let both tasks have cost $c$, and let $P$ be given by
\begin{equation*}
  \begin{array}{c|cccc}
    & \emptyset & \{1\} & \{2\} & \{1, 2\} \\
    \hline
    \pmid{\cdot}{\{1, 2\}} & 1/2 & 0 & 0 & 1/2 \\
    \pmid{\cdot}{\{1\}} & \varepsilon & 1/2 & 1/2 - \varepsilon & 0 \\
    \pmid{\cdot}{\{2\}} & \varepsilon & 1/2 - \varepsilon & 1/2 & 0 \\
    \pmid{\cdot}{\emptyset} & 2\varepsilon & 1/2 - \varepsilon & 1/2 - \varepsilon & 0
  \end{array}
\end{equation*}
where the rows are strategies and the columns are performances. The tasks are identical and each task succeeds with probability $p = 1/2$ when worked and $q = 1/2 - \varepsilon$ when shirked, so $P$ satisfies Eq.~\eqref{eq:marginal}, and $\pmid{\{1, 2\}}{\strat} = 0 < \pmid{\{1, 2\}}{\{1, 2\}}$ for every $\strat \subsetneq \{1, 2\}$, so Eq.~\eqref{eq:max-lr} holds as well. Hence
\begin{equation*}
  \OPTbun{\MinBudget} \leq \frac{\OPTbun{\MinPay}}{\pmid{\{1,2\}}{\{1,2\}}} = \frac{\cost{\{1, 2\}}}{\pmid{\{1, 2\}}{\{1, 2\}}}
  = 4c ,
  \qquad
  \OPTsep{\MinBudget}
  = \frac{2c}{p - q}
  = \frac{2c}{\varepsilon} ,
\end{equation*}
where the inequality holds since the minimum budget is at most the one needed for the optimal Min-Pay contract, and the equality for $\OPTsep{\MinBudget}$ holds by Lemma~\ref{lem:separable-single}. The ratio is at least $1/(2\varepsilon)$, which is unbounded as $\varepsilon \to 0$.
\end{proof}

By Proposition~\ref{thm:min-budget-posep-dependent}, this instance violates MMLRP, and it does so at the strategies $\emptyset \subseteq \{1, 2\}$ and the performances $\emptyset \subseteq \{1\}$, where the likelihood ratio drops from $(1/2)/(2\varepsilon)$ to $0$.

\section{Multivariate MLRP}
\label{app:structural}

In this section we formally define MMLRP, the multivariate monotone likelihood ratio property.
Section~\ref{app:mmlrp-structure} motivates the definition, shows that independent tasks satisfy it, and proves the structure of optimal contracts it implies. Section~\ref{app:mmlrp-literature} covers the relations of MMLRP to existing notions from the literature on stochastic orders. 

\subsection{MMLRP and the Structure of Optimal Contracts}
\label{app:mmlrp-structure}
We start with a short overview of basic notions of order theory and recall MLRP. We then show that MLRP does not hold in our setting, even for independent tasks, whereas MMLRP, its extension to partially ordered sets, does. Finally, we show how MMLRP implies a simple form of optimal contracts. When the principal implements effort on all tasks, there exists an optimal contract that pays as much as possible on an upward closed set of performances, nothing on a downward closed set, and intermediate amounts only on an antichain between them. Both the all-or-nothing contract for Min-Pay (Lemma~\ref{lem:aon-optimality}) and the threshold contracts for identical tasks (Proposition~\ref{prop:count-threshold-dependent}) are special cases of this form.

\paragraph{Partially ordered sets preliminaries.} We first recall some basic concepts on partially ordered sets. A \emph{partially ordered set}, or shortly a \emph{poset}, is a set $X$ with a binary relation $\preceq$ that is reflexive ($x \preceq x$), antisymmetric ($x \preceq y$ and $y \preceq x$ imply $x = y$) and transitive ($x \preceq y$ and $y \preceq z$ imply $x \preceq z$). Two elements $x, y \in X$ are \emph{comparable} if $x \preceq y$ or $y \preceq x$, and $X$ is \emph{totally ordered} if every two of its elements are comparable. A \emph{chain} is a subset of $X$ in which every two elements are comparable, and an \emph{antichain} is a subset in which no two distinct elements are. A subset $U \subseteq X$ is \emph{upward closed} if $x \in U$ and $x \preceq y$ imply $y \in U$, and a subset $D \subseteq X$ is \emph{downward closed} if $x \in D$ and $y \preceq x$ imply $y \in D$. In our model, $\Strats = \Perfs = 2^{\Tasks}$ are ordered by inclusion, that is, two strategies or two performances are comparable if one contains the other.

\begin{definition}[MLRP, {\cite[Section~2.1]{dutting2024algorithmic}}]
\label{def:mlrp}
Consider an agent with actions $i \in [n]$ of costs $c_i$ and outcomes $j \in [m]$ ordered by their rewards, where action $i$ induces the distribution $\pmid{\cdot}{i}$ over outcomes. The distributions satisfy the \emph{monotone likelihood ratio property} (MLRP) if for every two actions $i, i'$ with $c_i < c_{i'}$, the likelihood ratio $\pmid{j}{i'}/\pmid{j}{i}$ is non-decreasing in $j$.
\end{definition}
In our setting, strategies play the role of actions and performances the role of outcomes. MLRP then requires every two strategies to be comparable, and this is exactly what makes it fail, as Example~\ref{ex:mlrp-fails} shows.

\begin{example}
\label{ex:mlrp-fails}
Consider the case of two independent tasks with $\pk{1} = 1/2$, $\qk{1} = 1/4$, $\ck{1} = 1$ and $\pk{2} = 3/4$, $\qk{2} = 1/2$, $\ck{2} = 2$, and the two strategies of exerting effort only on task~1, $\{1\}$, and only on task~2, $\{2\}$. Since the tasks are independent, the probabilities of all performances under these strategies are:
\begin{equation*}
\begin{array}{c|cccc|c}
  & \emptyset & \{1\} & \{2\} & \{1,2\} & \cost{\strat} \\\hline
  \pmid{\cdot}{\{1\}} & 1/4 & 1/4 & 1/4 & 1/4 & 1 \\
  \pmid{\cdot}{\{2\}} & 3/16 & 1/16 & 9/16 & 3/16 & 2
\end{array}
\end{equation*}
Since $\cost{\{1\}} < \cost{\{2\}}$, for MLRP to hold the likelihood ratio $\pmid{\perf}{\{2\}}/\pmid{\perf}{\{1\}}$ must be non-decreasing in the performance, that is, $\pmid{\perf}{\{2\}}/\pmid{\perf}{\{1\}} \leq \pmid{\perf'}{\{2\}}/\pmid{\perf'}{\{1\}}$ for every $\perf \subseteq \perf'$.
Along the chain $\emptyset \subset \{1\} \subset \{1,2\}$, this ratio equals $3/4$, $1/4$, $3/4$. Hence MLRP fails.
\end{example}

This motivates MMLRP (Definition~\ref{def:mmlrp}), which extends MLRP to partially ordered sets by requiring it to hold only for comparable pairs of strategies and of performances. In Example~\ref{ex:mlrp-fails}, the strategies $\{1\}$ and $\{2\}$ are incomparable, so MMLRP imposes no condition on them.

\begin{definition}[Multivariate Monotone Likelihood Ratio Property]
\label{def:mmlrp}
$P$ satisfies the \emph{Multivariate Monotone Likelihood Ratio Property} (MMLRP) if for every pair of strategies $\strat \subseteq \strat'$ and every pair of performances $\perf \subseteq \perf'$,
  $\pmid{\perf'}{\strat'} \pmid{\perf}{\strat} \geq \pmid{\perf}{\strat'} \pmid{\perf'}{\strat}$.
Under full support, equivalently, the likelihood ratio $\pmid{\perf}{\strat'}/\pmid{\perf}{\strat}$ is non-decreasing in $\perf$.
\end{definition}

We now prove that each class of dependence structures in Section~\ref{sec:model} contains the former.

\begin{observation}
\label{obs:mmlrp-max-lr}
If $P$ satisfies MMLRP, then it satisfies Eq.~\eqref{eq:max-lr}.
\end{observation}

\begin{proof}
Take $\strat' = \fulleffort$ and $\perf' = \fullsuccess$ in MMLRP. Every strategy $\strat$ and every performance $\perf$ satisfy $\strat \subseteq \fulleffort$ and $\perf \subseteq \fullsuccess$, so $\pmid{\fullsuccess}{\fulleffort} \pmid{\perf}{\strat} \geq \pmid{\perf}{\fulleffort} \pmid{\fullsuccess}{\strat}$, which is Eq.~\eqref{eq:max-lr}.
\end{proof}

\begin{observation}
\label{obs:independent-mmlrp}
\label{obs:independent-max-lr}
Independent tasks satisfy MMLRP, and hence Eq.~\eqref{eq:max-lr}.
\end{observation}

\begin{proof}
Since the tasks are independent, the probability of a performance $\perf$ under a strategy $\strat$ is
\begin{equation*}
  \pmid{\perf}{\strat} = \prod_{\task \in \strat \cap \perf} \pk{\task} \prod_{\task \in \strat \cap \overline{\perf}} (1 - \pk{\task}) \prod_{\task \in \overline{\strat} \cap \perf} \qk{\task} \prod_{\task \in \overline{\strat} \cap \overline{\perf}} (1 - \qk{\task}) .
\end{equation*}

Fix $\strat \subseteq \strat'$ and $\perf \subseteq \perf'$. For MMLRP to hold, we need to show that $\pmid{\perf'}{\strat'} \pmid{\perf}{\strat} \geq \pmid{\perf}{\strat'} \pmid{\perf'}{\strat}$. We identify the contribution of each task to each side of this inequality, which is the product of its factors in the two probabilities on that side. We first consider two cases.
\begin{enumerate}[label=(\alph*)]
  \item $\task \in \strat \cup \overline{\strat'}$. The agent exerts the same effort on $\task$ under $\strat$ and $\strat'$, so $\task$ has the same factor in $\pmid{\cdot}{\strat}$ and in $\pmid{\cdot}{\strat'}$. Hence its contribution is identical on both sides.
  \item $\task \in \perf \cup \overline{\perf'}$. Task $\task$ succeeds in both $\perf$ and $\perf'$ or fails in both, so it has the same factor in $\pmid{\perf}{\strat}$ and in $\pmid{\perf'}{\strat}$, and the same holds under $\strat'$. Hence its contribution is identical on both sides.
\end{enumerate}
Since all factors are non-negative, it suffices to show the inequality for the product over the remaining tasks,
\begin{equation*}
  \Tasks \setminus \bigl( \strat \cup \overline{\strat'} \cup \perf \cup \overline{\perf'} \bigr) = (\strat' \setminus \strat) \cap (\perf' \setminus \perf) .
\end{equation*}
The agent exerts effort on each such task under $\strat'$ and shirks on it under $\strat$, and the task succeeds in $\perf'$ and fails in $\perf$. So we need to show that
\begin{equation*}
  \prod_{\task \in (\strat' \setminus \strat) \cap (\perf' \setminus \perf)} \pk{\task} (1 - \qk{\task}) \geq \prod_{\task \in (\strat' \setminus \strat) \cap (\perf' \setminus \perf)} (1 - \pk{\task}) \qk{\task} ,
\end{equation*}
which holds since $\pk{\task} (1 - \qk{\task}) \geq (1 - \pk{\task}) \qk{\task}$ for every task, as $\pk{\task} > \qk{\task}$.

Moreover, $\pmid{\fullsuccess}{\fulleffort} = \prod_{\task \in \Tasks} \pk{\task} > 0$, so Observation~\ref{obs:mmlrp-max-lr} implies Eq.~\eqref{eq:max-lr}.
\end{proof}

We now turn to the structure of optimal contracts under MMLRP.

\begin{proposition}[Multivariate threshold contracts are optimal under MMLRP]
\label{prop:mmlrp-antichain}
Let $P$ satisfy MMLRP (Definition~\ref{def:mmlrp}) and let $B \geq \OPTbun{\MinBudget}$ be finite. There exists an optimal contract $t$ for $\OPTbun{\BudgetedMinPay}(B)$ that is a \emph{multivariate threshold} contract, that is, the performances on which $t$ pays $B$ form an upward closed set, the performances on which it pays $0$ form a downward closed set, and the performances with $0 < t(\perf) < B$ form an antichain. 
\end{proposition}
\begin{proof}
The optimum $\OPTbun{\BudgetedMinPay}(B)$ is the value of the linear program
\begin{equation}
\label{eq:budgeted-min-pay-lp}
\begin{aligned}
  \min_{t} \quad & \sum_{\perf \in \Perfs} \pmid{\perf}{\fulleffort}\, t(\perf) \\
  \text{s.t.} \quad & \sum_{\perf \in \Perfs} \bigl( \pmid{\perf}{\fulleffort} - \pmid{\perf}{\strat} \bigr)\, t(\perf) \geq \cost{\fulleffort} - \cost{\strat} \quad \forall \strat \subsetneq \fulleffort \quad \text{(IC)} \\
  & 0 \leq t(\perf) \leq B \quad \forall \perf \in \Perfs \quad \text{(BC)} ,
\end{aligned}
\end{equation}
which is feasible since $B \geq \OPTbun{\MinBudget}$. We discard the performances that occur under no strategy, since payments on them affect neither the objective nor the IC constraints. Let $\Perfs_0 = \{ \perf : \pmid{\perf}{\fulleffort} = 0 \}$.

\begin{claim}
\label{claim:zero-downward}
$\Perfs_0$ is downward closed.
\end{claim}

\begin{proof}
Let $\perf' \subseteq \perf \in \Perfs_0$, and let $\strat$ be a strategy with $\pmid{\perf}{\strat} > 0$, which exists since we discarded the performances that occur under no strategy. By MMLRP for $\strat \subseteq \fulleffort$ and $\perf' \subseteq \perf$, $\pmid{\perf'}{\fulleffort} \pmid{\perf}{\strat} \leq \pmid{\perf}{\fulleffort} \pmid{\perf'}{\strat} = 0$, so $\pmid{\perf'}{\fulleffort} = 0$ and $\perf' \in \Perfs_0$.
\end{proof}

To break ties between optimal contracts in favor of larger performances, we perturb the objective. For $\delta > 0$, the \emph{perturbed program} has the constraints of LP~\eqref{eq:budgeted-min-pay-lp} and the objective
\begin{equation*}
  \min_{t} \sum_{\perf \in \Perfs} \pmid{\perf}{\fulleffort} \bigl( 1 - \delta \lvert \perf \rvert \bigr)\, t(\perf) .
\end{equation*}

\begin{claim}
\label{claim:perturbed-optimal}
For a small enough $\delta > 0$, every optimal contract of the perturbed program is optimal for LP~\eqref{eq:budgeted-min-pay-lp}.
\end{claim}

\begin{proof}
Since every payment lies in $[0, B]$, the feasible set is a polytope, so it has finitely many vertices, the minimum of a linear objective over it is attained at a vertex, and the optimal contracts are the convex combinations of the vertices that attain it. Let $v$ be the optimum of LP~\eqref{eq:budgeted-min-pay-lp}, let $\gamma > 0$ be the smallest gap between $v$ and the objective of a vertex that is not optimal for LP~\eqref{eq:budgeted-min-pay-lp}, and let $M$ be the largest value of $\sum_{\perf} \pmid{\perf}{\fulleffort} \lvert \perf \rvert\, t(\perf)$ over the vertices. If every vertex is optimal there is nothing to prove, so assume otherwise and let $\delta > 0$ satisfy $\delta M < \gamma$.

The perturbed objective of a contract $t$ is its objective in LP~\eqref{eq:budgeted-min-pay-lp} minus $\delta \sum_{\perf} \pmid{\perf}{\fulleffort} \lvert \perf \rvert\, t(\perf)$, and at a vertex this subtracted term lies between $0$ and $\delta M$. Hence:
\begin{itemize}
  \item A vertex that is not optimal for LP~\eqref{eq:budgeted-min-pay-lp} has objective at least $v + \gamma$, so its perturbed objective is at least $v + \gamma - \delta M > v$.
  \item A vertex that is optimal for LP~\eqref{eq:budgeted-min-pay-lp} has objective $v$, so its perturbed objective is at most $v$.
\end{itemize}
So the minimum of the perturbed objective is at most $v$ and is attained at vertices that are optimal for LP~\eqref{eq:budgeted-min-pay-lp}. Therefore, every optimal contract of the perturbed program is a convex combination of these vertices, and hence optimal for LP~\eqref{eq:budgeted-min-pay-lp}.
\end{proof}

Fix $\delta$ as in Claim~\ref{claim:perturbed-optimal}. By Claim~\ref{claim:perturbed-optimal}, we can restrict our attention to finding an optimal contract for the perturbed objective.

The perturbed program is feasible and bounded, so it and its dual attain their optima. Let $\lambda_{\strat} \geq 0$ be optimal dual multipliers of the IC constraints, $\mu_{\perf} \geq 0$ those of the BC constraints $t(\perf) \leq B$, and $\Lambda = \sum_{\strat \subsetneq \fulleffort} \lambda_{\strat}$. The dual constraint of $t(\perf)$ is
\begin{equation*}
  \sum_{\strat \subsetneq \fulleffort} \lambda_{\strat} \bigl( \pmid{\perf}{\fulleffort} - \pmid{\perf}{\strat} \bigr) - \mu_{\perf} \leq \pmid{\perf}{\fulleffort} \bigl( 1 - \delta \lvert \perf \rvert \bigr) ,
\end{equation*}
which can be rewritten as
\begin{equation*}
  \mu_{\perf} \geq g(\perf), \qquad g(\perf) = \bigl( \Lambda - 1 + \delta \lvert \perf \rvert \bigr)\, \pmid{\perf}{\fulleffort} - \sum_{\strat \subsetneq \fulleffort} \lambda_{\strat}\, \pmid{\perf}{\strat} .
\end{equation*}
For every $\perf \notin \Perfs_0$,
\begin{equation*}
  \frac{g(\perf)}{\pmid{\perf}{\fulleffort}} = \Lambda - 1 + \delta \lvert \perf \rvert - \sum_{\strat \subsetneq \fulleffort} \lambda_{\strat}\, \frac{\pmid{\perf}{\strat}}{\pmid{\perf}{\fulleffort}} .
\end{equation*}
The term $\delta \lvert \perf \rvert$ is strictly increasing in $\perf$ and by MMLRP for $\strat \subseteq \fulleffort$ the ratio $\pmid{\perf}{\strat} / \pmid{\perf}{\fulleffort}$ is non-increasing in $\perf$, and $\lambda_{\strat} \geq 0$. Hence for every $\perf \subsetneq \perf'$ such that $\perf, \perf' \notin \Perfs_0$,
\begin{equation}
\label{eq:g-strict}
  \frac{g(\perf)}{\pmid{\perf}{\fulleffort}} < \frac{g(\perf')}{\pmid{\perf'}{\fulleffort}} .
\end{equation}

Hence, on $\Perfs \setminus \Perfs_0$, every optimal contract $t$ of the perturbed program has the following structure. Let $\perf \subsetneq \perf'$ such that $\perf, \perf' \notin \Perfs_0$.
\begin{enumerate}[label=(\alph*)]
  \item \emph{Paying $B$ is upward closed in $\Perfs \setminus \Perfs_0$.} If $t(\perf) = B$, then by complementary slackness $g(\perf) \geq 0$, as otherwise $t(\perf) = 0$. So $g(\perf') > 0$ by Eq.~\eqref{eq:g-strict}, and by complementary slackness $t(\perf') = B$.
  \item \emph{Paying $0$ is downward closed in $\Perfs \setminus \Perfs_0$.} If $t(\perf') = 0$, then by complementary slackness $g(\perf') \leq 0$, as otherwise $t(\perf') = B$. So $g(\perf) < 0$ by Eq.~\eqref{eq:g-strict}, and by complementary slackness $t(\perf) = 0$.
  \item \emph{Intermediate payments form an antichain.} If $0 < t(\perf) < B$ and $0 < t(\perf') < B$, then by complementary slackness $g(\perf) = g(\perf') = 0$, which contradicts Eq.~\eqref{eq:g-strict}.
\end{enumerate}

Finally, we add $\Perfs_0$ back. Setting the payment on $\Perfs_0$ to $0$ leaves the perturbed objective unchanged and only relaxes the IC constraints, so there exists an optimal contract $t$ of the perturbed program that pays $0$ on $\Perfs_0$, and by Claim~\ref{claim:perturbed-optimal} it is optimal for LP~\eqref{eq:budgeted-min-pay-lp}. Since $\Perfs_0$ is downward closed, this does not change the structure. Finally, for every discarded performance $\perf$, let $t(\perf) = B$ if there exists a performance $\perf' \subseteq \perf$ that is not discarded with $t(\perf') > 0$, and $t(\perf) = 0$ otherwise. This does not change the objective or the IC constraints, and keeps the structure.
\end{proof}

\begin{corollary}
\label{cor:mmlrp-antichain-minpay}
There exists a finite budget $B$ such that $\OPTbun{\BudgetedMinPay}(B) = \OPTbun{\MinPay}$. Hence Proposition~\ref{prop:mmlrp-antichain} also applies to Min-Pay.
\end{corollary}

\begin{proof}
Let $B \geq t^\star$, for $t^\star$ of Eq.~\eqref{eq:opt-price}. By Lemma~\ref{lem:aon-optimality}, the all-or-nothing contract paying $t^\star$ on full success is optimal for Min-Pay, and it pays at most $B$. Hence $\OPTbun{\BudgetedMinPay}(B) = \OPTbun{\MinPay}$, so every optimal contract for $\OPTbun{\BudgetedMinPay}(B)$, in particular the one of Proposition~\ref{prop:mmlrp-antichain}, is optimal for Min-Pay.
\end{proof}

\subsection{Relation to Existing Notions} %
\label{app:mmlrp-literature}
In this subsection we compare MMLRP with related notions from the literature on stochastic orders, for completeness and for the interested reader.

\paragraph{Multivariate likelihood ratio orders.} Whitt~\cite{whitt1982multivariate} studies likelihood ratio orders between two distributions $Q_1, Q_2$ on $\mathbb{R}^n$ with the coordinatewise order. He defines two orders. In the \emph{weak} order, $Q_2$ dominates $Q_1$ if $Q_2(\perf') Q_1(\perf) \geq Q_2(\perf) Q_1(\perf')$ for every comparable pair $\perf \preceq \perf'$~\cite[Definition~1]{whitt1982multivariate}. In the \emph{strong} order, $Q_2(\perf \vee \perf') Q_1(\perf \wedge \perf') \geq Q_2(\perf) Q_1(\perf')$ for every pair $\perf, \perf'$, comparable or not~\cite[Definition~2]{whitt1982multivariate}. MMLRP is equivalent to Whitt's weak order between $\pmid{\cdot}{\strat}$ and $\pmid{\cdot}{\strat'}$ for every pair of comparable strategies $\strat \subseteq \strat'$, but Whitt's order does not say which distributions should be compared, which is exactly what led to the failure of MLRP in Example~\ref{ex:mlrp-fails}. Bond and Gomes~\cite[Lemma~3]{bond2009multitask} prove a likelihood ratio property for their setting, between componentwise ordered effort vectors of independent tasks, with respect to the number of successes.

\paragraph{Multivariate total positivity of order two.} When the strategies and the performances are totally ordered, several notions from different literatures coincide, all of them stating that for every $\strat \preceq \strat'$ and $\perf \preceq \perf'$, $\pmid{\perf'}{\strat'} \pmid{\perf}{\strat} \geq \pmid{\perf}{\strat'} \pmid{\perf'}{\strat}$.
In contract theory this is MLRP, and in the theory of total positivity it states that the map $(\perf, \strat) \mapsto \pmid{\perf}{\strat}$ is totally positive of order two (TP$_2$)~\cite{karlin1968total}. However, over partially ordered sets the equivalence does not extend. Karlin and Rinott~\cite{karlin1980classes} extend TP$_2$ to lattices as follows.

\begin{definition}[Multivariate Total Positivity of Order Two~\cite{karlin1980classes}]
\label{def:mtp2}
Let $\mathcal{L}$ be a finite lattice. A function $h:\mathcal{L}\to\mathbb{R}_{\ge0}$ is \emph{multivariate totally positive of order two} (MTP$_2$) if for all $x,y\in\mathcal{L}$,
\begin{equation*}
  h(x\vee y) h(x\wedge y) \geq h(x) h(y).
\end{equation*}
\end{definition}

For the map $(\perf, \strat) \mapsto \pmid{\perf}{\strat}$ on $\Perfs \times \Strats$, ordered by inclusion, it is equivalent to
\begin{equation}
\label{eq:mtp2-map}
  \pmid{\perf \cup \perf'}{\strat \cup \strat'}\, \pmid{\perf \cap \perf'}{\strat \cap \strat'} \geq \pmid{\perf}{\strat}\, \pmid{\perf'}{\strat'} .
\end{equation}

\begin{lemma}
\label{lem:mtp2-mmlrp-v2}
MMLRP is strictly weaker than MTP$_2$ of the map $(\perf, \strat) \mapsto \pmid{\perf}{\strat}$.
\end{lemma}

\begin{proof}
We show that MTP$_2$ implies MMLRP, and then give a family that satisfies MMLRP but is not MTP$_2$. Fix $\strat \subseteq \strat'$ and $\perf \subseteq \perf'$, and apply Eq.~\eqref{eq:mtp2-map} to the pairs $(\perf', \strat)$ and $(\perf, \strat')$. Since $\perf' \cup \perf = \perf'$, $\strat \cup \strat' = \strat'$, $\perf' \cap \perf = \perf$ and $\strat \cap \strat' = \strat$, it states that
\begin{equation*}
  \pmid{\perf'}{\strat'}\, \pmid{\perf}{\strat} \geq \pmid{\perf'}{\strat}\, \pmid{\perf}{\strat'} ,
\end{equation*}
which is exactly the MMLRP inequality (Definition~\ref{def:mmlrp}).

For the family, let $\Tasks = \{1, 2\}$ with $\pk{1} = \pk{2} = 3/5$ and $\qk{1} = \qk{2} = 2/5$, and let the distributions be as in the following table:
\begin{equation*}
\begin{array}{c|cccc}
  & \emptyset & \{1\} & \{2\} & \{1,2\} \\\hline
  \pmid{\cdot}{\emptyset} & 3/10 & 3/10 & 3/10 & 1/10 \\
  \pmid{\cdot}{\{1\}} & 1/5 & 2/5 & 1/5 & 1/5 \\
  \pmid{\cdot}{\{2\}} & 1/5 & 1/5 & 2/5 & 1/5 \\
  \pmid{\cdot}{\Tasks} & 1/10 & 3/10 & 3/10 & 3/10 \\\hline
  \pmid{\cdot}{\{1\}} / \pmid{\cdot}{\emptyset} & 2/3 & 4/3 & 2/3 & 2 \\
  \pmid{\cdot}{\Tasks} / \pmid{\cdot}{\emptyset} & 1/3 & 1 & 1 & 3 \\
  \pmid{\cdot}{\Tasks} / \pmid{\cdot}{\{1\}} & 1/2 & 3/4 & 3/2 & 3/2
\end{array}
\end{equation*}
The family satisfies MMLRP and has constant margins. Up to swapping the tasks, the nested pairs $\strat \subsetneq \strat'$ are $(\emptyset, \{1\})$, $(\emptyset, \Tasks)$ and $(\{1\}, \Tasks)$, and their likelihood ratios, in the last three rows, are non-decreasing in $\perf$. It is not MTP$_2$. Applying Eq.~\eqref{eq:mtp2-map} to the pairs $(\{1\}, \emptyset)$ and $(\{2\}, \emptyset)$ requires $\pmid{\{1,2\}}{\emptyset}\, \pmid{\emptyset}{\emptyset} \geq \pmid{\{1\}}{\emptyset}\, \pmid{\{2\}}{\emptyset}$, but
\begin{equation*}
  \pmid{\{1,2\}}{\emptyset}\, \pmid{\emptyset}{\emptyset} = \frac{1}{10} \cdot \frac{3}{10} = \frac{3}{100} < \frac{9}{100} = \frac{3}{10} \cdot \frac{3}{10} = \pmid{\{1\}}{\emptyset}\, \pmid{\{2\}}{\emptyset} .
  \qedhere
\end{equation*}
\end{proof}

The difference stems from the fact that MTP$_2$ also constrains incomparable pairs, through their union and intersection, whereas MMLRP constrains only comparable pairs.

\paragraph{Monotone Bayesian updating.} Torres~\cite{torres2005multivariate} studies when Bayesian updating is monotone in the observation, for partially ordered parameters and observations. He characterizes it by the \emph{generalized monotone likelihood ratio property} (GMLRP), which requires the MMLRP inequality for every $\perf \subseteq \perf'$ and every $\strat' \not\subseteq \strat$~\cite[Definition~6]{torres2005multivariate}. For incomparable strategies it therefore forces equal likelihood ratios, so GMLRP is strictly stronger than MMLRP, and under inclusion on $2^{\Tasks}$ it holds only in trivial cases~\cite[Theorem~4]{torres2005multivariate}, failing already for independent tasks. He uses the name MMLRP for MTP$_2$, that is, for Eq.~\eqref{eq:mtp2-map}.

\section*{Acknowledgments}
This work was supported by the European Research Council (ERC) under the European Union’s Horizon Europe research and innovation program (grant agreement No. 101077862, project ALGOCONTRACT), by the Israel Science Foundation (grant No. 3331/24), and by the NSF-BSF (grant No. 2021680). It was further supported by a Google Research Scholar Award, a Microsoft AIEI Fellowship, and an AISI Alignment Project Grant.

\section*{AI Methodology}
The algorithmic multitask model, the questions it raises, and all results except the four listed below are originally the authors', %
and Claude (Anthropic) %
was used to refine and verify our proofs. Claude contributed to the constructions and proofs of four results, namely the NP-hardness of Min-Budget (Theorem~\ref{thm:min-budget-np-hard}), the convergence of the minimum budget to the first-best cost (Proposition~\ref{prop:min-budget-first-best}), the NP-hardness of computing an optimal contract when the principal maximizes her utility (Proposition~\ref{prop:value-selection-hard}), and the approximation algorithm for Min-Budget (Theorem~\ref{thm:min-budget-approx}). The authors later substantially simplified the proof of the last result and recast it around a general principle, the connection between Min-Budget and Min-Variance contracts. The authors verified the correctness and originality of all content.

\bibliographystyle{alpha}
\bibliography{citations}

\newpage
\appendix

\section{Comparison with Utility Maximization}\label{sec:target-selection}

In this appendix, we compare Min-Pay with the problem of a principal who wishes to maximize her expected utility, that is, her expected reward minus her expected payment to the agent, rather than to implement effort on all tasks at the least expected payment. Intuitively, this problem seems harder than Min-Pay, since the principal must choose which strategy to implement, on top of designing the optimal contract for it. For identical independent tasks, it is not: Laux~\cite{laux2001limited} shows that the principal implements effort on all tasks or on none, so the problem reduces to Min-Pay. For heterogeneous tasks, the intuition holds already under independence: Min-Pay is solved in near-linear time (Corollary~\ref{cor:minpay-runtime}), while with rewards finding the optimal contract is NP-hard. Surprisingly, beyond independence the picture reverses. For Min-Pay there are dependence structures under which no finite approximation factor is achievable with polynomially many value queries (Proposition~\ref{prop:general-f-heterogeneous}), while with rewards separable contracts are always a $2$-approximation. To prove it, we extend the analysis of Balmaceda, Balseiro, Correa, and Stier-Moses~\cite{balmaceda2016bounds}, who show that under the optimal contract, the joint utility of the principal and the agent is at least half of the first-best welfare, for a single task and for identical independent tasks.

\subsection{Utility Maximization Model}\label{subsec:ts-model}

\paragraph{Rewards.} Each task $\task \in \Tasks$ yields the principal a reward $\rew{\task} \geq 0$ upon success, so that she collects $r(\perf) := \sum_{\task \in \perf} \rew{\task}$ on performance $\perf$. Identical tasks also share their reward, $\rew{\task} = r$ for every $\task \in \Tasks$. By linearity of expectation and Eq.~\eqref{eq:marginal}, her expected reward when the agent plays strategy $\strat$ is
\begin{equation}
\label{eq:expected-reward}
  \Ex{\strat}{r(\perf)} = \sum_{\task \in \strat} \rew{\task} \pk{\task} + \sum_{\task \in \overline{\strat}} \rew{\task} \qk{\task} .
\end{equation}

\paragraph{Design objective.} The principal no longer fixes the strategy to implement, and instead chooses it together with the contract. Her utility from a contract $t$ is $u_{\mathcal{P}}(t) := \Ex{\strat}{r(\perf)} - \Ex{\strat}{t(\perf)}$, where $\strat \in \Strats^*_t$ is the agent's best response (again breaking ties in favor of the principal), and over a class of contracts $\mathcal{T}$ she maximizes
\begin{equation*}
  \OPT^{\mathcal{T}}_{\MaxUtil} := \max_{t \in \mathcal{T}} u_{\mathcal{P}}(t) .
\end{equation*}
For any strategy $\strat$, the optimal contract in terms of utility among those that implement $\strat$ pays the least expected payment possible, since $\Ex{\strat}{r(\perf)}$ does not depend on the contract. That is, it solves Min-Pay with target $\strat$,
\begin{equation*}
  \OPT^{\mathcal{T}}_{\MinPay}[\strat] := \min_{t \in \mathcal{T}} \bigl\{ \Ex{\strat}{t(\perf)} : \strat \in \Strats^*_t \bigr\} ,
\end{equation*}
with $\OPT^{\mathcal{T}}_{\MinPay}[\strat] = \infty$ if no such contract exists. Grouping the contracts by the strategy they implement,
\begin{equation}
\label{eq:max-util-strategies}
  \OPT^{\mathcal{T}}_{\MaxUtil} = \max_{\strat \in \Strats} \bigl( \Ex{\strat}{r(\perf)} - \OPT^{\mathcal{T}}_{\MinPay}[\strat] \bigr) .
\end{equation}

\subsection{Comparison to Min-Pay}\label{subsec:ts-results}

\begin{lemma}
\label{lem:ignore-outside}
Let the tasks be independent and let $\strat \neq \emptyset$ be a strategy. For every $\strat' \subsetneq \strat$, let
\begin{equation*}
  \theta_{\strat}(\strat') := \frac{\cost{\strat} - \cost{\strat'}}{\pmid{\strat \subseteq \perf}{\strat} - \pmid{\strat \subseteq \perf}{\strat'}} ,
  \qquad
  t^\star_{\strat} := \max_{\strat' \subsetneq \strat} \theta_{\strat}(\strat') .
\end{equation*}
Then the contract $\tilde{t}$ that pays $t^\star_{\strat}$ when all tasks of $\strat$ succeed and nothing otherwise implements $\strat$ at the least expected payment, $\OPTbun{\MinPay}[\strat] = \pmid{\strat \subseteq \perf}{\strat}t^\star_{\strat}$.
\end{lemma}

\begin{proof}
We relax the problem to the IC constraints against the strategies $\strat' \subsetneq \strat$, show that $\tilde{t}$ is optimal for the relaxed problem, and then that $\tilde{t}$ also satisfies the remaining IC constraints. Since the relaxed problem has fewer constraints, $\tilde{t}$ is then optimal.

Fix $\strat' \subsetneq \strat$. It suffices to consider the performances $\perf$ with $\pmid{\perf}{\strat} > 0$, since any other performance contributes $-t(\perf)\pmid{\perf}{\strat'} \leq 0$ to the incentive gap $\sum_{\perf} t(\perf)\bigl(\pmid{\perf}{\strat} - \pmid{\perf}{\strat'}\bigr)$ below, and on these performances all the ratios are well defined. By independence, the likelihood ratio $\pmid{\perf}{\strat'} / \pmid{\perf}{\strat}$ is the product of the per-task ratios, and only the tasks of $\strat \setminus \strat'$ contribute, since $\strat$ and $\strat'$ agree on all other tasks, in particular on those outside $\strat$. Each task of $\strat \setminus \strat'$ contributes $\qk{\task} / \pk{\task} < 1$ if it succeeds and $(1 - \qk{\task}) / (1 - \pk{\task}) \geq 1$ if it fails. So the ratio is minimized, at $\prod_{\task \in \strat \setminus \strat'} \qk{\task} / \pk{\task} = \pmid{\strat \subseteq \perf}{\strat'} / \pmid{\strat \subseteq \perf}{\strat}$, when all tasks of $\strat$ succeed, whatever the outcomes outside $\strat$. Now let $t$ satisfy the IC constraint against $\strat'$. Then
\begin{equation*}
  \cost{\strat} - \cost{\strat'}
  \leq \sum_{\perf \in \Perfs} t(\perf) \bigl( \pmid{\perf}{\strat} - \pmid{\perf}{\strat'} \bigr)
  \leq \Ex{\strat}{t(\perf)} \Bigl( 1 - \frac{\pmid{\strat \subseteq \perf}{\strat'}}{\pmid{\strat \subseteq \perf}{\strat}} \Bigr) ,
\end{equation*}
where the first inequality is the IC constraint, and the second holds since $\pmid{\perf}{\strat'} \geq \pmid{\perf}{\strat} \pmid{\strat \subseteq \perf}{\strat'} / \pmid{\strat \subseteq \perf}{\strat}$ by the minimum above. Rearranging, $\Ex{\strat}{t(\perf)} \geq \pmid{\strat \subseteq \perf}{\strat} \theta_{\strat}(\strat')$. So every contract that is feasible for the relaxed problem pays at least $\pmid{\strat \subseteq \perf}{\strat} t^\star_{\strat}$ in expectation. The contract $\tilde{t}$ pays exactly this, and it is feasible by the definition of $t^\star_{\strat}$, so it is optimal for the relaxed problem.

It remains to show that $\tilde{t}$ satisfies the IC constraint against every strategy $\strat'$ that includes tasks outside $\strat$. Since $\tilde{t}$ depends only on $\perf \cap \strat$, by independence $\Ex{\strat'}{\tilde{t}(\perf)} = \Ex{\strat' \cap \strat}{\tilde{t}(\perf)}$, while $\cost{\strat'} \geq \cost{\strat' \cap \strat}$. Hence the IC constraint against $\strat'$ follows from the one against $\strat' \cap \strat \subseteq \strat$.
\end{proof}

Extending the notation of Section~\ref{sec:minpay}, $\theta_{\strat}(\strat')$ is the incentive price of $\strat'$ (Definition~\ref{def:incentive-price}) in the instance restricted to the tasks of $\strat$.

\begin{definition}[Value Selection]\label{def:value-selection}
\textsc{ValueSelection:} Given an instance with independent tasks and rational parameters $\{(\pk{\task}, \qk{\task}, \ck{\task}, \rew{\task})\}_{\task \in \Tasks}$, decide whether $\OPTbun{\MaxUtil} > \Ex{\fullshirk}{r(\perf)}$, that is, whether the principal can do better than $\fullshirk$.
\end{definition}

\begin{proposition}[NP-hardness of \textsc{ValueSelection}]\label{prop:value-selection-hard}
\textsc{ValueSelection} is NP-hard.
\end{proposition}

\emph{Proof sketch.} We reduce from \textsc{Partition}, with positive integers $\omega_1, \dots, \omega_n$ that sum to $2M$. The constructed instance has one item task per integer and two auxiliary tasks with complementary roles. Task $a$ has $\qk{a} = 0$, so it leaves the agent no information rent, and the incentive price of every strategy that shirks on $a$ is exactly the cost that strategy saves. Task $d$ has the highest stand-alone payment (Definition~\ref{def:standalone-payment}), $6M + 1$, which sets a lower bound on the payment of every strategy that contains it. Together, on every strategy $\strat$ with $\{a, d\} \subseteq \strat$ and item sum $z$, the least expected payment is the larger of the cost of the strategy, $5M + \frac12 + z$, and this lower bound (Claim~\ref{claim:payment-characterization}). So the lower bound determines the payment exactly when $z \leq M$, and beyond $M$ the payment equals the cost, which grows faster than the reward that the items add.
We tune the rewards so that the principal prefers a strategy with both $a$ and $d$ to $\fullshirk$ exactly when its items sum to $M$. She prefers $\fullshirk$ to every strategy without both $a$ and $d$, since the reward that effort adds cannot cover the payment.

\begin{proof}
We reduce from \textsc{Partition}, which is NP-complete~\cite{karp2009reducibility}: given positive integers $\omega_1, \dots, \omega_n$, decide whether some $R \subseteq [n]$ has $\omega(R) = \frac12 \sum_{k} \omega_k$, where $\omega(R) = \sum_{k \in R} \omega_k$. An odd sum admits no equal partition, so the reduction maps it to a fixed no-instance of \textsc{ValueSelection}. From now on, the sum is even, and we write it as $2M$.

The constructed instance has the tasks $\Tasks = \{a, d\} \cup [n]$, all with $\pk{\task} = 1$, and the parameters on the left of the following table.
\begin{equation}
\label{eq:instance-def}
\begin{array}{l|ccc|cc}
 & \qk{\task} & \ck{\task} & \rew{\task} & \rew{\task} (1 - \qk{\task}) & \ck{\task} / (1 - \qk{\task}) \\
\hline
\text{task } a & 0 & 2M & M & M & 2M \\
\text{task } d & \frac12 & 3M + \frac12 & \frac{19}{2} M + \frac94 & \frac{19}{4} M + \frac98 & 6M + 1 \\
\text{task } k \in [n] & 1 - \frac{\omega_k}{2M} & \omega_k & \frac{M}{2} & \frac{\omega_k}{4} & 2M
\end{array}
\end{equation}
Since $\pk{\task} = 1$, the right of the table lists, for each task $\task$, the expected reward $\rew{\task} (1 - \qk{\task})$ that effort on it adds, by Eq.~\eqref{eq:expected-reward}, and its stand-alone payment $\ck{\task} / (1 - \qk{\task})$ (Definition~\ref{def:standalone-payment}). All parameters are rationals of size polynomial in the input, and the instance is legal, since $\omega_k \leq 2M$ implies $0 \leq \qk{\task} < \pk{\task} = 1$, and every cost is positive. The item sum of a strategy $\strat$ is $\omega(\strat \cap [n])$.

We split the principal's utility into a baseline and the utility that effort adds. By Eqs.~\eqref{eq:max-util-strategies} and~\eqref{eq:expected-reward}, her utility from implementing a strategy $\strat$ at the least expected payment is the baseline $\Ex{\fullshirk}{r(\perf)} =\sum_{\task \in \Tasks} \rew{\task} \qk{\task}$, which is her utility from $\fullshirk$ since the zero contract implements it, plus the utility that $\strat$ adds over $\fullshirk$,
\begin{equation*}
  \Delta(\strat) = \sum_{\task \in \strat} \rew{\task} (1 - \qk{\task}) - \OPTbun{\MinPay}[\strat] .
\end{equation*}
Thus $\OPTbun{\MaxUtil} > \Ex{\fullshirk}{r(\perf)}$ if and only if some strategy has $\Delta(\strat) > 0$. It therefore suffices to show that $\Delta(\strat) > 0$ for every strategy $\strat$ with item sum $M$ and $\{a, d\} \subseteq \strat$, and $\Delta(\strat) < 0$ for every other nonempty strategy $\strat$.

\begin{claim}
\label{claim:payment-characterization}
Every strategy $\strat$ with $\{a, d\} \subseteq \strat$ and item sum $z$ has $\OPTbun{\MinPay}[\strat] = \max \{ 5M + \frac12 + z, \ 6M + 1 \}$.
\end{claim}

\begin{proof}

Since every $\pk{\task} = 1$, all tasks of $\strat$ succeed under $\strat$, so Lemma~\ref{lem:ignore-outside} shows that $\OPTbun{\MinPay}[\strat] = t^\star_{\strat}$. The incentive prices $\theta_{\strat}(\strat')$ are those of the instance restricted to $\strat$. So by Theorem~\ref{thm:price-prefix} for this instance, $t^\star_{\strat}$ is the largest $\theta_{\strat}(\strat')$ over the prefixes $\strat' \subsetneq \strat$ in ascending order of stand-alone payments, under any tie-breaking. Every task other than $d$ has stand-alone payment $2M$, and $d$ has $6M + 1$, so we order the items first, then $a$, and $d$ last. Under a prefix $\strat'$ with $a \notin \strat'$, task $a$ succeeds with probability $\qk{a} = 0$, so $\theta_{\strat}(\strat') = \cost{\strat} - \cost{\strat'}$, and the largest of these is $\theta_{\strat}(\fullshirk) = \cost{\strat} = 5M + \frac12 + z$. The only prefix $\strat'$ with $a \in \strat'$ is $\strat \setminus \{d\}$, with $\theta_{\strat}(\strat \setminus \{d\}) = \ck{d} / (1 - \qk{d}) = 6M + 1$.
\end{proof}

We now bound $\Delta(\strat)$ for a nonempty strategy $\strat$ with item sum $z$. We distinguish three cases: $\{a, d\} \subseteq \strat$, then $a \notin \strat$ and $d \in \strat$, and finally $d \notin \strat$.

If $\{a, d\} \subseteq \strat$, then by Eq.~\eqref{eq:instance-def} and Claim~\ref{claim:payment-characterization},
\begin{equation*}
  \Delta(\strat) = \frac{23}{4} M + \frac98 + \frac{z}{4} - \max \Bigl\{ 5M + \frac12 + z, \ 6M + 1 \Bigr\}
  = \min \Bigl\{ \frac58 - \frac34 (z - M), \ \frac18 - \frac14 (M - z) \Bigr\} ,
\end{equation*}
If $z = M$, the minimum is $\frac18$. Otherwise, since $z$ is an integer, either $z \geq M + 1$ and the first term is at most $-\frac18$, or $z \leq M - 1$ and the second term is at most $-\frac18$.

If $a \notin \strat$ and $d \in \strat$, then $\strat \subseteq \{d\} \cup [n]$, and by Lemma~\ref{lem:ignore-outside}, $\OPTbun{\MinPay}[\strat] \geq \theta_{\strat}(\strat \setminus \{d\}) = \ck{d} / (1 - \qk{d}) = 6M + 1$, the stand-alone payment of $d$. Hence
\begin{equation*}
  \Delta(\strat) \leq \rew{d} (1 - \qk{d}) + \sum_{k \in [n]} \rew{k} (1 - \qk{k}) - (6M + 1) = \frac{19}{4} M + \frac98 + \frac{M}{2} - (6M + 1) = \frac18 - \frac34 M < 0 ,
\end{equation*}
where the last inequality holds since $M \geq 1$.

If $d \notin \strat$, then $\strat \subseteq \{a\} \cup [n]$, where every task has stand-alone payment $2M$, so by the same argument $\OPTbun{\MinPay}[\strat] \geq 2M$. Hence
\begin{equation*}
  \Delta(\strat) \leq \rew{a} (1 - \qk{a}) + \sum_{k \in [n]} \rew{k} (1 - \qk{k}) - 2M = M + \sum_{k \in [n]} \frac{\omega_k}{4} - 2M = -\frac{M}{2} < 0 .
\end{equation*}

Hence, if some $R \subseteq [n]$ has $\omega(R) = M$, $\Delta(\{a, d\} \cup R) = \frac18 > 0$, and $\OPTbun{\MaxUtil} > \Ex{\fullshirk}{r(\perf)}$. Otherwise, every nonempty strategy has $\Delta(\strat) < 0$, and $\OPTbun{\MaxUtil} = \Ex{\fullshirk}{r(\perf)}$. So the constructed instance is a yes-instance of \textsc{ValueSelection} if and only if the \textsc{Partition} instance is a yes-instance.
\end{proof}

\begin{theorem}
\label{thm:ts-separable-approx}
Under any dependence structure, the best separable contract is a $\frac12$-approximation of the optimal bundle contract, $\OPTbun{\MaxUtil} \leq 2 \OPTsep{\MaxUtil}$, and the factor $2$ is tight.
\end{theorem}

\begin{proof}
\emph{Upper bound.} We compare both sides with the first best, task by task. Every contract $t$ that implements a strategy $\strat$ pays $\Ex{\strat}{t(\perf)} \geq \cost{\strat} + \Ex{\fullshirk}{t(\perf)} \geq \cost{\strat}$, by its IC constraint against $\fullshirk$ and limited liability. Hence, by Eqs.~\eqref{eq:max-util-strategies} and~\eqref{eq:expected-reward},
\begin{equation*}
  \OPTbun{\MaxUtil} \leq \max_{\strat \in \Strats} \bigl( \Ex{\strat}{r(\perf)} - \cost{\strat} \bigr) = \sum_{\task \in \Tasks} \max \bigl\{ \rew{\task} \qk{\task}, \ \rew{\task} \pk{\task} - \ck{\task} \bigr\} .
\end{equation*}

By Lemma~\ref{lem:separable-decouple}, a separable contract implements $\strat$ if and only if the single-task contract paying $\tk{\task}$ on success implements effort for $\task \in \strat$ and shirking for $\task \notin \strat$ when $\task$ is the only task. Therefore, implementing effort on each task separately at its least expected payment (Lemma~\ref{lem:separable-single}) yields
\begin{equation*}
  \OPTsep{\MaxUtil} = \sum_{\task \in \Tasks} \max \Bigl\{ \rew{\task} \qk{\task}, \ \rew{\task} \pk{\task} - \frac{\ck{\task} \pk{\task}}{\pk{\task} - \qk{\task}} \Bigr\} ,
\end{equation*}
attained by the separable contract of Lemma~\ref{lem:separable-single} on the tasks whose second term is larger.

It remains to compare the two sums term by term. Fix a task $\task$. If $\rew{\task} \pk{\task} - \ck{\task} \leq \rew{\task} \qk{\task}$, its first-best term is $\rew{\task} \qk{\task}$, which is at most its separable term. Otherwise $\ck{\task} < \rew{\task} (\pk{\task} - \qk{\task})$, and
\begin{align*}
  \rew{\task} \pk{\task} - \ck{\task}
  &= \Bigl( \rew{\task} \pk{\task} - \frac{\ck{\task} \pk{\task}}{\pk{\task} - \qk{\task}} \Bigr) + \qk{\task} \frac{\ck{\task}}{\pk{\task} - \qk{\task}} \\
  &\leq \Bigl( \rew{\task} \pk{\task} - \frac{\ck{\task} \pk{\task}}{\pk{\task} - \qk{\task}} \Bigr) + \rew{\task} \qk{\task}
  \leq 2 \max \Bigl\{ \rew{\task} \qk{\task}, \ \rew{\task} \pk{\task} - \frac{\ck{\task} \pk{\task}}{\pk{\task} - \qk{\task}} \Bigr\} .
\end{align*}

\emph{Lower bound.} Fix $\qid \in (0, 1)$ and take two identical independent tasks with $\pid = r = 1$ and $c = (1 - \qid)^2$. Then each task has $r \qid = \qid = 1 - (1 - \qid) = r \pid - c \pid / (\pid - \qid)$, so $\OPTsep{\MaxUtil} = 2 \qid$. A general contract does better by implementing $\fulleffort$, which yields the expected reward $2 r \pid = 2$ at the expected payment $2c / (1 - \qid^2)$ by Proposition~\ref{prop:laux}. Hence, by Eq.~\eqref{eq:max-util-strategies},
\begin{equation*}
  \OPTbun{\MaxUtil} \geq 2 - \frac{2c}{1 - \qid^2} = 2 - \frac{2 (1 - \qid)}{1 + \qid} = \frac{ 4 \qid}{1 + \qid} = \frac{2}{1 + \qid} \OPTsep{\MaxUtil} ,
\end{equation*}
and the ratio $2 / (1 + \qid)$ converges to $2$ as $\qid \to 0$.
\end{proof}

\section{Examples of Dependence Structures}
\label{app:dependence-examples}

This appendix presents examples of interesting dependence structures for which an optimal contract can be found efficiently. In particular, it proves the claim of Section~\ref{sec:model} that the case of tasks that are independent up to an event in which all of them fail is captured by the class where success on all tasks is the strongest indicator of full effort (Eq.~\eqref{eq:max-lr}).

\begin{itemize}
  \item \emph{Fatal failure.} The tasks are independent unless the whole project fails (Proposition~\ref{prop:fatal-failure}). Writing $\Pind{\perf}{\strat}$ for the independent distribution in which task $\task$ succeeds with pre-shock probability $\tilde{p}_{\task}$ under effort and $\tilde{q}_{\task}$ under shirking,
  \begin{equation}
  \label{eq:fatal-failure}
    \pmid{\perf}{\strat} := (1 - \alpha)\Pind{\perf}{\strat} + \alpha \ind[\perf = \fullfailure] ,
    \qquad \alpha \in (0, 1) ,
  \end{equation}
  whose marginals (Eq.~\eqref{eq:marginal}) are $\pk{\task} = (1 - \alpha) \tilde{p}_{\task}$ and $\qk{\task} = (1 - \alpha) \tilde{q}_{\task}$.
  This captures a shock to the agent that affects all tasks at once, for example a manufacturer whose entire factory stops working.
  \item \emph{A mixture with a common distribution under full effort.} The family is a mixture, over finitely many states $\tau$ with weights $w_{\tau} \geq 0$ summing to $1$, of independent families $P_{\tau}$ that share the distribution under full effort (Proposition~\ref{prop:common-mixture}),
  \begin{equation}
  \label{eq:common-mixture}
    \pmid{\perf}{\strat} := \sum_{\tau} w_{\tau} P_{\tau}(\perf \mid \strat) ,
    \qquad
    P_{\tau}(\cdot \mid \fulleffort) = P_{\tau'}(\cdot \mid \fulleffort) \quad \text{for all states } \tau, \tau' .
  \end{equation}
  For example, an AI provider is paid to implement $\nTasks$ features, each of which can be checked using unit tests. It can implement feature $k$ with its frontier model, at a cost $\ck{k}$, and succeed with probability $\pk{k}$, or leave it to a router that may use a cheaper model. A routed feature is then implemented successfully with probability $q_{\tau,k} < \pk{k}$, where the load $\tau$ at serving time is unknown in advance and the same for all routed features, which then succeed independently.
\end{itemize}

\begin{proposition}
\label{prop:fatal-failure}
The family in Eq.~\eqref{eq:fatal-failure} has fixed marginals (Eq.~\eqref{eq:marginal}) with $\pk{\task} = (1 - \alpha) \tilde{p}_{\task}$ and $\qk{\task} = (1 - \alpha) \tilde{q}_{\task}$, full success maximizes its likelihood ratio (Eq.~\eqref{eq:max-lr}), and its full-success probability $f = (1 - \alpha) \find$ is supermodular, where $\find$ is the full-success probability of $P_{\mathrm{ind}}$. Hence, an optimal Min-Pay contract can be found in polynomial time.
\end{proposition}

\begin{proof}
Every performance other than full failure has $(1 - \alpha)$ times its probability under $P_{\mathrm{ind}}$, so task $\task$ succeeds with probability $(1 - \alpha) \tilde{p}_{\task} = \pk{\task}$ if $\task \in \strat$ and $(1 - \alpha) \tilde{q}_{\task} = \qk{\task}$ otherwise.

Full success maximizes the likelihood ratio, since $f(\fulleffort) = (1 - \alpha) \prod_{\task \in \Tasks} \tilde{p}_{\task} > 0$, and $f(\strat)/f(\fulleffort) = \find(\strat)/\find(\fulleffort)$. For $\perf \neq \fullfailure$ the likelihood ratio is that of $P_{\mathrm{ind}}$, which is at least $\find(\strat)/\find(\fulleffort)$ by Observation~\ref{obs:independent-max-lr}. For $\perf = \fullfailure$,\footnote{If $\pmid{\fullfailure}{\fulleffort} = 0$, the same computation applies to the cross-product form of Eq.~\eqref{eq:max-lr}.}
\begin{equation*}
  \frac{\pmid{\fullfailure}{\strat}}{\pmid{\fullfailure}{\fulleffort}}
  = \frac{(1 - \alpha) \Pind{\fullfailure}{\strat} + \alpha}{(1 - \alpha) \Pind{\fullfailure}{\fulleffort} + \alpha}
  \geq \min \Bigl\{ \frac{\Pind{\fullfailure}{\strat}}{\Pind{\fullfailure}{\fulleffort}} , 1 \Bigr\}
  \geq \frac{\find(\strat)}{\find(\fulleffort)} ,
\end{equation*}
by Observation~\ref{obs:independent-max-lr} and monotonicity of $\find$.

The full-success probability $f = (1 - \alpha) \find$ is supermodular since $\find$ is. Each value query $f(\strat) = (1 - \alpha) \prod_{\task \in \strat} \tilde{p}_{\task} \prod_{\task \in \overline{\strat}} \tilde{q}_{\task}$ takes $O(\nTasks)$ time, so an optimal Min-Pay contract can be found in polynomial time by Proposition~\ref{prop:correlated-supermodular}, and in $O(\vqtime)$ time by Proposition~\ref{prop:correlated-identical} when the tasks are identical.
\end{proof}

\begin{proposition}
\label{prop:common-mixture}
The family in Eq.~\eqref{eq:common-mixture} has fixed marginals (Eq.~\eqref{eq:marginal}), full success maximizes its likelihood ratio (Eq.~\eqref{eq:max-lr}), and its full-success probability is supermodular. Hence, an optimal Min-Pay contract can be found in polynomial time.
\end{proposition}

\begin{proof}
Let $p_{\tau,\task}$ and $q_{\tau,\task}$ be the success probabilities of task $\task$ in state $\tau$ under effort and under shirking. The states share the distribution under full effort, so $p_{\tau,\task} = \pk{\task}$ in every state, and the marginal of $\task$ in the mixture is $\pk{\task}$ if $\task \in \strat$ and $\sum_{\tau} w_{\tau} q_{\tau,\task}$ otherwise.

Both conditions of Eq.~\eqref{eq:max-lr} hold. First, $f(\fulleffort) = \prod_{\task \in \Tasks} \pk{\task} > 0$. Second, $P_{\tau}(\cdot \mid \fulleffort) = \pmid{\cdot}{\fulleffort}$ in every state, and every $P_{\tau}$ satisfies Eq.~\eqref{eq:max-lr} by Observation~\ref{obs:independent-max-lr}, so\footnote{If $\pmid{\perf}{\fulleffort} = 0$, the same computation applies to the cross-product form of Eq.~\eqref{eq:max-lr}.}
\begin{equation*}
  \frac{\pmid{\perf}{\strat}}{\pmid{\perf}{\fulleffort}}
  = \sum_{\tau} w_{\tau} \frac{P_{\tau}(\perf \mid \strat)}{P_{\tau}(\perf \mid \fulleffort)}
  \geq \sum_{\tau} w_{\tau} \frac{f_{\tau}(\strat)}{f_{\tau}(\fulleffort)}
  = \frac{f(\strat)}{f(\fulleffort)} .
\end{equation*}

Finally, $f = \sum_{\tau} w_{\tau} f_{\tau}$ is supermodular as a sum of supermodular functions. Indeed, adding a task $\task \notin \strat$ raises $f_{\tau}$ by
\begin{equation*}
  f_{\tau}(\strat \cup \{\task\}) - f_{\tau}(\strat) = \bigl( \pk{\task} - q_{\tau,\task} \bigr) \prod_{\task' \in \strat} \pk{\task'} \prod_{\task' \in \overline{\strat} \setminus \{\task\}} q_{\tau,\task'} ,
\end{equation*}
which grows with $\strat$, since every task added to $\strat$ turns a factor $q_{\tau,\task'}$ into $\pk{\task'}$.

Each value query $f(\strat) = \sum_{\tau} w_{\tau} \prod_{\task \in \strat} \pk{\task} \prod_{\task \in \overline{\strat}} q_{\tau,\task}$ takes time linear in the input size, so an optimal Min-Pay contract can be found in polynomial time by Proposition~\ref{prop:correlated-supermodular}, and in $O(\vqtime)$ time by Proposition~\ref{prop:correlated-identical} when the tasks are identical.
\end{proof}

\section{Separable Contracts: Basic Properties}
\label{app:separable}

In this appendix we prove some basic properties of separable contracts, which are useful mostly for benchmarking throughout the paper.

\begin{lemma}
\label{lem:separable-decouple}
A strategy $\strat$ is a best response to a separable contract $t$ if and only if, for every task $\task$, $\ind[\task \in \strat]$ is a best response to the single-task contract paying $\tk{\task}$ on success when $\task$ is the only task.
\end{lemma}

\begin{proof}
By linearity of expectation, additive costs and Eq.~\eqref{eq:marginal},
\begin{equation*}
  \Ex{\strat}{t(\perf)} - \cost{\strat}
  = t_0 + \sum_{\task \in \strat} \bigl( \pk{\task} \tk{\task} - \ck{\task} \bigr) + \sum_{\task \notin \strat} \qk{\task} \tk{\task} .
\end{equation*}
The fixed payment $t_0$ does not depend on $\strat$, and the terms of task $\task$ are the agent's utility from the single-task contract paying $\tk{\task}$ on success when $\task$ is the only task, which depend on $\strat$ only through $\ind[\task \in \strat]$. Hence $\strat$ maximizes the sum if and only if every $\ind[\task \in \strat]$ maximizes the terms of its task.
\end{proof}

\begin{lemma}[Same optimal separable contract for all objectives]
\label{lem:separable-single}
The contract $t^{\Sep}$ paying $\ck{\task} / (\pk{\task} - \qk{\task})$ on the success of each task $\task$ and nothing on its failure is optimal over separable contracts under Min-Pay, under Min-Budget, and under Budgeted Min-Pay for every budget $B \geq \OPTsep{\MinBudget}$.
\end{lemma}

\begin{proof}
By Lemma~\ref{lem:separable-decouple} and since payments are additive, the problem separates across tasks. For a single task, the contract above minimizes both the expected payment~\citep[Lemma~7]{dutting2019simple} and the budget~\citep[Theorem~1]{saig2023delegated}, and hence also the expected payment under every budget $B \geq \OPTsep{\MinBudget}$.
\end{proof}

\begin{corollary}
\label{cor:full-effort-implementable}
In every instance, $\fulleffort$ is implementable.
\end{corollary}

\begin{proof}
The separable contract of Lemma~\ref{lem:separable-single} implements $\fulleffort$.
\end{proof}

\addtocontents{toc}{\protect\setcounter{tocdepth}{1}}
\section{Deferred Proofs}
\label{app:deferred}

\subsection{Omitted Proofs from Section~\ref{sec:minpay}}
\label{app:omitted-correlated}

\subsubsection{Min-Pay Convergence to First Best}
\label{app:first-best-min-pay}

\begin{proof}[Proof of Proposition~\ref{prop:first-best}]
We show that every set $\Tasks$ in the sequence satisfies
\begin{equation}
\label{eq:first-best}
  \cost{\fulleffort} \leq \OPTbun{\MinPay} \leq \cost{\fulleffort} + \Lambda ,
  \qquad
  \Lambda := \frac{\ck{\max} \rho}{1 - \rho} ,
\end{equation}
under which the claim holds, since $\cost{\fulleffort} \geq \nTasks \ck{\min}$ and so $\OPTbun{\MinPay} / \cost{\fulleffort} \leq 1 + \Lambda / (\ck{\min} \nTasks)$.

For the lower bound,
\begin{equation*}
  \OPTbun{\MinPay}
  \geq \pmid{\fullsuccess}{\fulleffort} \, \theta(\emptyset)
  = \frac{\cost{\fulleffort}}{1 - \pmid{\fullsuccess}{\emptyset} / \pmid{\fullsuccess}{\fulleffort}}
  \geq \cost{\fulleffort} .
\end{equation*}
For the upper bound, let $\strat'$ attain the maximum in Eq.~\eqref{eq:opt-price} and let $n := \lvert \overline{\strat'} \rvert$ be the number of tasks the agent shirks on. By independence $\pmid{\fullsuccess}{\strat'} / \pmid{\fullsuccess}{\fulleffort} = \prod_{\task \in \overline{\strat'}} \qk{\task} / \pk{\task} \leq \rho^{n}$, so
\begin{equation*}
  \OPTbun{\MinPay} - \cost{\fulleffort}
  \leq \pmid{\fullsuccess}{\fulleffort} \, \theta(\strat') - \bigl( \cost{\fulleffort} - \cost{\strat'} \bigr)
  = \frac{\bigl( \cost{\fulleffort} - \cost{\strat'} \bigr) \pmid{\fullsuccess}{\strat'}}{\pmid{\fullsuccess}{\fulleffort} - \pmid{\fullsuccess}{\strat'}}
  \leq \frac{n \ck{\max} \rho^{n}}{1 - \rho^{n}}
  \leq \frac{\ck{\max} \rho}{1 - \rho} ,
\end{equation*}
where the last inequality holds since $n \rho^{n} \leq \sum_{i = 1}^{n} \rho^{i} = \rho (1 - \rho^{n}) / (1 - \rho)$.
\end{proof}

\subsubsection{Full Shirking Need Not Bind for Heterogeneous Tasks}
\label{app:chen-heterogeneous}

\begin{example}
\label{ex:chen-heterogeneous}
Consider two independent tasks with $\pk{1} = \pk{2} = 1/2$, $\qk{1} = \qk{2} = 1/4$ and costs $\ck{1} = 1$, $\ck{2} = 1/4$, so the tasks differ only in their costs. This instance satisfies all the assumptions of Chen~\cite[Proposition~1]{chen2012all}: the distributions have full support, the cost is additive (and hence submodular), $f$ is supermodular as for every independent instance, and full success has the highest likelihood ratio against $\emptyset$ (since $\pk{k} / \qk{k} = 2 > 2/3 = (1 - \pk{k}) / (1 - \qk{k})$).

Every task the agent shirks halves the probability of full success, which is $1/4$ under full effort, so by Definition~\ref{def:incentive-price}
\begin{equation*}
  \theta(\strat) = \frac{4 \bigl( \cost{\fulleffort} - \cost{\strat} \bigr)}{1 - 2^{-|\overline{\strat}|}} ,
\end{equation*}
and so
\begin{align*}
  \theta(\emptyset) &= \frac{4 (\ck{1} + \ck{2})}{1 - 1/4} = \frac{5}{3/4} = \frac{20}{3} , \\
  \theta(\{2\}) &= \frac{4 \ck{1}}{1 - 1/2} = \frac{4}{1/2} = 8 , \\
  \theta(\{1\}) &= \frac{4 \ck{2}}{1 - 1/2} = \frac{1}{1/2} = 2 .
\end{align*}
Hence $t^\star = \theta(\{2\}) = 8$ and $\OPTbun{\MinPay} = 8 / 4 = 2$ by Eq.~\eqref{eq:opt-price}, that is, the binding deviation is working only on task~2 and not full shirking. In particular, the contract of Chen~\cite[Proposition~1]{chen2012all}, which pays $\theta(\emptyset) = 20/3$ on full success, does not implement full effort, since the agent strictly prefers working only on task~2:
\begin{align*}
  \frac{20}{3} f(\{1,2\}) - c(\{1,2\})
  &= \frac{20}{3} \cdot \frac{1}{4} - \frac{5}{4} = \frac{5}{12} \\
  &< \frac{7}{12} = \frac{20}{3} \cdot \frac{1}{8} - \frac{1}{4} = \frac{20}{3} f(\{2\}) - c(\{2\}) .
\end{align*}
\end{example}

\subsection{Omitted Proofs from Section~\ref{sec:min-budget}}
\label{app:omitted-min-budget}

\subsubsection{Identical Tasks with $\pid = 1$}
\label{app:sure-success}

\begin{proof}[Proof of Proposition~\ref{prop:sure-success}]
Since $\pid = 1$, full effort succeeds on every task, so for every contract $t$ with budget $B$ and every strategy $\strat$ with $\lvert \strat \rvert = \ell < \nTasks$,
\begin{align*}
  \Ex{\fulleffort}{t(\perf)} - \Ex{\strat}{t(\perf)}
  &= t(\fullsuccess) \bigl( 1 - \pmid{N = \nTasks}{\ell} \bigr) - \sum_{\perf \neq \fullsuccess} \pmid{\perf}{\strat}\, t(\perf) \\
  &\leq t(\fullsuccess) \bigl( 1 - \pmid{N = \nTasks}{\ell} \bigr) \leq B \bigl( 1 - \pmid{N = \nTasks}{\ell} \bigr) ,
\end{align*}
with equality for the AoN contract paying $B$ on full success. So an AoN contract is optimal, and by Lemma~\ref{lem:aon-optimality} and Proposition~\ref{prop:laux} it is the Min-Pay one, which pays $\nTasks c / (1 - \qid^{\nTasks})$ on full success. In particular, $\OPTbun{\MinBudget} = \OPTbun{\MinPay} = \nTasks c / (1 - \qid^{\nTasks})$.

For every budget $B \geq \OPTbun{\MinBudget}$, the payments of this contract are at most $B$. Its expected payment is $\OPTbun{\MinPay}$, and $\OPTbun{\BudgetedMinPay}(B) \geq \OPTbun{\MinPay}$ by Eq.~\eqref{eq:budgeted-min-pay}, so it is an optimal contract for $\OPTbun{\BudgetedMinPay}(B)$.
\end{proof}

\subsubsection{Min-Budget Convergence to First Best}
\label{app:first-best-min-budget}

\begin{proof}[Proof of Proposition~\ref{prop:min-budget-first-best}]
Let $s = \bar{w} \nTasks^{3/4}$. We show that every set $\Tasks$ satisfies
\begin{equation}
\label{eq:min-budget-first-best}
  \cost{\fulleffort} \leq \OPTbun{\MinBudget} \leq \Bigl( 1 + \frac{1}{\sqrt{\nTasks}} \Bigr) \bigl( \cost{\fulleffort} + 4 s \bigr) ,
  \qquad
  \bar{w} = \frac{\ck{\max}}{\pk{\min} (1 - \rho_{\max})} .
\end{equation}
Since $\cost{\fulleffort} \geq \nTasks \ck{\min}$, dividing Eq.~\eqref{eq:min-budget-first-best} by $\cost{\fulleffort}$ shows that
\begin{equation*}
  1 \leq \frac{\OPTbun{\MinBudget}}{\cost{\fulleffort}}
  \leq \Bigl( 1 + \frac{1}{\sqrt{\nTasks}} \Bigr) \Bigl( 1 + \frac{4 \bar{w} \nTasks^{3/4}}{\nTasks \ck{\min}} \Bigr) ,
\end{equation*}
and the right-hand side converges to $1$ since $\nTasks^{3/4} / \nTasks \to 0$. Moreover, every task satisfies $\ck{\task}/(\pk{\task} - \qk{\task}) \leq \bar{w}$, so $\bar{w}$ bounds the payment of $t^{\Sep}$ for the success of a single task, and $s \geq \bar{w}$.

\emph{Lower bound.} By Lemma~\ref{lem:min-budget-lower-bound}, $\cost{\fulleffort} \leq \OPTbun{\MinBudget}$.

\emph{Upper bound.} We clip $t^{\Sep}$ to the window $[a, b] = [\mu - \cost{\fulleffort} - 2s, \mu + 2s]$, where $\mu = \Ex{\fulleffort}{t^{\Sep}(\perf)}$, and scale it by $\lambda = 1 + 1/\sqrt{\nTasks}$. The payments of this contract $\tilde{t}$ lie in $[0, \lambda (b - a)]$, and
\begin{equation*}
  \lambda (b - a)
  = \Bigl( 1 + \frac{1}{\sqrt{\nTasks}} \Bigr) \bigl( \cost{\fulleffort} + 4 s \bigr)
\end{equation*}
is the right-hand side of Eq.~\eqref{eq:min-budget-first-best}. As in the proof of Theorem~\ref{thm:min-budget-approx}, with $\bar{w}$ in place of $L$ (like $L$ there, $\bar{w}$ bounds the payment for the success of a single task), the IC constraint for every strategy $\strat \subsetneq \fulleffort$ holds once
\begin{equation*}
  \pmid{t^{\Sep}(\perf) > b - \bar{w}}{\fulleffort} + \pmid{t^{\Sep}(\perf) < a + \bar{w}}{\strat} \leq 1 - \frac{1}{\lambda} = \frac{1}{\sqrt{\nTasks} + 1} .
\end{equation*}
Since $s \geq \bar{w}$, we have $b - \bar{w} \geq \mu + s$ and $a + \bar{w} \leq \mu - \cost{\fulleffort} - s$. Under both strategies, $t^{\Sep}(\perf)$ is a sum of $\nTasks$ independent terms in $[0, \bar{w}]$, so its variance is at most $\nTasks \bar{w}^2/4$, and its mean is $\mu$ under $\fulleffort$ and $\mu - \cost{\overline{\strat}} \geq \mu - \cost{\fulleffort}$ under $\strat$. So by Cantelli's inequality~\cite{cantelli1929sui}, with distance at least $s$ from the mean,
\begin{align*}
  \pmid{t^{\Sep}(\perf) > b - \bar{w}}{\fulleffort}
  &\leq \pmid{t^{\Sep}(\perf) - \mu \geq s}{\fulleffort}
  \leq \frac{\nTasks \bar{w}^2/4}{\nTasks \bar{w}^2/4 + s^2}
  \leq \frac{\nTasks \bar{w}^2/4}{\bar{w}^2 \nTasks^{3/2}}
  = \frac{1}{4 \sqrt{\nTasks}} , \\
  \pmid{t^{\Sep}(\perf) < a + \bar{w}}{\strat}
  &\leq \pmid{\Ex{\strat}{t^{\Sep}(\perf)} - t^{\Sep}(\perf) \geq s}{\strat}
  \leq \frac{\nTasks \bar{w}^2/4}{\nTasks \bar{w}^2/4 + s^2}
  \leq \frac{\nTasks \bar{w}^2/4}{\bar{w}^2 \nTasks^{3/2}}
  = \frac{1}{4 \sqrt{\nTasks}} ,
\end{align*}
where in each line the second inequality is Cantelli's inequality, since the variance is at most $\nTasks \bar{w}^2/4$, and the last inequality holds since the denominator is at least $s^2 = \bar{w}^2 \nTasks^{3/2}$.
The two probabilities sum to at most $1/(2 \sqrt{\nTasks}) \leq 1/(\sqrt{\nTasks} + 1)$, as required.
\end{proof}

\end{document}